\documentclass{article}

\usepackage{algcompatible}

\PassOptionsToPackage{numbers,sort&compress}{natbib}
\usepackage[final,eandd]{neurips_2026}

\usepackage[utf8]{inputenc} %
\usepackage[T1]{fontenc}    %
\usepackage{amsmath}
\usepackage{amsfonts}       %
\usepackage{url}            %
\usepackage{booktabs}       %
\usepackage{nicefrac}       %
\usepackage{microtype}      %
\usepackage{xcolor}         %
\usepackage{bm}
\usepackage{diagbox}
\usepackage{oplotsymbl}
\usepackage{pgfplots}
\pgfplotsset{compat=1.18}
\usepackage{wrapfig}
\usetikzlibrary{patterns}
\usepackage{svg}

\usepackage{amsthm}         %
\usepackage{bbm} 
\usepackage{tcolorbox}
\usepackage{lipsum}  

\usepackage[ruled,vlined]{algorithm2e}

\newif\ifpaperdraft
\paperdraftfalse

\usepackage{xparse}
\usepackage{xspace}
\usepackage{algorithm}%
\usepackage{fixltx2e}
\usepackage{tikz}
\usepackage{float}
\usepackage{multirow}
\usepackage{multicol}
\usepackage{colortbl}
\usepackage{array}

\usepackage{tikz}
\usepackage{pifont} %
\usepackage{circledsteps} %

\usepackage{microtype}
\usepackage{graphicx}
\usepackage{mathtools}
\usepackage{float}
\usepackage{subcaption}
\usepackage{booktabs} %
\usepackage[shortlabels]{enumitem}

\usepackage{amssymb}%
\usepackage{pifont}%

\usepackage{bbold}

\usepackage{hyperref,amssymb,enumitem}

\setlist[itemize]{leftmargin=*}
\setlist[enumerate]{leftmargin=*}

\usepackage{stackengine}
\usepackage{xcolor}

\newcommand{\ie}{\textit{i.e.,}\@\xspace}

\newtheorem{lemma}{Lemma}

\graphicspath{{images/}}

\newcommand{\tprAtOneFpr}{TPR at FPR\ensuremath{=1\%}\xspace}
\newcommand{\tprAtFpr}[1]{TPR at FPR\ensuremath{=#1\%}\xspace}

\usepackage{booktabs,arydshln}
\usepackage{wrapfig}
\usepackage{amsthm} %
\usepackage{zref-clever}
\newcommand{\Cref}[1]{\zcref[S]{#1}}

\usepackage{amsmath,amsfonts,bm}

\usepackage{amssymb}
\usepackage{mathtools}
\usepackage{placeins}

\usepackage{hyperref}       %
\newcommand{\ourtitle}{Benchmarking Membership Privacy Risks in Preference-Based LLM Post-Training}

\title{\ourtitle}

\author{
  Lorenzo Rossi \quad Kaif Shaikh \quad Franziska Boenisch$^{\dagger}$ \quad Adam Dziedzic$^{\dagger}$ \\
  CISPA Helmholtz Center for Information Security \\
  \texttt{\{lorenzo.rossi, kaif.shaikh, boenisch, adam.dziedzic\}@cispa.de} \\
}

\begin{document}

\maketitle
{\renewcommand{\thefootnote}{$\dagger$}\footnotetext{Corresponding Author. Code: \url{https://github.com/sprintml/PrivacyAuditPrefLLM}}}

\begin{abstract}
Modern language models are commonly adapted after pretraining to follow instructions, align with user preferences, and improve deployment behavior. Such post-training often relies on preference data from users, annotators, or model interactions, which may contain sensitive prompts, private responses, proprietary tasks, or confidential judgments. Understanding the privacy implications of this data is therefore essential. Membership inference attacks (MIAs), which test whether a record was used for training, are the de facto standard for empirical privacy auditing in machine learning. However, preference-based post-training changes the unit of membership: a training record contains a prompt, a preferred response, and a dispreferred response, rather than a single input-output sequence. Audits that ignore this structure can under-report leakage. We therefore introduce a benchmark protocol that adapts strong reference-model MIAs to complete preference records. Our protocol asks whether membership is exposed by either response alone, by the model's preference between them, or by the two responses jointly. We find that auditing the response pair can reveal membership evidence missed when the record is reduced to a single score.
Across three preference datasets, two model families, and seven post-training objectives spanning three post-training families, measured leakage depends strongly on both the audited record statistic and the training objective, with imbalanced risk between preferred and dispreferred responses.
We further evaluate the impact of parameter-efficient fine-tuning (PEFT) and differential privacy (DP), finding widely varying privacy-utility trade-offs.
Overall, preference-based post-training leaks in ways that standard single-response audits can miss, motivating formal privacy methods that protect complete preference records while preserving post-training utility.

\end{abstract}

\section{Introduction}
\label{sec:intro}

Large language models (LLMs) are rarely deployed directly after pretraining. They are typically adapted through post-training to improve instruction following, align behavior with human or AI feedback, and shape the responses users see~\citep{team2025gemma,grattafiori2024llama,qwen3technicalreport,shao2024deepseekmath}.
A central ingredient is preference data, \ie records
that pair a prompt with a preferred response and a dispreferred response.
Such data is used for the three main families of post-training methods, namely supervised instruction tuning%
~\citep{ouyang2022training,zhou2023lima}, direct preference-learning objectives~\citep{rafailov2023direct,azar2024general,hong2024orpo,ethayarajh2024kto}, and reinforcement-learning-based alignment%
~\citep{schulman2017ppo,shao2024deepseekmath}. In all these setups, the data can be sensitive: prompts may contain personal information or proprietary intents, responses may reveal private context or model failures, and the preferred/dispreferred ordering may encode confidential judgments about safety or policy compliance.

Membership inference attacks (MIAs) are the de facto standard for empirical privacy auditing in machine learning~\citep{shokri2017membership,carlini2022lira}%
. Given a trained model and a target example, a MIA tests
whether the example was used for training.
 Prior work has used MIAs to study leakage from LLM pretraining and supervised fine-tuning~\citep{mattern2023membership,shi2024detecting,zhang2025mink,duan2024membership,hayesexploring}. However, preference-based post-training changes the \textit{unit of membership}. A preference record consists of a prompt $x$, a preferred response $y_w$, and a dispreferred response $y_l$, so collapsing it to one sequence and running standard MIAs is not a neutral choice. 
Auditing based on the preferred-response, the dispreferred-response, or their relation asks different privacy questions and can yield widely varying risk reports, as we show in this work.
This creates a gap in current privacy evaluations. As an initial solution, PREMIA~\citep{fengexposing} introduced a preference-aware signal on the model's relative behavior on preferred and dispreferred responses, %
but there is no systematic benchmark for membership privacy in preference-based post-training. Without a common protocol, empirical privacy conclusions can be hard to interpret%
. A method may appear private simply because
the audit scores the wrong part of the record, or because high privacy is entangled with low utility.

\begin{figure} %
\centering
\includegraphics[width=0.8\linewidth]{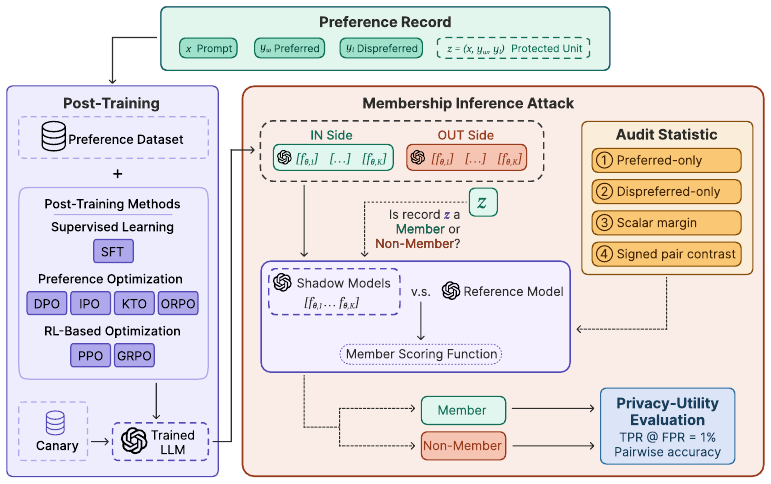}
\caption{\textbf{Benchmark overview.} 
The audit treats each preference record as the protected unit, applies reference-model MIA scorers to multiple record statistics, and reports leakage alongside PEFT, DP, and canary analyses.
}
\label{fig:benchmark_teaser}
\end{figure}
We address this gap with a structure-aware benchmark for membership privacy in preference-based post-training. 
The benchmark evaluates membership under a common reference-model protocol~\citep{carlini2022lira}, using three public preference datasets~\citep{cui2024ultrafeedback,bai2022training,chiang2024chatbot}, two open model families~\citep{qwen3technicalreport,team2025gemma}, and seven post-training objectives~\citep{ouyang2022training,rafailov2023direct,azar2024general,hong2024orpo,ethayarajh2024kto,schulman2017ppo,shao2024deepseekmath}. 

For each target record, we audit several parts of the preference record, namely each response in isolation, the model's relative preference between the two responses, and the two responses as a signed pair. 
We also test how leakage changes with adaptation capacity, formal privacy guarantees, sequence length,
asymmetry between the two responses,
objective hyperparameters, and controlled canaries. 
\Cref{fig:benchmark_teaser} summarizes the benchmark flow.

Overall, our benchmark asks: \textbf{\emph{How do the representation of a preference record, the post-training objective, training paradigm, and privacy interventions shape empirical membership leakage from preference data?}} 
Our results lead to several practical conclusions: First, we find that preference data should not be audited through a single response or a single scalar preference score alone, since doing so can under-report leakage.  Instead, audits should preserve the structure of the preference record and report whether the detected signal comes from the preferred response, the dispreferred response, or their relation. 
Second, our results suggest that the post-training objective also matters: objectives that directly imitate the preferred response, or combine imitation with pairwise preference learning, expose the most membership signal. Pairwise preference optimization still leaks under structure-aware audits but a more strongly regularized pairwise objective is much less exposed. In contrast, MIAs against objectives based on binary feedback or
policy optimization against a reward model perform close to random guessing
in our main evaluation. 
Finally, we find that limiting the trainable adaptation capacity through parameter-efficient fine-tuning (PEFT)
yields privacy-utility trade-offs that vary widely across adapters and objectives.
The formal privacy guarantees from differentially private training provide strong empirical privacy protection. However, this protection comes at the cost of utility.

In summary, we make the following contributions:
\begin{itemize}
    \item We introduce a benchmark for membership privacy in preference-based post-training, where the protected unit is the full preference record rather than a single prompt-response sequence.

    \item We show that audits should preserve preference-record structure
because testing each response and their relation reveals leakage that is missed by single-response or single-score audits.

    \item We identify large differences in empirical leakage across post-training objectives. Objectives that imitate the preferred response leak most, pairwise preference objectives vary substantially,
    and MIAs against reward-based policy optimization perform close to random guessing in our main evaluation.

    \item We evaluate the impact of parameter-efficient fine-tuning and differential privacy on the empirical privacy-utility trade-offs, showing that they induce highly objective-dependent trade-offs. %

\end{itemize}

\section{Background and Related Work}
\label{sec:background}

\paragraph{Post-training objectives.}
Modern LLMs are commonly refined after pretraining to improve instruction following, alignment, and preference adherence. We consider three post-training families. \textbf{Supervised fine-tuning} (SFT) is an imitation objective that maximizes the likelihood of curated instruction-response pairs~\citep{ouyang2022training}. 
\textbf{Direct preference  objectives} learn from preference feedback. Direct preference optimization (DPO)~\citep{rafailov2023direct}
and identity preference optimization (IPO)~\citep{azar2024general} optimize reference-relative likelihood gaps between preferred and dispreferred responses. Odds ratio preference optimization (ORPO)~\citep{hong2024orpo}
combines preferred-response likelihood maximization with an odds-ratio preference term, and Kahneman-Tversky optimization (KTO)~\citep{ethayarajh2024kto}
converts preference data into desirable and undesirable examples. \textbf{Reinforcement learning}-based objectives, including proximal policy optimization (PPO)~\citep{schulman2017ppo}
and group relative policy optimization (GRPO)~\citep{shao2024deepseekmath}, update a policy using reward signals derived from preference data. These objectives differ in which parts of the preference record they imitate, contrast, or reward, and can therefore affect where membership signal appears. \Cref{app:post_training_objectives} gives the mathematical forms of the objectives used in this work.

\paragraph{Privacy of post-training with reinforcement learning.}
Reinforcement learning from human feedback (RLHF) optimizes a policy against a reward model trained on preference data, typically with PPO or GRPO~\citep{ouyang2022training,schulman2017ppo,shao2024deepseekmath}. Post-trained models leak training data~\citep{nasr2025scalable,barbero2025extracting,fengexposing}, and private variants of RLHF exist~\citep{wu2024privately,wu2025offline,zhang2025klregularizationdifferentiallyprivatebandits}. In PPO and GRPO, the responses reach the policy only through a scalar reward, and the Kullback--Leibler penalty limits how much one record changes the policy, so we expect less leakage than for objectives that fit the responses directly~\citep{hayes2025rlhfmemorization}.

\paragraph{Membership Inference Attacks (MIAs).}
MIAs estimate whether a target example was part of a model's training set~\citep{shokri2017membership,carlini2021extracting}. For LLMs, reference-free attacks such as Min-K\% and Min-K\%++ are inexpensive and widely used for auditing pretraining privacy~\citep{shi2024detecting,zhang2025mink}.
Stronger empirical audits often rely on reference models.
For example LiRA~\citep{carlini2022lira} models the MIA decision
as a likelihood-ratio test between IN and OUT reference distributions, RMIA~\citep{zarifzadeh2024low} adds population normalization, and InfoRMIA~\citep{tao2025informia} uses a continuous information-theoretic score.
Prior work has shown that such MIA scorers can reveal leakage in pretraining and supervised fine-tuning~\citep{mattern2023membership,duan2024membership,hayesexploring,rossi2025membership}. However, they are usually applied to a single sequence or prompt-response pair, whereas preference-based post-training uses structured records. Our benchmark adapts reference-model MIAs to this setting by varying the record statistic passed to each MIA scorer.

\paragraph{Parameter-Efficient Fine-Tuning (PEFT) methods.}
PEFT adapts a pretrained model by updating a restricted parameterization rather than all weights. LoRA introduces trainable low-rank updates to frozen weights~\citep{hu2021lora}%
. Some of its variants modify the scaling rule, rank allocation, sparsity pattern, random basis, or magnitude-direction decomposition of this update~\citep{kalajdzievski2023rank,liu2024dora,kopiczko2024vera,zhang2023adalora,albert2025randlora,bhardwaj2024shira,bini2025delora}. Prior work found that LoRA can leak less than full fine-tuning in some adaptation settings~\citep{marek2026benchmarking}. %
In our work, we analyze PEFT as a capacity modification that can move a model to a different point on the empirical privacy-utility frontier, based on the capacity chosen. \Cref{app:related_peft} summarizes the eight adapter variants used in our benchmark.

\paragraph{Differential Privacy (DP).}
DP~\citep{dwork2006calibrating} formalizes privacy as a stability guarantee for randomized algorithms%
, such that changing one training example can change the distribution of the output model only by a bounded amount. DP-SGD~\citep{abadi2016deep} is the standard training mechanism for deep networks. It clips per-example gradients and adds calibrated Gaussian noise before each update. Prior work has studied private adaptation of LLMs through private fine-tuning~\citep{lilarge2022,yu2022differentially} and prompt-based adaptation~\citep{duan2023flocks,wu2024privacy}. %
In this paper, we apply DP-SGD to measure empirical privacy risks under formal privacy guarantees. \Cref{app:related_dp} provides further details on the mathematical implementation we use in this paper.

\paragraph{Privacy evaluation for preference and adaptation data.}
Recent work has begun to study privacy leakage from adapted or aligned LLMs. PREMIA~\citep{fengexposing} introduced a membership signal based on the relative behavior of preferred and dispreferred responses. We include its scalar preference-margin form as a baseline in our benchmark. Other empirical privacy benchmarks study leakage from LLM adaptation~\citep{zhu2024privauditor} and DP LLM adaptation~\citep{marek2026benchmarking}. These works establish that adapted LLMs can leak sensitive data and that empirical privacy depends on the training setup. In contrast, our work focuses on preference-based post-training: we treat the complete preference record as the protected unit and systematically vary the audited statistic, post-training objective, and privacy-utility intervention under one benchmark protocol.

\paragraph{Canaries for privacy analysis.}
Synthetic canaries are controlled, carefully crafted training examples whose content and provenance are known exactly. They are commonly used to test whether a training procedure memorizes rare or unusual patterns more strongly than ordinary data~\citep{carlini2019SecretSharer,carlini2021extracting,meeus2024copyright}.
In this work, we use canaries to separate ordinary membership leakage from leakage caused by controlled perturbations of the prompt or responses. This is important because different post-training objectives expose different parts of a preference record, and different attack instances ask different privacy questions. With canaries, we attribute leakage to a specific part of the preference record. %

\section{Benchmark Protocol for Preference-Record Privacy}
\label{sec:privacy_methods}

To faithfully analyze the privacy leakage in preference-based post-training, %
we adapt scores from existing strong MIAs %
to the unit of membership in this paradigm, namely a complete preference record.
Throughout the paper, a \emph{record statistic} is the quantity extracted from a preference record, a \emph{MIA scorer} is the membership-scoring rule, and an \emph{attack instance} is a MIA scorer applied to a record statistic.
This section first introduces the framework behind these MIA scorers and then presents our adaptations to preference-based post-training.

\subsection{Reference-Model Membership Auditing}
\label{sec:reference_model_audit}

MIAs can be used to audit whether a target record $z$ was used to train an audited model $f_{\theta^\star}$. Usually, the auditor has access to the log-probability-based scores on the given prompt-response sequences but does not use generated samples, hidden states, or full-vocabulary distributions.  We call a record $z$ \emph{IN} if it was included in the model's training data and \emph{OUT} otherwise. Reference-model MIA scorers compare the audited model's behavior on $z$ to matched reference models trained with and without $z$. For a record statistic $T_\theta(z)$, the audit obtains the value $T_{\theta^\star}(z)$ for the audited model, together with corresponding IN/OUT values from reference models that include or exclude $z$. 

We adapt LiRA~\citep{carlini2022lira}, RMIA~\citep{zarifzadeh2024low}, and InfoRMIA~\citep{tao2025informia} as existing strong reference-model MIA scorers. LiRA compares estimated IN and OUT reference distributions to produce a membership score for each target record, while RMIA and InfoRMIA use population-normalized variants of the same reference-model principle.

\subsection{Representing Preference Records for Membership Auditing}
\label{sec:record_representations}

Our contribution is an evaluation protocol for preference-based post-training, and we propose no new MIA scorer. The protocol keeps the three MIA scorers fixed and varies the record statistic $T_\theta(z)$ passed to them.
In contrast to SFT where each record consists of a prompt-response pair, preference-based post-training induces two prompt-response pairs, $(x,y_w)$ and $(x,y_l)$, for the preferred and dispreferred responses.
Hence, MIAs must audit the complete preference record to avoid under-reporting the risks.
For a model $f_\theta$, let
\begin{equation}
    V(f_\theta; x,y) \in \mathbb{R}
\end{equation}
denote the score extracted from a given prompt-response pair. We write
\begin{equation}
    V_w := V(f_\theta; x,y_w), \qquad
    V_l := V(f_\theta; x,y_l)
\end{equation}
for the preferred- and dispreferred-response scores. This score is typically the loss or a calibrated variant, such as hinge or stable scores. We compare four statistics:

\paragraph{1) Preferred-response statistic.}
The preferred-only statistic uses
\begin{equation}
    T^{\mathrm{pref}}_\theta(z) := V_w.
\end{equation}
This is the closest analogue of a standard
MIA against SFT: it tests whether membership is exposed through the rewarded, imitated, or reinforced response. Because it ignores $y_l$, it can miss leakage visible only in the paired response structure.

\paragraph{2) Dispreferred-response statistic.}
The dispreferred-only statistic uses
\begin{equation}
    T^{\mathrm{dispref}}_\theta(z) := V_l.
\end{equation}
This statistic asks whether the model exposes membership through the response that is contrasted against during preference learning. It captures privacy evidence that is not visible when the audit only scores the preferred response.

\paragraph{3) Scalar preference-margin statistic.}
The scalar-margin statistic compresses the preference record into a single number that measures how much the model favors the preferred response over the dispreferred response. Following PREMIA~\citep{fengexposing}, we define the record statistic as
\begin{equation}
T^{\mathrm{margin}}_\theta(z) := u_\theta(z) =
\bigl(\log p_\theta(y_w\mid x)-\log p_0(y_w\mid x)\bigr)
-
\bigl(\log p_\theta(y_l\mid x)-\log p_0(y_l\mid x)\bigr),
\end{equation}
where $p_0(\cdot\mid x)$ is a fixed anchor policy. Intuitively, this statistic is large when the audited model assigns a stronger
advantage relative to the anchor
to the preferred response than to the dispreferred response. We then pass this scalar statistic to the same LiRA, RMIA, and InfoRMIA MIA scorers as the other record statistics.
Since the anchor contributes only an example-specific constant, the same reference-model membership scores are obtained from the unanchored statistic
\begin{equation}
\tilde T^{\mathrm{margin}}_\theta(z) :=
\log p_\theta(y_w\mid x)-\log p_\theta(y_l\mid x).
\end{equation}
\Cref{app:anchor_invariance} proves that this anchor subtraction leaves the reference-model membership scores unchanged, since it shifts all target and reference statistics for the same record by the same constant.

\paragraph{4) Signed response-pair statistic.}
The structure-aware statistic keeps the signed contrast between the preferred and dispreferred responses:
\begin{equation}
    T^{\mathrm{pair}}_\theta(z) := V_w - V_l.
\end{equation}
This statistic preserves the sign of the preferred-minus-dispreferred contrast. It asks whether the two responses jointly contain membership signal that is lost when the record is reduced to a single response or scalar margin. The same LiRA, RMIA, and InfoRMIA MIA scorers are applied unchanged to $T^{\mathrm{pair}}_\theta(z)$.
Combining the preferred-response and dispreferred-response information before scoring can therefore yield more effective attack instances than scoring either response in isolation.

\subsection{Canaries as Controlled Targets}%
\label{sec:training_modifications_targets}

We also evaluate carefully crafted \textit{canaries} as diagnostic target records.  Canaries are controlled records whose content and perturbation are known, allowing us to analyze which parts of a preference record create detectable membership evidence.  We insert them into the candidate training universe before the reference-model split and audit them with the same IN/OUT protocol as ordinary records.

Our canary design reflects that preference-based post-training combines aspects of both classification and language modeling.  %
To capture effects similar to those in classification, we create \emph{preference-order corruption} canaries (MisPref), which keep a real prompt and real responses but swap the preferred and dispreferred labels. These canaries test whether the assignment of a response to the preferred or dispreferred side, rather than only the response text itself, can create membership signal. 
To capture effects similar to those in language modeling, we create \emph{high-entropy string} canaries (RandStr), which replace the prompt (RandP + RealR), both the responses (RealP + RandR), or only the preferred response (RealP + RandPref) with rare random strings that should be hard to predict unless the model has fit the inserted record. 
Finally, we include \emph{uncorrupted} canaries (Normal), %
which are inserted preference records that look like ordinary data and serve as a baseline for canary insertion without deliberate corruption. 
\Cref{app:canaries} describes the full construction and gives examples for each canary type.

\section{Experimental Setup}
\label{sec:exp_setup}

\paragraph{Benchmark scope.}
We evaluate membership privacy for preference-based post-training across three preference datasets, two open model families, and seven post-training objectives. The main evaluation covers four model sizes, and
a subset of larger models checks whether the attack-instance comparison persists for Qwen3-4B, Qwen3-8B, and Qwen3-32B (see \Cref{app:large_model_comparison}). If not indicated otherwise, we implement the post-training through  full fine-tuning.

\paragraph{Membership audit configuration.}
Membership is evaluated at the complete-record level: the protected unit is $(x,y_w,y_l)$, even when the training objective uses only part of the record, as in SFT. We train four reference models for each setting following \citet{tao2025informia}. We then score the record statistics from \Cref{sec:privacy_methods} with LiRA, RMIA, and InfoRMIA. Following LiRA's emphasis on high-confidence membership decisions~\citep{carlini2022lira}, 
our primary privacy metric is the true-positive rate (TPR) at a false-positive rate (FPR) of $1\%$, and we measure utility
by pairwise accuracy on a held-out validation split.
We also report the area under the receiver operating characteristic curve (AUC), \tprAtFpr{0.1}, and \tprAtFpr{0.01} in \Cref{app:auc_appendix,app:low_fpr}.
\Cref{tab:num_reference_models} reports how \tprAtOneFpr on Qwen3-0.6B changes with the number of reference models $K$ from $8$ to $128$.

\paragraph{PEFT and DP training.}
In addition to the full fine-tuning, we also compare eight adapter variants on Qwen3-0.6B, in combination with each post-training method. We also evaluate DP post-training based on the DP-SGD algorithm~\citep{abadi2016deep} for $\varepsilon\in\{0.1,1,10,100\}$ on Qwen3-0.6B. KTO requires an additional private release for its batch-dependent reference quantity, which we detail in \Cref{app:dp_kto}. The remaining objectives are privatized by per-sample clipping and Gaussian noise addition, see \Cref{app:dp_post_training}.

\section{Benchmark Design and Experiments}
\label{sec:experiments}

To address our benchmark's central question: \emph{How do record statistic, training objective, and privacy interventions shape empirical membership leakage from preference data?}, we break it down into five research questions. The first two ask what practitioners should audit and which post-training objectives are most exposed. The third asks where leakage appears inside a preference record. The final two ask how PEFT changes empirical privacy-utility trade-offs and how DP changes the
privacy-utility trade-off under formal guarantees. %

\subsection{RQ1: Which record statistic should be used to audit preference data?}
\label{sec:rq_attack_statistic}

\paragraph{Motivation.}
Preference records are not ordinary prompt-response examples: they contain a prompt, a preferred response, and a dispreferred response. A privacy audit can therefore score only the preferred response, compress the record into a scalar preference margin, or preserve the signed contrast between the two responses. These choices answer different privacy questions and may expose different leakage.

\paragraph{Summary of findings.}
When both responses are used, signed response-pair is generally the most effective statistic. The main exception is SFT, where preferred-response is strongest because the objective trains only on the preferred response.
Signed response-pair is strongest for DPO, ORPO, and KTO, and ties with the other statistics for PPO and GRPO, where every statistic stays close to random guessing.
Scalar preference-margin is strongest only for IPO, and only by a small margin. %
However, for Qwen3-4B and Qwen3-8B the signed response-pair is strongest for all objectives except SFT, where preferred-response remains strongest.

\paragraph{Detailed results.}
\Cref{tab:premia_vs_preference_aware} compares four record statistics under the same reference-model audit%
. Each cell averages, over runs, the strongest attack instance for that statistic in each run.
For SFT, preferred-response is strongest at $21.6\%$, ahead of signed response-pair at $17.3\%$, consistent with SFT using only the preferred response during training. For DPO, signed response-pair reaches $13.2\%$, while preferred-response and dispreferred-response are nearly balanced at $7.9\%$ and $8.0\%$. ORPO follows the same paired-statistic pattern: signed response-pair is strongest at $21.1\%$, with preferred-response also high at $19.0\%$. IPO is the main exception, where scalar preference-margin is slightly strongest at $2.3\%$ compared with $2.0\%$ for signed response-pair.
KTO, PPO, and GRPO remain close to random guessing across statistics, although signed response-pair is the largest KTO statistic at $1.6\%$.
\Cref{tab:large_model_comparison} shows that this pattern transfers to Qwen3-4B and Qwen3-8B for all objectives except SFT, where preferred-response remains the most effective statistic. The orderings also largely hold for Qwen3-32B (Spearman $\rho=0.95$, \Cref{tab:large_model_32b_comparison}), and for a single model and dataset the standard errors over the reference models are at most $0.7$ (\Cref{tab:large_model_breakdown_4b_arena}). 
\Cref{app:hp_sensitivity} shows that these results remain broadly consistent across the tested objective hyperparameters. We also find that the score feature affects MIA success in our benchmark.
\Cref{tab:appendix_j2_feature_variant_family_bar_table} shows that cross-entropy is strongest overall.
The advantage of the signed response-pair statistic does not depend on selecting the strongest MIA scorer. Under RMIA and InfoRMIA, it is significantly stronger than the dispreferred-response and scalar preference-margin statistics averaged over all objectives, and among the objectives it is significantly weaker than the preferred-response statistic only for SFT (\Cref{tab:signed_pair_deltas}).

\begin{table}[t]
\centering
\small
\caption{\textbf{Signed response-pair is generally strongest.} Average \tprAtOneFpr for each record statistic and post-training objective.
Each cell selects the strongest MIA scorer for that statistic in each run and averages over runs, and bold marks the strongest statistic per objective.  \Cref{tab:full_method_comparison} reports every attack instance.}
\label{tab:premia_vs_preference_aware}
\resizebox{\linewidth}{!}{\begin{tabular}{lllllllll}
\toprule
Record Statistic & SFT & DPO & IPO & ORPO & KTO & PPO & GRPO & All \\
\midrule
Preferred-response & \textbf{21.6 $\pm$ 3.6} & 7.9 $\pm$ 1.0 & 1.5 $\pm$ 0.1 & 19.0 $\pm$ 3.4 & 1.3 $\pm$ 0.1 & \textbf{1.1 $\pm$ 0.0} & \textbf{1.1 $\pm$ 0.0} & 7.6 $\pm$ 0.7 \\
Dispreferred-response & 1.7 $\pm$ 0.1 & 8.0 $\pm$ 1.2 & 1.6 $\pm$ 0.1 & 5.5 $\pm$ 1.3 & 1.2 $\pm$ 0.1 & \textbf{1.1 $\pm$ 0.0} & \textbf{1.1 $\pm$ 0.0} & 2.9 $\pm$ 0.3 \\
Scalar preference-margin & 8.7 $\pm$ 2.1 & 2.1 $\pm$ 0.3 & \textbf{2.3 $\pm$ 0.3} & 8.7 $\pm$ 1.9 & 1.1 $\pm$ 0.0 & 1.0 $\pm$ 0.0 & \textbf{1.1 $\pm$ 0.0} & 3.6 $\pm$ 0.4 \\
Signed response-pair & 17.3 $\pm$ 2.8 & \textbf{13.2 $\pm$ 1.9} & 2.0 $\pm$ 0.3 & \textbf{21.1 $\pm$ 3.1} & \textbf{1.6 $\pm$ 0.3} & \textbf{1.1 $\pm$ 0.0} & \textbf{1.1 $\pm$ 0.0} & \textbf{8.2 $\pm$ 0.7} \\
\bottomrule
\end{tabular}
}
\end{table}

\subsection{RQ2: Which post-training objectives expose the most membership signal?}
\label{sec:rq_objectives}

\paragraph{Motivation.}
Post-training objectives use preference records in different ways. Some directly imitate the preferred response, some optimize a pairwise preference signal, and others update a policy through reward-based learning. These differences may change how much
information specific to a record
is encoded in the final model.

\paragraph{Summary of findings.}
The choice of post-training objective is one of the strongest determinants of empirical leakage. In our main evaluation, SFT and ORPO expose the most membership signal, DPO still leaks substantially under structure-aware record statistics, IPO is much less exposed, and MIAs against KTO, PPO, and GRPO perform close to random guessing.

\begin{figure}[t]
\centering
\begin{subfigure}[t]{0.45\linewidth}
    \centering
    \includegraphics[width=\linewidth]{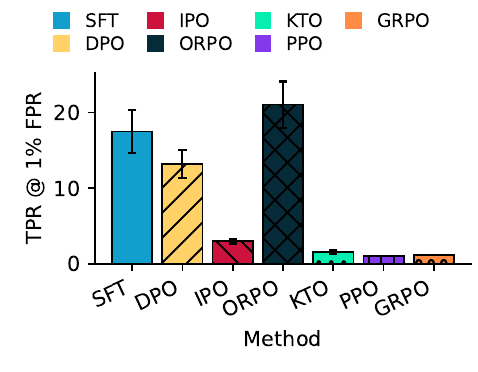}
    \caption{Leakage by objective.}
    \label{fig:method_tpr_objective}
\end{subfigure}\hfill
\begin{subfigure}[t]{0.45\linewidth}
    \centering
    \includegraphics[width=\linewidth]{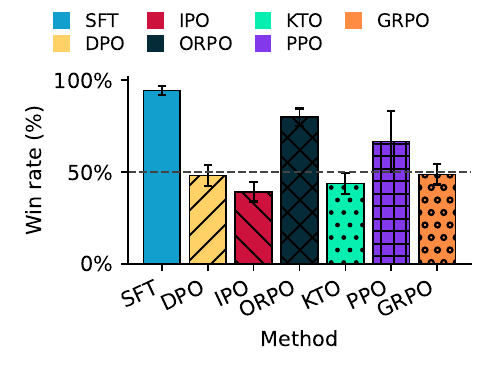}
    \caption{Preferred-response win rate.}
    \label{fig:method_tpr_preferred_winrate}
\end{subfigure}
\caption{\textbf{Post-training objectives differ in leakage and in which response carries more membership signal.}
The left panel reports average \tprAtOneFpr on the main evaluation set after selecting the strongest attack instance for each run.
The right panel reports how often the preferred response carries the stronger single-response membership signal.}
\label{fig:method_tpr}
\end{figure}

\paragraph{Detailed results.}
\Cref{fig:method_tpr_objective} gives average \tprAtOneFpr by post-training objective, using the strongest attack instance per run. ORPO and SFT are the most exposed objectives, with average TPRs of $21.1\%$ and $17.5\%$. DPO reaches $13.2\%$, showing that pairwise preference optimization can still leak substantially when audited with a structure-aware statistic. IPO is much lower at $3.0\%$. KTO, PPO, and GRPO remain close to random guessing at the same false-positive rate, with TPRs of $1.6\%$, $1.1\%$, and $1.2\%$. The privacy-utility view in \Cref{fig:attack_utility_privacy_appendix} shows that IPO yields the best privacy-utility trade-off, namely high utility with low leakage.

Across all objectives, leakage often rises with the available response length and then plateaus (\Cref{app:sequence_length}).
These results suggest that leakage depends on the preference data and on how the objective uses the preferred response, the dispreferred response, and any reference or reward model. %

\subsection{RQ3: Where does membership signal appear within a preference record?}
\label{sec:rq_signal_source}

\paragraph{Motivation.}
A preference record contains a prompt, a preferred response, a dispreferred response, and the assignment of each response to its side of the comparison.  Leakage may therefore arise from the text of one response, from the relation between the two responses, or from the preference ordering itself. Identifying these sources helps explain why single-response audits can under-report risk and why post-training objectives differ in leakage.

\paragraph{Summary of findings.}
On naturally occurring (\ie non-canary) records, SFT and ORPO leak mainly through the preferred response, while DPO shows a more balanced signal across the preferred and dispreferred responses. 
Our controlled \textit{canary} analysis further suggests that, for several objectives,
perturbations of the responses are more detectable than perturbations of the prompt,
and perturbing both responses can create more signal than perturbing only the preferred response. 
\looseness=-1 Together, these results suggest that membership evidence in preference-based post-training is often carried by the response components and their role in the preference objective, not only by the preferred response in isolation.

\paragraph{Detailed results.}
\Cref{fig:method_tpr_preferred_winrate} shows how often the preferred response carries the stronger single-response membership signal. 
Preferred responses dominate in $94.4\%$ of SFT comparisons and $80.0\%$ of ORPO comparisons. 
This is consistent with how these objectives use the data: SFT trains only on the preferred response, while ORPO combines preferred-response imitation with a pairwise preference term. 
\looseness=-1 In contrast, DPO, IPO, KTO, and GRPO are much closer to parity between preferred and dispreferred responses, and PPO lies between these objectives and ORPO with a large standard error.

The full preferred-versus-dispreferred comparison in \Cref{app:preferred_dispreferred} shows the same pattern: SFT reaches $21.6\%$ TPR on preferred responses but only $1.7\%$ on dispreferred responses, while ORPO reaches $19.0\%$ and $5.5\%$, respectively. 
DPO is nearly balanced, with about $7.9\%$ TPR on both response sides. 
\looseness=-1 Thus, for objectives that directly imitate the preferred response, leakage is concentrated on that side, while for pairwise preference objectives, membership evidence can be distributed across both responses.

\begin{table}[t]
\centering
\small
\caption{\textbf{Leakage by canary type.} \tprAtOneFpr for controlled canary types. 
The types are uncorrupted inserted records (Normal), high-entropy strings (RandStr), preference-order corruption (MisPref), random prompt with real responses (RandP + RealR), real prompt with random responses (RealP + RandR), and real prompt with only the preferred response randomized (RealP + RandPref).}
\label{tab:canary_type_tpr_main}
\resizebox{\linewidth}{!}{\begin{tabular}{lllllll}
\toprule
Method & Normal & RandStr & MisPref & RandP + RealR & RealP + RandR & RealP + RandPref \\
\midrule
SFT & 2.0 $\pm$ 0.0 & 1.3 $\pm$ 0.0 & \underline{3.5 $\pm$ 0.0} & \textbf{3.7 $\pm$ 0.0} & 2.6 $\pm$ 0.0 & 3.1 $\pm$ 0.0 \\
DPO & 3.2 $\pm$ 0.0 & \underline{9.3 $\pm$ 0.0} & \textbf{12.8 $\pm$ 0.0} & 6.1 $\pm$ 0.0 & 7.9 $\pm$ 0.0 & 3.1 $\pm$ 0.0 \\
IPO & 4.5 $\pm$ 0.0 & \textbf{10.6 $\pm$ 0.0} & \underline{9.5 $\pm$ 0.0} & 2.1 $\pm$ 0.0 & 4.4 $\pm$ 0.0 & 2.6 $\pm$ 0.0 \\
ORPO & \underline{3.2 $\pm$ 0.0} & \textbf{3.4 $\pm$ 0.0} & 1.5 $\pm$ 0.0 & 1.9 $\pm$ 0.0 & 2.8 $\pm$ 0.0 & 1.5 $\pm$ 0.0 \\
\midrule
All & 3.2 $\pm$ 0.5 & \underline{6.2 $\pm$ 2.2} & \textbf{6.8 $\pm$ 2.6} & 3.5 $\pm$ 1.0 & 4.4 $\pm$ 1.2 & 2.6 $\pm$ 0.4 \\
\bottomrule
\end{tabular}
}
\end{table}

To complement this analysis on naturally occurring records, we use our canaries as controlled probes. 
\Cref{tab:canary_type_tpr_main} reports the canary results. 
For DPO, IPO, and ORPO, canaries with a real prompt and random responses yield higher leakage than canaries with a random prompt and real responses: $7.9\%$ vs.\ $6.1\%$ for DPO, $4.4\%$ vs.\ $2.1\%$ for IPO, and $2.8\%$ vs.\ $1.9\%$ for ORPO. 
This suggests that, for these objectives, perturbations of the responses are more detectable than perturbations of the prompt. 
Moreover, corrupting both responses is stronger than corrupting only the preferred response for the same objectives: $7.9\%$ vs.\ $3.1\%$ for DPO, $4.4\%$ vs.\ $2.6\%$ for IPO, and $2.8\%$ vs.\ $1.5\%$ for ORPO. 
These controlled perturbations support the finding on natural records that membership evidence in preference-based post-training is not fully explained by the preferred response alone; it can also arise from the response pair and from how the objective uses the two responses.
Additional canary diagnostics, including the full preference-order and high-entropy memorization results, are reported in \Cref{app:canary_diagnostics}.
Leakage is negatively correlated with the gap between the per-token log-likelihoods of the preferred and dispreferred responses under the pretrained model, both across datasets and across canary types, although the correlation is weak for ORPO on the canaries (\Cref{tab:preference_gap_datasets,tab:preference_gap_canaries} in \Cref{app:preference_gap}).

\subsection{RQ4: To what degree do PEFT methods reduce empirical privacy leakage?}
\label{sec:rq_peft}

\paragraph{Motivation.}
PEFT constrains adaptation capacity. This may reduce the ability to fit individual records and thereby reduce empirical privacy leakage. Practitioners therefore need to know whether adapter choice reliably improves privacy or simply changes the privacy-utility trade-off.

\begin{table}
\centering
\small
\setlength{\tabcolsep}{3pt} %
\renewcommand{\arraystretch}{0.95}
\caption{\textbf{VeRA and AdaLoRA leak least and are most often Pareto-optimal.} Average \tprAtOneFpr and pairwise accuracy (Acc.) on Qwen3-0.6B for full fine-tuning (Full FT) and each adapter, averaged over SFT, DPO, IPO, ORPO, KTO, and the three datasets. \# Pareto counts the settings of objective and dataset, out of 15, in which the configuration is Pareto-optimal.}
\label{tab:peft_utility_summary}
\begin{tabular}{llll}
\toprule
Adapter & \tprAtOneFpr $\downarrow$ & Acc. $\uparrow$ & \# Pareto $\uparrow$ \\
\midrule
Full FT & 14.1 & 54.6 & 5/15 \\
LoRA & 11.5 & \textbf{55.8} & 4/15 \\
RSLoRA & 13.7 & 55.3 & 5/15 \\
DoRA & 11.5 & 55.6 & 6/15 \\
VeRA & \textbf{1.3} & 54.4 & \textbf{11/15} \\
AdaLoRA & 1.6 & 54.5 & \textbf{11/15} \\
RandLoRA & 10.1 & 54.7 & 8/15 \\
ShiRA & 10.0 & 55.3 & 5/15 \\
DeLoRA & 17.3 & 54.9 & 9/15 \\
\bottomrule
\end{tabular}

\end{table}
\paragraph{Summary of findings.}
The choice of the PEFT method creates a broad privacy-utility frontier: some configurations reduce measured leakage, while others expose substantial membership signal, especially for objectives that already leak strongly. VeRA and AdaLoRA provide the strongest empirical protection and the best Pareto frontier among the evaluated adapters. %
Varying the LoRA rank suggests that trainable capacity is an important factor, since configurations with a lower rank often reduce leakage.

\paragraph{Detailed results.}
\Cref{tab:peft_utility_summary} reports the PEFT privacy-utility summary, and \Cref{fig:peft_privacy_utility_appendix} gives the corresponding privacy-utility frontier. 
The TPR column averages the strongest measured membership leakage for each run, while the accuracy column averages held-out pairwise accuracy. 
The Pareto column counts how often an adapter is non-dominated within a fixed experimental setting: an adapter is Pareto-optimal if no other adapter in the same setting achieves both lower or equal leakage and higher or equal utility, with at least one strict improvement. 
Thus, a higher Pareto count means that the adapter more often lies on the best empirical privacy-utility frontier, not that it uniformly dominates all alternatives.
Our results show that PEFT configurations vary widely in both pairwise accuracy and membership leakage. VeRA and AdaLoRA have the lowest aggregate leakage and highest Pareto counts in this grid, while some
combinations of objective and adapter
still reach high privacy risk, especially for SFT and ORPO. PEFT can help navigate the privacy-utility frontier, but should be audited rather than assumed private.
Varying the LoRA rank in \Cref{fig:lora_rank} further suggests that adaptation capacity matters, since configurations with a lower rank often reduce measured leakage relative to 
configurations with higher capacity, though the effect is objective-dependent. VeRA and AdaLoRA are also consistent with this capacity-based interpretation, since both constrain the trainable update more strongly than standard LoRA. We provide the adapter-specific details and extended analysis in \Cref{app:hp_sensitivity,app:peft_privacy_utility}. %

\subsection{RQ5: What are the privacy-utility trade-offs of formal privacy guarantees?}
\label{sec:rq_dp}

\paragraph{Motivation.}
DP is the standard formal framework for privacy protection, but empirical leakage and utility can still vary with the objective, privacy budget, and data distribution. For preference-based post-training, the relevant trade-off can differ from pretraining or ordinary fine-tuning because the objectives use the preferred and dispreferred responses asymmetrically.

\paragraph{Summary of findings.}
DP-SGD creates different privacy-utility trade-offs across privacy budgets and objectives. 
Across the evaluated privacy budgets, all attacks remain close to random guessing, while utility varies widely. %

\paragraph{Detailed results.}
\Cref{fig:dp_privacy_utility} plots pairwise accuracy against \tprAtOneFpr for DP training with $\varepsilon\in\{0.1,1,10,100\}$.
DP-SGD clips the gradient of each record to the clipping norm $C$ before adding Gaussian noise (\Cref{app:related_dp}).
At our default clipping norm $C=0.001$, the TPR stays below $3\%$ across SFT, DPO, IPO, ORPO, and KTO, while pairwise accuracy ranges from roughly $51\%$ to $58\%$, so DP settings should be compared as privacy-utility trade-offs rather than by leakage alone. These trends also hold for $C\in\{0.1,1\}$ (\Cref{tab:dp_clipping_norm_tpr,tab:dp_clipping_norm_accuracy}). Lowering $\varepsilon$ reduces SFT leakage the most, at almost no change in utility. 
KTO, IPO, and DPO give the best privacy-utility trade-offs in the plotted range, reaching the highest pairwise accuracy at similar leakage.

\section{Discussion and Conclusion}
\label{sec:discussion_conclusion}

We benchmark membership privacy in preference-based post-training, treating the full preference record as the protected unit rather than reducing it to a single prompt-response sequence. Our results show that this distinction is essential. Audits based only on the preferred response, the dispreferred response, or a single scalar preference score can give incomplete risk estimates. In contrast, structure-aware audits that test both responses and their relation reveal membership signal that would otherwise be missed. Practical privacy evaluations should therefore report which part of the preference record is audited and should preserve the preferred/dispreferred structure of the data.

We also find that empirical leakage depends strongly on the post-training objective. Objectives that directly imitate the preferred response, or combine imitation with pairwise preference learning, expose the most membership signal in our main evaluation. Pairwise preference objectives vary substantially, with more regularized variants showing much lower leakage. MIAs against objectives based on binary feedback or
policy optimization against a reward model are close to random guessing.
These differences show that privacy risk depends on how the training objective uses the preferred and dispreferred responses, in addition to the dataset.

Finally, we study how training choices and privacy interventions shape the privacy-utility trade-off. Parameter-efficient fine-tuning changes both adaptation capacity and leakage, producing a wide range of outcomes across objectives and adapters. Differentially private training provides formal protection for complete preference records, but its utility cost highly depends on the objective and privacy budget. Controlled canaries further show that both mislabeled preference examples and high-entropy strings can create detectable membership evidence. Overall, our findings support privacy assessments that preserve preference-record structure, evaluate leakage together with utility, and account for the specific post-training objective and training paradigm.

\begin{ack}
FB has received funding from the European Research Council (ERC) under the European Union's Horizon Europe research and innovation programme (grant agreement No.~101220235).
This work was supported by Helmholtz AI computing resources (HAICORE) of the Helmholtz Association's Initiative and Networking Fund through Helmholtz AI. We also thank members of the SprintML group for their feedback. Responsibility for the content of this publication lies with the authors.
\end{ack}

\bibliographystyle{plainnat}
\bibliography{main}

@inproceedings{duan2024membership,
      title={Do Membership Inference Attacks Work on Large Language Models?}, 
      author={Michael Duan and Anshuman Suri and Niloofar Mireshghallah and Sewon Min and Weijia Shi and Luke Zettlemoyer and Yulia Tsvetkov and Yejin Choi and David Evans and Hannaneh Hajishirzi},
      year={2024},
      booktitle={Conference on Language Modeling (COLM)},
}

@inproceedings {carlini2019SecretSharer,
author = {Nicholas Carlini and Chang Liu and {\'U}lfar Erlingsson and Jernej Kos and Dawn Song},
title = {The Secret Sharer: Evaluating and Testing Unintended Memorization in Neural Networks},
booktitle = {28th USENIX Security Symposium (USENIX Security 19)},
year = {2019},
isbn = {978-1-939133-06-9},
address = {Santa Clara, CA},
pages = {267--284},
url = {https://www.usenix.org/conference/usenixsecurity19/presentation/carlini},
publisher = {USENIX Association},
month = aug
}

@inproceedings{carlini2021extracting,
  title={Extracting training data from large language models},
  author={Carlini, Nicholas and Tramer, Florian and Wallace, Eric and Jagielski, Matthew and Herbert-Voss, Ariel and Lee, Katherine and Roberts, Adam and Brown, Tom and Song, Dawn and Erlingsson, Ulfar and others},
  booktitle={30th USENIX Security Symposium (USENIX Security 21)},
  pages={2633--2650},
  year={2021}
}

@inproceedings{shi2024detecting,
title={Detecting Pretraining Data from Large Language Models},
author={Weijia Shi and Anirudh Ajith and Mengzhou Xia and Yangsibo Huang and Daogao Liu and Terra Blevins and Danqi Chen and Luke Zettlemoyer},
booktitle={The Twelfth International Conference on Learning Representations},
year={2024},
url={https://openreview.net/forum?id=zWqr3MQuNs}
}

@inproceedings{dwork2006calibrating,
  title={Calibrating noise to sensitivity in private data analysis},
  author={Dwork, Cynthia and McSherry, Frank and Nissim, Kobbi and Smith, Adam},
  booktitle={Theory of Cryptography: Third Theory of Cryptography Conference, TCC 2006, New York, NY, USA, March 4-7, 2006. Proceedings 3},
  pages={265--284},
  year={2006},
  organization={Springer}
}

@inproceedings{abadi2016deep,
  title={Deep learning with differential privacy},
  author={Abadi, Martin and Chu, Andy and Goodfellow, Ian and McMahan, H Brendan and Mironov, Ilya and Talwar, Kunal and Zhang, Li},
  booktitle={Proceedings of the 2016 ACM SIGSAC conference on computer and communications security},
  pages={308--318},
  year={2016}
}

@article{duan2023flocks,
  title={Flocks of stochastic parrots: Differentially private prompt learning for large language models},
  author={Duan, Haonan and Dziedzic, Adam and Papernot, Nicolas and Boenisch, Franziska},
  journal={Advances in Neural Information Processing Systems},
  volume={36},
  pages={76852--76871},
  year={2023}
}

@inproceedings{lilarge2022,
  title={Large Language Models Can Be Strong Differentially Private Learners},
  author={Li, Xuechen and Tramer, Florian and Liang, Percy and Hashimoto, Tatsunori},
  booktitle={International Conference on Learning Representations},
  year={2022}
}

@inproceedings{barbero2025extracting,
  title={Extracting alignment data in open models},
  author={Barbero, Federico and Gu, Xiangming and Choquette-Choo, Christopher A and Sitawarin, Chawin and Jagielski, Matthew and Yona, Itay and Veli{\v{c}}kovi{\'c}, Petar and Shumailov, Ilia and Hayes, Jamie},
  booktitle={Proceedings of the 43rd International Conference on Machine Learning},
  series={Proceedings of Machine Learning Research},
  volume={306},
  pages={6630--6655},
  year={2026}
}

@inproceedings{hayes2025rlhfmemorization,
  title={Measuring memorization in {RLHF} for code completion},
  author={Hayes, Jamie and Shumailov, Ilia and Porter, Billy and Pappu, Aneesh},
  booktitle={International Conference on Learning Representations},
  volume={2025},
  pages={12938--12966},
  year={2025}
}

@inproceedings{hayesexploring,
  title={Exploring the limits of strong membership inference attacks on large language models},
  author={Hayes, Jamie and Shumailov, Ilia and Choquette-Choo, Christopher A and Jagielski, Matthew and Kaissis, Georgios and Nasr, Milad and Annamalai, Meenatchi Sundaram Muthu Selva and Mireshghallah, Niloofar and Shilov, Igor and Meeus, Matthieu and others},
  booktitle={The Thirty-ninth Annual Conference on Neural Information Processing Systems},
 year={2025}
}

@InProceedings{fengexposing,
  title = 	 {Exposing Privacy Gaps: Membership Inference Attack on Preference Data for LLM Alignment},
  author =       {Feng, Qizhang and Kasa, Siva Rajesh and KASA, SANTHOSH KUMAR and Yun, Hyokun and Teo, Choon Hui and Bodapati, Sravan Babu},
  booktitle = 	 {Proceedings of The 28th International Conference on Artificial Intelligence and Statistics},
  pages = 	 {5221--5229},
  year = 	 {2025},
  editor = 	 {Li, Yingzhen and Mandt, Stephan and Agrawal, Shipra and Khan, Emtiyaz},
  volume = 	 {258},
  series = 	 {Proceedings of Machine Learning Research},
  month = 	 {03--05 May},
  publisher =    {PMLR},
  url = 	 {https://proceedings.mlr.press/v258/feng25a.html},
}

@inproceedings{meeus2024copyright,
  title={Copyright Traps for Large Language Models},
  author={Meeus, Matthieu and Shilov, Igor and Faysse, Manuel and De Montjoye, Yves-Alexandre},
  booktitle={International Conference on Machine Learning},
  pages={35296--35309},
  year={2024},
  organization={PMLR}
}

@article{ouyang2022training,
  title={Training language models to follow instructions with human feedback},
  author={Ouyang, Long and Wu, Jeffrey and Jiang, Xu and Almeida, Diogo and Wainwright, Carroll and Mishkin, Pamela and Zhang, Chong and Agarwal, Sandhini and Slama, Katarina and Ray, Alex and others},
  journal={Advances in neural information processing systems},
  volume={35},
  pages={27730--27744},
  year={2022}
}

@article{rafailov2023direct,
  title={Direct preference optimization: Your language model is secretly a reward model},
  author={Rafailov, Rafael and Sharma, Archit and Mitchell, Eric and Manning, Christopher D and Ermon, Stefano and Finn, Chelsea},
  journal={Advances in neural information processing systems},
  volume={36},
  pages={53728--53741},
  year={2023}
}

@inproceedings{azar2024general,
  title={A general theoretical paradigm to understand learning from human preferences},
  author={Azar, Mohammad Gheshlaghi and Guo, Zhaohan Daniel and Piot, Bilal and Munos, Remi and Rowland, Mark and Valko, Michal and Calandriello, Daniele},
  booktitle={International Conference on Artificial Intelligence and Statistics},
  pages={4447--4455},
  year={2024},
  organization={PMLR}
}

@inproceedings{hong2024orpo,
  title={ORPO: Monolithic Preference Optimization without Reference Model},
  author={Hong, Jiwoo and Lee, Noah and Thorne, James},
  booktitle={Proceedings of the 2024 Conference on Empirical Methods in Natural Language Processing},
  pages={11170--11189},
  year={2024}
}

@inproceedings{ethayarajh2024kto,
  title={Kto: Model alignment as prospect theoretic optimization},
  author={Ethayarajh, Kawin and Xu, Winnie and Muennighoff, Niklas and Jurafsky, Dan and Kiela, Douwe},
  booktitle={International Conference on Machine Learning},
  year={2024},
  organization={PMLR}
}

@article{shao2024deepseekmath,
  title={Deepseekmath: Pushing the limits of mathematical reasoning in open language models},
  author={Shao, Zhihong and Wang, Peiyi and Zhu, Qihao and Xu, Runxin and Song, Junxiao and Bi, Xiao and Zhang, Haowei and Zhang, Mingchuan and Li, YK and Wu, Yang and others},
  journal={arXiv preprint arXiv:2402.03300},
  year={2024}
}

@misc{zhang2025klregularizationdifferentiallyprivatebandits,
      title={{KL}-regularization Itself is Differentially Private in Bandits and {RLHF}}, 
      author={Yizhou Zhang and Kishan Panaganti and Laixi Shi and Juba Ziani and Adam Wierman},
      year={2025},
      eprint={2505.18407},
      archivePrefix={arXiv},
      primaryClass={cs.LG},
      url={https://arxiv.org/abs/2505.18407}, 
}

@inproceedings{
wu2025offline,
title={Offline and Online {KL}-Regularized {RLHF} under Differential Privacy},
author={Yulian Wu and Rushil Thareja and Praneeth Vepakomma and Francesco Orabona},
booktitle={Socially Responsible and Trustworthy Foundation Models at NeurIPS 2025},
year={2025},
url={https://openreview.net/forum?id=oFRYuSvlAe}
}

@article{zhou2023lima,
  title={Lima: Less is more for alignment},
  author={Zhou, Chunting and Liu, Pengfei and Xu, Puxin and Iyer, Srinivasan and Sun, Jiao and Mao, Yuning and Ma, Xuezhe and Efrat, Avia and Yu, Ping and Yu, Lili and others},
  journal={Advances in Neural Information Processing Systems},
  volume={36},
  pages={55006--55021},
  year={2023}
}

@inproceedings{mattern2023membership,
  title={Membership Inference Attacks against Language Models via Neighbourhood Comparison},
  author={Mattern, Justus and Mireshghallah, Fatemehsadat and Jin, Zhijing and Schoelkopf, Bernhard and Sachan, Mrinmaya and Berg-Kirkpatrick, Taylor},
  booktitle={Findings of the Association for Computational Linguistics: ACL 2023},
  pages={11330--11343},
  year={2023}
}

@inproceedings{
nasr2025scalable,
title={Scalable Extraction of Training Data from Aligned, Production Language Models},
author={Milad Nasr and Javier Rando and Nicholas Carlini and Jonathan Hayase and Matthew Jagielski and A. Feder Cooper and Daphne Ippolito and Christopher A. Choquette-Choo and Florian Tram{\`e}r and Katherine Lee},
booktitle={The Thirteenth International Conference on Learning Representations},
year={2025},
url={https://openreview.net/forum?id=vjel3nWP2a}
}

@article{team2025gemma,
  title={Gemma 3 technical report},
  author={Team, Gemma and Kamath, Aishwarya and Ferret, Johan and Pathak, Shreya and Vieillard, Nino and Merhej, Ramona and Perrin, Sarah and Matejovicova, Tatiana and Ram{\'e}, Alexandre and Rivi{\`e}re, Morgane and others},
  journal={arXiv preprint arXiv:2503.19786},
  year={2025}
}

@misc{qwen3technicalreport,
      title={Qwen3 Technical Report}, 
      author={Qwen Team},
      year={2025},
      eprint={2505.09388},
      archivePrefix={arXiv},
      primaryClass={cs.CL},
      url={https://arxiv.org/abs/2505.09388}, 
}

@article{bai2022training,
  title={Training a Helpful and Harmless Assistant with Reinforcement Learning from Human Feedback},
  author={Bai, Yuntao and Jones, Andy and Ndousse, Kamal and Askell, Amanda and Chen, Anna and DasSarma, Nova and Drain, Dawn and Fort, Stanislav and Ganguli, Deep and Henighan, Tom and others},
  journal={arXiv preprint arXiv:2204.05862},
  year={2022}
}

@article{grattafiori2024llama,
  title={The llama 3 herd of models},
  author={Grattafiori, Aaron and Dubey, Abhimanyu and Jauhri, Abhinav and Pandey, Abhinav and Kadian, Abhishek and Al-Dahle, Ahmad and Letman, Aiesha and Mathur, Akhil and Schelten, Alan and Vaughan, Alex and others},
  journal={arXiv preprint arXiv:2407.21783},
  year={2024}
}

@inproceedings{shokri2017membership,
  title={Membership inference attacks against machine learning models},
  author={Shokri, Reza and Stronati, Marco and Song, Congzheng and Shmatikov, Vitaly},
  booktitle={2017 IEEE symposium on security and privacy (SP)},
  pages={3--18},
  year={2017},
  organization={IEEE}
}

@inproceedings{
    zhang2025mink,
    title={Min-K\%++: Improved Baseline for Pre-Training Data Detection from Large Language Models},
    author={Jingyang Zhang and Jingwei Sun and Eric Yeats and Yang Ouyang and Martin Kuo and Jianyi Zhang and Hao Frank Yang and Hai Li},
    booktitle={The Thirteenth International Conference on Learning Representations},
    year={2025},
    url={https://openreview.net/forum?id=ZGkfoufDaU}
}

@inproceedings{rossi2025membership,
  title={Membership Inference Attacks on Sequence Models},
  author={Rossi, Lorenzo and Aerni, Michael and Zhang, Jie and Tram{\`e}r, Florian},
  booktitle={2025 IEEE Security and Privacy Workshops (SPW)},
  pages={98--110},
  year={2025},
  organization={IEEE}
}

@inproceedings{zarifzadeh2024low,
  title={Low-cost high-power membership inference attacks},
  author={Zarifzadeh, Sajjad and Liu, Philippe and Shokri, Reza},
  booktitle={Proceedings of the 41st International Conference on Machine Learning},
  pages={58244--58282},
  year={2024}
}

@article{schulman2017ppo,
  title={Proximal policy optimization algorithms},
  author={Schulman, John and Wolski, Filip and Dhariwal, Prafulla and Radford, Alec and Klimov, Oleg},
  journal={arXiv preprint arXiv:1707.06347},
  year={2017}
}

@inproceedings{carlini2022lira,
  author={Carlini, Nicholas and Chien, Steve and Nasr, Milad and Song, Shuang and Terzis, Andreas and Tramèr, Florian},
  booktitle={2022 IEEE Symposium on Security and Privacy (SP)}, 
  title={Membership Inference Attacks From First Principles}, 
  year={2022},
  pages={1897-1914},
  doi={10.1109/SP46214.2022.9833649}
}

@inproceedings{tao2025informia,
    title={(Token-Level) {\textbackslash}textbf\{Info{RMIA}\}: Stronger Membership Inference and Privacy Assessment for {LLM}s},
      author={Jiashu Tao and Reza Shokri},
    booktitle={The Fourteenth International Conference on Learning Representations},
    year={2026},
    url={https://openreview.net/forum?id=4KVeb0Vv13}
}

@misc{chiang2024chatbot,
    title={Chatbot Arena: An Open Platform for Evaluating LLMs by Human Preference},
    author={Wei-Lin Chiang and Lianmin Zheng and Ying Sheng and Anastasios Nikolas Angelopoulos and Tianle Li and Dacheng Li and Hao Zhang and Banghua Zhu and Michael Jordan and Joseph E. Gonzalez and Ion Stoica},
    year={2024},
    eprint={2403.04132},
    archivePrefix={arXiv},
    primaryClass={cs.AI}
}

@inproceedings{
cui2024ultrafeedback,
title={{ULTRAFEEDBACK}: Boosting Language Models with Scaled {AI} Feedback},
author={Ganqu Cui and Lifan Yuan and Ning Ding and Guanming Yao and Bingxiang He and Wei Zhu and Yuan Ni and Guotong Xie and Ruobing Xie and Yankai Lin and Zhiyuan Liu and Maosong Sun},
booktitle={Forty-first International Conference on Machine Learning},
year={2024},
url={https://openreview.net/forum?id=BOorDpKHiJ}
}

@inproceedings{
hu2021lora,
title={Lo{RA}: Low-Rank Adaptation of Large Language Models},
author={Edward J Hu and yelong shen and Phillip Wallis and Zeyuan Allen-Zhu and Yuanzhi Li and Shean Wang and Lu Wang and Weizhu Chen},
booktitle={International Conference on Learning Representations},
year={2022},
url={https://openreview.net/forum?id=nZeVKeeFYf9}
}

@article{kalajdzievski2023rank,
  title={A rank stabilization scaling factor for fine-tuning with lora},
  author={Kalajdzievski, Damjan},
  journal={arXiv preprint arXiv:2312.03732},
  year={2023}
}

@InProceedings{liu2024dora,
  title = 	 {{D}o{RA}: Weight-Decomposed Low-Rank Adaptation},
  author =       {Liu, Shih-Yang and Wang, Chien-Yi and Yin, Hongxu and Molchanov, Pavlo and Wang, Yu-Chiang Frank and Cheng, Kwang-Ting and Chen, Min-Hung},
  booktitle = 	 {Proceedings of the 41st International Conference on Machine Learning},
  pages = 	 {32100--32121},
  year = 	 {2024},
  editor = 	 {Salakhutdinov, Ruslan and Kolter, Zico and Heller, Katherine and Weller, Adrian and Oliver, Nuria and Scarlett, Jonathan and Berkenkamp, Felix},
  volume = 	 {235},
  series = 	 {Proceedings of Machine Learning Research},
  month = 	 {21--27 Jul},
  publisher =    {PMLR},
  url = 	 {https://proceedings.mlr.press/v235/liu24bn.html},
}

@inproceedings{
kopiczko2024vera,
title={Ve{RA}: Vector-based Random Matrix Adaptation},
author={Dawid Jan Kopiczko and Tijmen Blankevoort and Yuki M Asano},
booktitle={The Twelfth International Conference on Learning Representations},
year={2024},
url={https://openreview.net/forum?id=NjNfLdxr3A}
}

@inproceedings{
zhang2023adalora,
title={Adaptive Budget Allocation for Parameter-Efficient Fine-Tuning },
author={Qingru Zhang and Minshuo Chen and Alexander Bukharin and Pengcheng He and Yu Cheng and Weizhu Chen and Tuo Zhao},
booktitle={The Eleventh International Conference on Learning Representations },
year={2023},
url={https://openreview.net/forum?id=lq62uWRJjiY}
}

@inproceedings{
albert2025randlora,
title={RandLo{RA}: Full rank parameter-efficient fine-tuning of large models},
author={Paul Albert and Frederic Z. Zhang and Hemanth Saratchandran and Cristian Rodriguez-Opazo and Anton van den Hengel and Ehsan Abbasnejad},
booktitle={The Thirteenth International Conference on Learning Representations},
year={2025},
url={https://openreview.net/forum?id=Hn5eoTunHN}
}

@article{bhardwaj2024shira,
  title={Sparse High Rank Adapters},
  author={Bhardwaj, Kartikeya and Pandey, Nilesh and Priyadarshi, Sweta and Ganapathy, Viswanath and Kadambi, Shreya and Esteves, Rafael and Borse, Shubhankar and Whatmough, Paul and Garrepalli, Risheek and van Baalen, Mart and others},
  journal={Advances in Neural Information Processing Systems},
  volume={37},
  pages={13685--13715},
  year={2024}
}

@inproceedings{
bini2025delora,
title={Decoupling Angles and Strength in Low-rank Adaptation},
author={Massimo Bini and Leander Girrbach and Zeynep Akata},
booktitle={The Thirteenth International Conference on Learning Representations},
year={2025},
url={https://openreview.net/forum?id=X1U74IwuxG}
}

@inproceedings{
marek2026benchmarking,
title={Benchmarking Empirical Privacy Protection for Adaptations of Large Language Models},
author={Bart{\l}omiej Marek and Lorenzo Rossi and Vincent Hanke and Xun Wang and Michael Backes and Franziska Boenisch and Adam Dziedzic},
booktitle={The Fourteenth International Conference on Learning Representations},
year={2026},
url={https://openreview.net/forum?id=jY7fAo9rfK}
}

@inproceedings{yu2022differentially,
  title={Differentially Private Fine-tuning of Language Models},
  author={Yu, Da and Naik, Saurabh and Backurs, Arturs and Gopi, Sivakanth and Inan, Huseyin A and Kamath, Gautam and Kulkarni, Janardhan and Lee, Yin Tat and Manoel, Andre and Wutschitz, Lukas and others},
  booktitle={International Conference on Learning Representations},
  year={2022}
}

@inproceedings{wu2024privacy,
  title={Privacy-Preserving In-Context Learning for Large Language Models},
  author={Wu, Tong and Panda, Ashwinee and Wang, Jiachen T and Mittal, Prateek},
  booktitle={The Twelfth International Conference on Learning Representations},
  year={2024}
}

@inproceedings{zhu2024privauditor,
title={PrivAuditor: Benchmarking Data Protection Vulnerabilities in {LLM} Adaptation Techniques},
author={Derui Zhu and Dingfan Chen and Xiongfei Wu and Jiahui Geng and Zhuo Li and Jens Grossklags and Lei Ma},
booktitle={The Thirty-eight Conference on Neural Information Processing Systems Datasets and Benchmarks Track},
year={2024},
url={https://openreview.net/forum?id=VpkfxuVXwx}
}

@inproceedings{feldman2020does,
  title={Does learning require memorization? a short tale about a long tail},
  author={Feldman, Vitaly},
  booktitle={Proceedings of the 52nd Annual ACM SIGACT Symposium on Theory of Computing},
  pages={954--959},
  year={2020}
}

@inproceedings{wu2024privately,
  title={Privately aligning language models with reinforcement learning},
  author={Wu, Fan and Inan, Huseyin and Backurs, Arturs and Chandrasekaran, Varun and Kulkarni, Janardhan and Sim, Robert},
  booktitle={International Conference on Learning Representations},
  volume={2024},
  pages={16630--16648},
  year={2024}
}

\clearpage
\newpage
\appendix
\appendix

\section{Extended Related Work}
\label{app:extended_related_work}

\subsection{Post-Training Objectives}
\label{app:post_training_objectives}

\paragraph{Supervised fine-tuning.}
SFT~\citep{ouyang2022training} adapts a pretrained language model to follow instructions by minimizing the negative log-likelihood on supervised input--output pairs. Given a dataset $\mathcal D$ of prompts $x$ and reference responses $y$, the objective is
\begin{equation}
L_{\mathrm{SFT}}=-\mathbb{E}_{(x,y)\sim \mathcal D}\sum_{t=1}^{|y|}\log \pi_\theta(y_t\mid x,y_{<t}).
\end{equation}
In our setting, SFT is the single-response baseline for the preference-based comparisons.

\paragraph{Direct preference optimization.}
DPO~\citep{rafailov2023direct} optimizes a logistic loss on the reference-relative log-likelihood gap between a preferred response $y_w$ and a dispreferred response $y_l$:
\begin{equation}
L_{\mathrm{DPO}}=-\mathbb{E}_{(x,y_w,y_l)\sim \mathcal D}\log \sigma\!\left(\beta\Big[\log \tfrac{\pi_\theta(y_w\mid x)}{\pi_{\mathrm{ref}}(y_w\mid x)}-\log \tfrac{\pi_\theta(y_l\mid x)}{\pi_{\mathrm{ref}}(y_l\mid x)}\Big]\right).
\end{equation}
DPO is central here because its training signal depends directly on the relation between the preferred and dispreferred responses.

\paragraph{Identity preference optimization.}
IPO~\citep{azar2024general} uses the same reference-relative preference gap as DPO but replaces the logistic loss with a squared loss:
\begin{equation}
L_{\mathrm{IPO}}=\mathbb{E}_{(x,y_w,y_l)\sim \mathcal D}\left(\log \tfrac{\pi_\theta(y_w\mid x)}{\pi_{\mathrm{ref}}(y_w\mid x)}-\log \tfrac{\pi_\theta(y_l\mid x)}{\pi_{\mathrm{ref}}(y_l\mid x)}-\tfrac{1}{\tau}\right)^2.
\end{equation}
This gives a preference-based objective with different curvature but the same pairwise structure.

\paragraph{Odds ratio preference optimization.}
ORPO~\citep{hong2024orpo} combines supervised imitation on the preferred response with an odds-ratio term that contrasts the preferred and dispreferred responses:
\begin{equation}
L_{\mathrm{ORPO}}=\mathbb{E}_{(x,y_w,y_l)\sim \mathcal D}\left[-\log \pi_\theta(y_w\mid x)-\lambda\log \sigma\!\left(\log \tfrac{\mathrm{odds}_\theta(y_w\mid x)}{\mathrm{odds}_\theta(y_l\mid x)}\right)\right].
\end{equation}
Because ORPO mixes imitation and pairwise preference learning, it is useful for comparing single-response and preference-aware membership signals.

\paragraph{Kahneman--Tversky optimization.}
KTO~\citep{ethayarajh2024kto} converts preference data into binary desirable and undesirable examples and optimizes a prospect-theoretic value function. Writing $s\in\{+1,-1\}$ for the label and $r_\theta(x,y)=\log \tfrac{\pi_\theta(y\mid x)}{\pi_{\mathrm{ref}}(y\mid x)}$, the objective is
\begin{equation}
L_{\mathrm{KTO}}=-\mathbb{E}_{(x,y,s)\sim \mathcal D}v\bigl(s\cdot (r_\theta(x,y)-r_0(x))\bigr),
\end{equation}
where $v(\cdot)$ is the Kahneman--Tversky value function and $r_0(x)$ is a
reference point estimated from the batch. KTO uses the same membership evaluation protocol as the other objectives, but its batch-dependent reference point requires the KTO-specific DP construction in \Cref{app:dp_kto}.

\paragraph{Proximal policy optimization.}
PPO~\citep{schulman2017ppo} is a policy-gradient method used in reinforcement learning from human feedback. With policy ratio $r_t(\theta)=\pi_\theta(a_t\mid s_t)/\pi_{\theta_{\mathrm{old}}}(a_t\mid s_t)$ and advantage estimate $\hat A_t$, PPO optimizes the clipped surrogate objective
\begin{equation}
L_{\mathrm{PPO}}=\mathbb{E}_t\Big[\min\big(r_t(\theta)\hat A_t,\;\mathrm{clip}(r_t(\theta),1-\epsilon,1+\epsilon)\hat A_t\big)\Big].
\end{equation}
In our evaluation, a learned reward model trained on the preference data supplies the reward signal.

\paragraph{Group relative policy optimization.}
GRPO~\citep{shao2024deepseekmath} normalizes rewards across multiple sampled responses for the same prompt and avoids a separate value function. With grouped advantage estimate $\hat A_t^{\mathrm{group}}$, a generic form of the objective is
\begin{equation}
L_{\mathrm{GRPO}}=\mathbb{E}\big[r_t(\theta)\hat A_t^{\mathrm{group}}-\beta\,\mathrm{KL}(\pi_\theta\,\|\,\pi_{\mathrm{ref}})\big].
\end{equation}
GRPO is relevant because it remains comparative while changing how the reward signal is aggregated.

\subsection{DP and DP-SGD}
\label{app:related_dp}

DP~\citep{dwork2006calibrating} is the standard formal framework for releasing training artifacts with a worst-case privacy guarantee. It bounds how much the output distribution of a randomized algorithm can change when one protected record is added or removed. In neural language modeling, the canonical training mechanism is DP-SGD~\citep{abadi2016deep}, which clips per-example gradients and adds calibrated Gaussian noise to each update. Prior work applies this idea to private LLM fine-tuning and prompt-based adaptation~\citep{lilarge2022,yu2022differentially,duan2023flocks,wu2024privacy}. These works highlight the same basic trade-off we study empirically: DP gives a formal guarantee over complete preference records, while clipping, noise, and per-example gradient computation can change both utility and training cost.

In our setting, the protected record is the complete preference tuple $z=(x,y_w,y_l)$. Let $\mathcal Z$ denote the universe of such records, and let $D\in\mathcal Z^N$ be a post-training dataset. We use add/remove adjacency over complete preference records: $D\simeq D'$ if one dataset can be obtained from the other by adding or removing one complete preference record. A randomized training algorithm $M:\mathcal Z^N\rightarrow\Theta$ is $(\varepsilon,\delta)$-DP if, for every adjacent pair $D\simeq D'$ and every measurable set of model parameters $E\subseteq\Theta$,
\begin{equation}
\Pr[M(D)\in E]\leq e^\varepsilon \Pr[M(D')\in E]+\delta .
\end{equation}
Thus the protected unit in this work is the full preference record, even when a particular objective, such as SFT, reads only the preferred response during optimization. The guarantee is closed under post-processing: once the training algorithm has released a private model, any deterministic or randomized computation on that model remains protected by the same $(\varepsilon,\delta)$ guarantee.

We instantiate this guarantee with Poisson-subsampled DP-SGD. At step $t$, each record is sampled independently with probability $q$, giving a Poisson batch $S_t$ and expected batch size $\bar m=qN$. For a per-record post-training loss $\ell_i(\theta)=\ell(\theta;z_i)$, the unclipped gradient is
\begin{equation}
g_i=\nabla_\theta \ell_i(\theta).
\end{equation}
The mechanism clips each record contribution to norm $C$,
\begin{equation}
\bar g_i=g_i\min\!\left(1,\frac{C}{\|g_i\|_2}\right),
\end{equation}
and releases the noisy mean
\begin{equation}
\tilde g_t=\frac{1}{\bar m}\sum_{i\in S_t}\bar g_i+
\mathcal N\!\left(0,\sigma_g^2\left(\frac{C}{\bar m}\right)^2I\right).
\end{equation}
Under add/remove adjacency, the fixed-batch sensitivity of the mean clipped gradient is $C/\bar m$. The noise multiplier $\sigma_g$, sampling rate $q$, and number of update steps determine the final $\varepsilon$ for a fixed $\delta$ through an accountant for the subsampled Gaussian mechanism. The model update is post-processing of $\tilde g_t$, so privacy composes over training steps through the accountant.

SFT, DPO, IPO, and ORPO fit this mechanism once the complete preference record is fixed: each sampled record contributes an objective-specific per-record loss and gradient. KTO is handled separately because its loss uses a batch-dependent reference point. \Cref{app:dp_kto} gives the private cyclic release used for that reference quantity before the gradient step is computed. %
PPO and GRPO are not included in the DP experiments in this paper. We use DP-SGD as the formal privacy mechanism and test whether strong MIAs can still detect residual membership.

\subsection{PEFT Methods}
\label{app:related_peft}

PEFT methods constrain the update applied to a pretrained model. For a linear layer with frozen pretrained weight $W_0\in\mathbb R^{d_{\mathrm{out}}\times d_{\mathrm{in}}}$, full fine-tuning learns an unconstrained update $\Delta W$ and uses $W_0+\Delta W$. PEFT instead restricts $\Delta W$ to a lower-dimensional or structured family. This reduces memory and compute and changes the effective capacity available for fitting individual records. Unlike DP-SGD, PEFT is not a formal privacy mechanism. We use it as an empirical modification of the privacy-utility frontier.

\paragraph{LoRA.}
LoRA~\citep{hu2021lora} freezes $W_0$ and learns
\begin{equation}
\Delta W=\frac{\alpha}{r}BA,
\end{equation}
where $A\in\mathbb R^{r\times d_{\mathrm{in}}}$, $B\in\mathbb R^{d_{\mathrm{out}}\times r}$, $r$ is the rank, and $\alpha$ is a scaling parameter. The rank controls both trainable parameter count and the dimension of the update subspace.

\paragraph{RSLoRA.}
RSLoRA~\citep{kalajdzievski2023rank} changes the LoRA scaling rule, commonly replacing $\alpha/r$ with $\alpha/\sqrt r$. This stabilizes the effective update scale as rank changes.

\paragraph{DoRA.}
DoRA~\citep{liu2024dora} decomposes adaptation into magnitude and direction components. The low-rank update primarily adjusts direction, while a separate magnitude term changes the weight norm.

\paragraph{VeRA.}
VeRA~\citep{kopiczko2024vera} uses frozen random projection matrices and trains compact scaling vectors. This sharply reduces the number of trainable parameters while retaining a structured random adapter basis.

\paragraph{AdaLoRA.}
AdaLoRA~\citep{zhang2023adalora} allocates a rank budget adaptively across layers during training. The method can concentrate capacity in layers where the low-rank update appears most useful.

\paragraph{RandLoRA.}
RandLoRA~\citep{albert2025randlora} uses randomized low-rank structure to obtain a PEFT update with broader effective rank. It changes the adapter basis while keeping trainable parameter count low.

\paragraph{ShiRA.}
ShiRA~\citep{bhardwaj2024shira} uses sparse high-rank adapters rather than dense low-rank factors. It separates rank from trainable density, making it useful for distinguishing rank from parameter count.

\paragraph{DeLoRA.}
DeLoRA~\citep{bini2025delora} decouples angular and strength components in low-rank adaptation. This changes how update direction and update magnitude are represented during fine-tuning.

These distinctions matter because the privacy signal measured by MIAs is sensitive to how far and in which directions a model can move toward individual training records. Our PEFT experiments compare adapters under the same target examples, metrics, and reference-model protocol used for full fine-tuning, varying only the adaptation parameterization.

\section{Scalar Preference-Margin and Anchor Invariance}

\label{app:anchor_invariance}

This appendix formalizes why the fixed anchor policy in the scalar preference-margin statistic can be removed without changing the scores of the reference-based MIAs considered in this work.

For a target example $z=(x,y_w,y_l)$, define
\begin{equation}
u_\theta(z) = \bigl(\log p_\theta(y_w\mid x)-\log p_0(y_w\mid x)\bigr)-\bigl(\log p_\theta(y_l\mid x)-\log p_0(y_l\mid x)\bigr)
\end{equation}
and
\begin{equation}
\tilde u_\theta(z)=\log p_\theta(y_w\mid x)-\log p_\theta(y_l\mid x).
\end{equation}
Let $c(z)=\log p_0(y_w\mid x)-\log p_0(y_l\mid x)$. Then $u_\theta(z)=\tilde u_\theta(z)-c(z)$, where $c(z)$ is fixed for the target example and does not depend on the model $\theta$.
\Cref{lem:anchor_invariance} states the resulting invariance property for LiRA, RMIA, and InfoRMIA.

\begin{lemma}[Anchor invariance]
\label{lem:anchor_invariance}
Fix a target example $z$. Let every target and reference statistic $\tilde u_\theta(z)$ be replaced by $u_\theta(z)=\tilde u_\theta(z)-c(z)$ for the same constant $c(z)$. The LiRA, RMIA, and InfoRMIA membership scores computed from these statistics are unchanged.
\end{lemma}

\begin{proof}
For LiRA, let $\{\tilde u_j^{\mathrm{in}}\}$ and $\{\tilde u_j^{\mathrm{out}}\}$ be the IN and OUT reference statistics, and let $\tilde u_*$ be the target statistic. LiRA fits location-equivariant density estimates to the two reference sets. For Gaussian LiRA, the transformed IN mean is $\mu_{\mathrm{in}}-c(z)$, the transformed OUT mean is $\mu_{\mathrm{out}}-c(z)$, and the variances are unchanged. Therefore
\begin{equation}
\frac{p_{\mathrm{in}}(\tilde u_*-c(z);\mu_{\mathrm{in}}-c(z),\sigma_{\mathrm{in}}^2)}{p_{\mathrm{out}}(\tilde u_*-c(z);\mu_{\mathrm{out}}-c(z),\sigma_{\mathrm{out}}^2)}
=
\frac{p_{\mathrm{in}}(\tilde u_*;\mu_{\mathrm{in}},\sigma_{\mathrm{in}}^2)}{p_{\mathrm{out}}(\tilde u_*;\mu_{\mathrm{out}},\sigma_{\mathrm{out}}^2)}.
\end{equation}
The LiRA score is unchanged.

For RMIA and InfoRMIA, the scalar statistic enters through model-relative likelihood ratios. Replacing $\tilde u_\theta(z)$ by $u_\theta(z)$ multiplies every exponentiated statistic by the same positive factor $\exp(-c(z))$. This factor appears in both the target term and every population-normalization term for the fixed $z$. All normalized ratios are therefore unchanged. RMIA is a deterministic function of these normalized ratios and InfoRMIA applies a deterministic information correction to the same normalized quantities. Their scores are unchanged.
\end{proof}

\section{Reference-Model Evaluation for PPO and GRPO}
\label{app:rl_eval}

This appendix describes how PPO and GRPO are evaluated under the same membership game as the other post-training objectives. The key point is that the target example remains the original preference example even though policy optimization uses generated responses and reward-model scores.

For each setting, we train one reward model on the corresponding preference dataset and use it for the target model and all reference models in that setting. The reward model is treated as a fixed component of the training procedure, so the membership claim for PPO and GRPO is conditional on that reward model and concerns whether the target preference record was included in the
data used to train the policy. The reference models differ through the data used to train their policies, which are sampled by the same inclusion rule used in the rest of the evaluation. During policy optimization, prompts are used to sample responses and the reward model supplies the scalar reward. During membership evaluation, the MIA is always evaluated on the original target example $(x,y_w,y_l)$. This keeps the target examples, utility metric, and reference-model protocol aligned across SFT, direct preference objectives, PPO, and GRPO.

The four record statistics also apply to PPO and GRPO. DPO, IPO, ORPO, and KTO train the model to assign higher likelihood to the preferred response than to the dispreferred response, and SFT raises the likelihood of the preferred response. PPO and GRPO pursue the same preference through the reward model, which is trained to prefer $y_w$ over $y_l$, so a policy that fits its training prompts shifts the likelihoods that these statistics measure. \citet{fengexposing} further show theoretically that PREMIA, whose preference margin we use as the scalar preference-margin statistic, is a valid MIA for both PPO and DPO.

\section{Full MIA Comparison on the Main Evaluation Set}
\label{app:full_method_comparison}

\begin{figure}[t]
\centering
\includegraphics[width=0.8\linewidth]{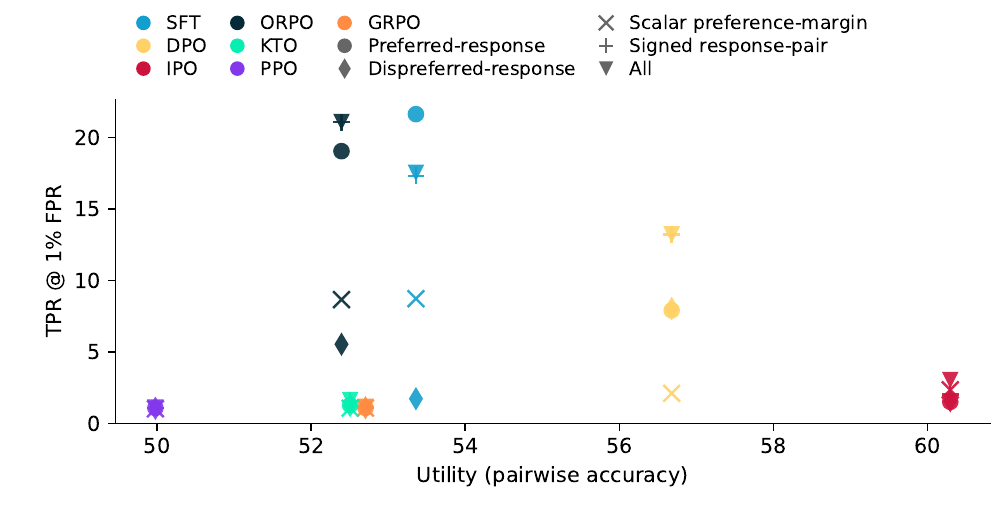}
\caption{\textbf{Record statistic changes measured privacy at the same utility.} Average pairwise accuracy against average \tprAtOneFpr for the main record statistics.}
\label{fig:attack_utility_privacy_appendix}
\end{figure}

This appendix collects the attack-instance comparison used by the main analysis. \Cref{fig:attack_utility_privacy_appendix} plots the record-statistic privacy-utility view. \Cref{tab:full_method_comparison} reports the corresponding attack instances.

\begin{table*}[t]
\centering
\small
\caption{\textbf{Full attack-instance breakdown.} Average \tprAtOneFpr on the main evaluation set. Rows are attack instances, columns are post-training objectives, and entries report mean $\pm$ SE.}
\label{tab:full_method_comparison}
\resizebox{\textwidth}{!}{\begin{tabular}{lllllllll}
\toprule
Attack & SFT & DPO & IPO & ORPO & KTO & PPO & GRPO & All \\
\midrule
LiRA Preferred-response & 10.3 $\pm$ 2.4 & 2.6 $\pm$ 0.4 & 1.0 $\pm$ 0.0 & 9.9 $\pm$ 2.6 & 1.0 $\pm$ 0.0 & \textbf{1.1 $\pm$ 0.0} & \textbf{1.0 $\pm$ 0.0} & 3.8 $\pm$ 0.5 \\
RMIA Preferred-response & \textbf{21.6 $\pm$ 3.6} & 7.9 $\pm$ 1.0 & 1.5 $\pm$ 0.1 & 19.0 $\pm$ 3.4 & 1.2 $\pm$ 0.1 & 1.0 $\pm$ 0.1 & \textbf{1.0 $\pm$ 0.0} & \textbf{7.6 $\pm$ 0.7} \\
InfoRMIA Preferred-response & 21.1 $\pm$ 3.6 & 6.8 $\pm$ 1.0 & 1.3 $\pm$ 0.1 & 18.6 $\pm$ 3.4 & 1.2 $\pm$ 0.1 & 1.0 $\pm$ 0.0 & \textbf{1.0 $\pm$ 0.0} & 7.3 $\pm$ 0.7 \\
\midrule
LiRA Dispreferred-response & 1.2 $\pm$ 0.0 & 2.9 $\pm$ 0.4 & 1.0 $\pm$ 0.0 & 2.2 $\pm$ 0.4 & 1.0 $\pm$ 0.0 & 1.0 $\pm$ 0.0 & \textbf{1.0 $\pm$ 0.0} & 1.5 $\pm$ 0.1 \\
RMIA Dispreferred-response & 1.7 $\pm$ 0.1 & 8.0 $\pm$ 1.2 & 1.6 $\pm$ 0.1 & 5.4 $\pm$ 1.3 & 1.2 $\pm$ 0.1 & 1.0 $\pm$ 0.0 & \textbf{1.0 $\pm$ 0.0} & 2.8 $\pm$ 0.3 \\
InfoRMIA Dispreferred-response & 1.7 $\pm$ 0.1 & 6.8 $\pm$ 1.1 & 1.4 $\pm$ 0.1 & 4.6 $\pm$ 1.1 & 1.1 $\pm$ 0.1 & 1.0 $\pm$ 0.0 & \textbf{1.0 $\pm$ 0.0} & 2.5 $\pm$ 0.2 \\
\midrule
LiRA Scalar preference-margin & 6.2 $\pm$ 1.8 & 1.2 $\pm$ 0.1 & 1.6 $\pm$ 0.2 & 6.9 $\pm$ 1.8 & 1.0 $\pm$ 0.0 & 1.0 $\pm$ 0.0 & \textbf{1.0 $\pm$ 0.0} & 2.7 $\pm$ 0.4 \\
RMIA Scalar preference-margin & 8.6 $\pm$ 2.1 & 1.9 $\pm$ 0.2 & \textbf{2.3 $\pm$ 0.2} & 8.4 $\pm$ 1.9 & 1.0 $\pm$ 0.0 & 1.0 $\pm$ 0.0 & \textbf{1.0 $\pm$ 0.0} & 3.5 $\pm$ 0.4 \\
InfoRMIA Scalar preference-margin & 8.6 $\pm$ 2.1 & 2.0 $\pm$ 0.3 & 2.2 $\pm$ 0.3 & 7.2 $\pm$ 1.4 & 1.0 $\pm$ 0.0 & 1.0 $\pm$ 0.0 & \textbf{1.0 $\pm$ 0.0} & 3.3 $\pm$ 0.4 \\
\midrule
LiRA Signed response-pair & 7.6 $\pm$ 1.6 & 1.2 $\pm$ 0.0 & 1.0 $\pm$ 0.0 & 3.7 $\pm$ 0.8 & 1.0 $\pm$ 0.0 & 1.0 $\pm$ 0.0 & \textbf{1.0 $\pm$ 0.0} & 2.4 $\pm$ 0.3 \\
RMIA Signed response-pair & 14.3 $\pm$ 2.3 & 12.3 $\pm$ 1.7 & 2.0 $\pm$ 0.3 & \textbf{20.6 $\pm$ 3.0} & \textbf{1.6 $\pm$ 0.3} & 1.0 $\pm$ 0.0 & \textbf{1.0 $\pm$ 0.0} & 7.5 $\pm$ 0.6 \\
InfoRMIA Signed response-pair & 16.8 $\pm$ 2.7 & \textbf{13.0 $\pm$ 1.9} & 1.8 $\pm$ 0.2 & 18.3 $\pm$ 3.0 & 1.4 $\pm$ 0.2 & 1.0 $\pm$ 0.0 & \textbf{1.0 $\pm$ 0.0} & \textbf{7.6 $\pm$ 0.6} \\
\bottomrule
\end{tabular}
}
\end{table*}

\section{\texorpdfstring{Full MIA Comparison on Larger Models}{Full MIA Comparison on Larger Models}}
\label{app:large_model_comparison}

This appendix repeats the full attack-instance breakdown on the subset of larger models, which contains Qwen3-4B, Qwen3-8B, and Qwen3-32B. PPO, GRPO, and KTO are omitted from this subset for computational reasons.
We use these results to check whether the attack-instance comparison observed in the main evaluation persists for larger Qwen3 models.
\Cref{tab:large_model_comparison} reports this comparison  for Qwen3-4B and Qwen3-8B.
To test a further increase in scale, we additionally evaluate Qwen3-32B, four times larger than Qwen3-8B, on Chatbot Arena with SFT, DPO, IPO, and ORPO, and report \tprAtOneFpr as the maximum over MIA scorers in \Cref{tab:large_model_32b_comparison}. Across the 16 combinations of record statistic and objective, the \tprAtOneFpr of Qwen3-32B agrees with the average over the models with at most 1.7B parameters on Chatbot Arena, with Spearman $\rho = 0.95$ ($p = 1.8 \times 10^{-8}$). The orderings of record statistics and objectives in the main evaluation are therefore largely preserved for Qwen3-32B.

\begin{table*}[t]
\centering
\small
\caption{\textbf{The attack-instance comparison persists on larger models.} Average \tprAtOneFpr on Qwen3-4B and Qwen3-8B. Rows are attack instances, columns are post-training objectives, and entries report mean $\pm$ SE. The standard errors are computed across models and datasets, and \Cref{app:large_model_breakdown} reports the standard errors over the reference models for a single model and dataset.}
\label{tab:large_model_comparison}
\begin{tabular}{llllll}
\toprule
Attack & SFT & DPO & IPO & ORPO & All \\
\midrule
LiRA Preferred-response & 18.8 $\pm$ 9.9 & 2.9 $\pm$ 1.0 & 1.2 $\pm$ 0.1 & 1.2 $\pm$ 0.1 & 6.0 $\pm$ 2.5 \\
RMIA Preferred-response & \textbf{25.7 $\pm$ 11.8} & 8.1 $\pm$ 3.0 & 4.7 $\pm$ 1.7 & 1.7 $\pm$ 0.2 & 10.0 $\pm$ 3.1 \\
InfoRMIA Preferred-response & 25.5 $\pm$ 11.9 & 7.3 $\pm$ 2.6 & 4.3 $\pm$ 1.6 & 1.5 $\pm$ 0.1 & 9.7 $\pm$ 3.1 \\
\midrule
LiRA Dispreferred-response & 1.4 $\pm$ 0.2 & 3.0 $\pm$ 1.3 & 1.1 $\pm$ 0.1 & 1.0 $\pm$ 0.0 & 1.6 $\pm$ 0.3 \\
RMIA Dispreferred-response & 3.5 $\pm$ 1.0 & 9.1 $\pm$ 3.3 & 5.4 $\pm$ 2.0 & 1.3 $\pm$ 0.1 & 4.8 $\pm$ 1.0 \\
InfoRMIA Dispreferred-response & 3.4 $\pm$ 1.0 & 7.6 $\pm$ 3.1 & 4.7 $\pm$ 1.8 & 1.0 $\pm$ 0.0 & 4.2 $\pm$ 0.9 \\
\midrule
LiRA Scalar preference-margin & 17.8 $\pm$ 8.7 & 1.6 $\pm$ 0.4 & 1.7 $\pm$ 0.2 & 1.1 $\pm$ 0.1 & 5.6 $\pm$ 2.2 \\
RMIA Scalar preference-margin & 19.9 $\pm$ 8.7 & 2.9 $\pm$ 1.1 & 2.9 $\pm$ 0.4 & 1.4 $\pm$ 0.1 & 6.8 $\pm$ 2.2 \\
InfoRMIA Scalar preference-margin & 20.0 $\pm$ 8.7 & 2.5 $\pm$ 0.8 & 2.8 $\pm$ 0.3 & 1.7 $\pm$ 0.2 & 6.8 $\pm$ 2.2 \\
\midrule
LiRA Signed response-pair & 17.5 $\pm$ 8.6 & 2.0 $\pm$ 0.5 & 1.3 $\pm$ 0.1 & 1.1 $\pm$ 0.1 & 5.5 $\pm$ 2.2 \\
RMIA Signed response-pair & 16.8 $\pm$ 5.8 & \textbf{12.0 $\pm$ 3.8} & \textbf{7.5 $\pm$ 3.1} & \textbf{1.8 $\pm$ 0.2} & 9.5 $\pm$ 1.9 \\
InfoRMIA Signed response-pair & 20.9 $\pm$ 8.8 & 11.6 $\pm$ 4.1 & 6.8 $\pm$ 2.8 & 1.4 $\pm$ 0.1 & \textbf{10.2 $\pm$ 2.5} \\
\bottomrule
\end{tabular}

\end{table*}

\begin{table}[t]
\centering
\small
\caption{\textbf{The record-statistic and objective orderings persist at 32B.} \tprAtOneFpr on Qwen3-32B trained on Chatbot Arena. Rows are record statistics, columns are post-training objectives, and each entry is the maximum over MIA scorers.}
\label{tab:large_model_32b_comparison}
\begin{tabular}{lllll}
\toprule
Record statistic & SFT & DPO & IPO & ORPO \\
\midrule
Preferred-response & \textbf{32.3} & 6.7 & 1.1 & 16.3 \\
Dispreferred-response & 1.3 & 6.3 & 1.1 & 1.2 \\
Scalar preference-margin & 2.2 & 1.3 & \textbf{3.4} & 2.1 \\
Signed response-pair & 27.8 & \textbf{26.0} & 1.1 & \textbf{19.0} \\
\bottomrule
\end{tabular}

\end{table}

\section{Preferred and Dispreferred Responses}
\label{app:preferred_dispreferred}

\begin{figure}[t]
\centering
\includegraphics[width=\linewidth]{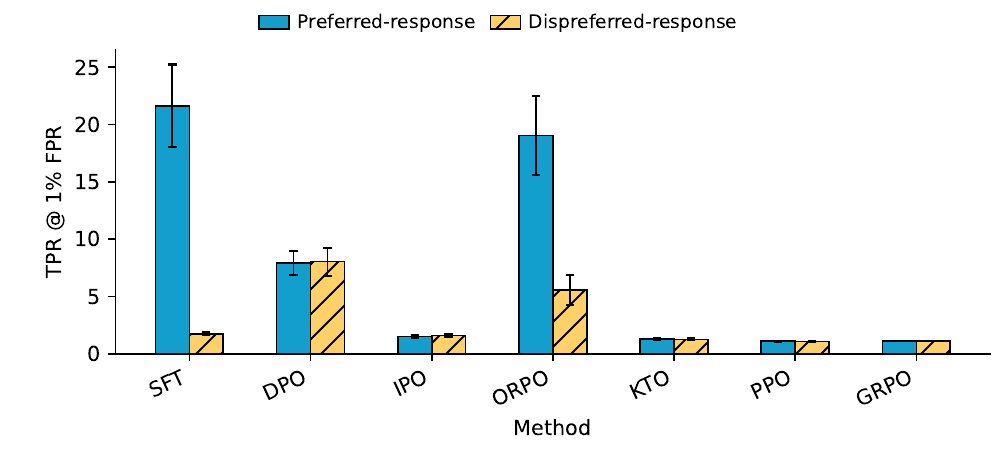}
\caption{\textbf{Preferred-response leakage is strongest for SFT and ORPO.} The figure compares the preferred-response and dispreferred-response statistics. Preferred responses dominate for SFT and ORPO, while DPO, IPO, KTO, PPO, and GRPO are closer to parity.}
\label{fig:preferred_dispreferred_tpr_appendix}
\end{figure}

\begin{figure}[t]
\centering
\includegraphics[width=\linewidth]{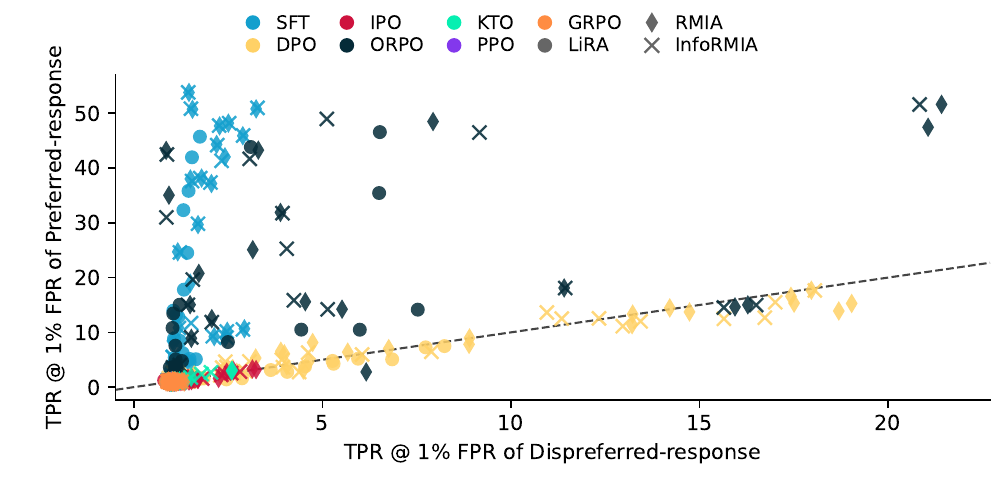}
\caption{\textbf{SFT and ORPO drive preferred-response dominance.} The figure compares \tprAtOneFpr for preferred-response and dispreferred-response scores across evaluated configurations. Points above the diagonal indicate stronger leakage from the preferred response, while points below the diagonal indicate stronger leakage from the dispreferred  response. Most objectives lie near parity or slightly favor the dispreferred response, except SFT and ORPO.}
\label{fig:preferred_dispreferred_scatter}
\end{figure}

\begin{figure}[t]
\centering
\includegraphics[width=\linewidth]{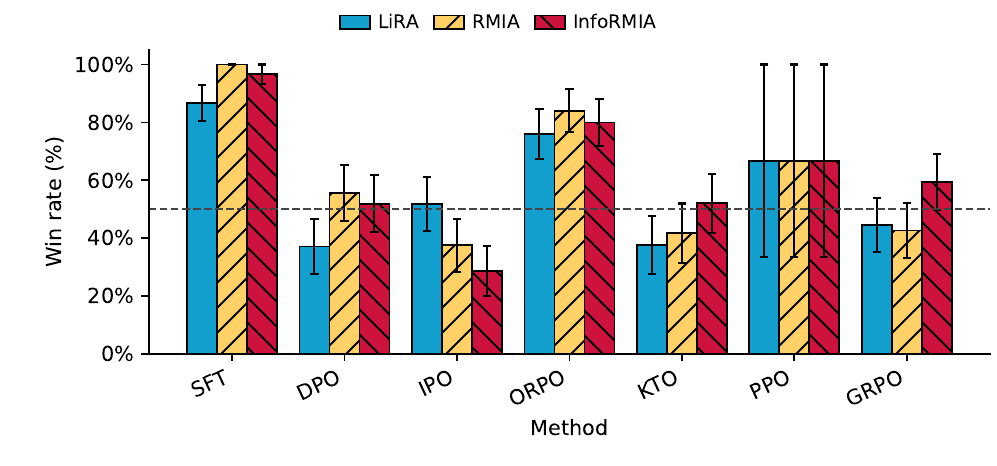}
\caption{\textbf{The preferred response carries more membership signal under every MIA scorer for SFT, ORPO, and PPO.} The PPO win rate has a large standard error.
Fraction of comparisons at FPR $=1\%$ in which the preferred-response statistic carries more membership signal than the dispreferred-response statistic, for each MIA scorer.}
\label{fig:appendix_rq3_preferred_winrate_by_attack_type}
\end{figure}

This appendix provides the full diagnostics of the asymmetry between the two responses. \Cref{fig:preferred_dispreferred_tpr_appendix} compares the average preferred-response and dispreferred-response leakage by objective. \Cref{fig:preferred_dispreferred_scatter} gives the pointwise view: each point compares the preferred-response and dispreferred-response score for one evaluated configuration. \Cref{fig:appendix_rq3_preferred_winrate_by_attack_type} separates the same preferred-response win-rate comparison by MIA scorer. For most post-training objectives, leakage lies near the diagonal or has a small edge toward the dispreferred response; SFT and ORPO are the main exceptions, with much stronger preferred-response leakage.

\section{Sequence-Length Sensitivity}
\label{app:sequence_length}

\begin{figure}[t]
\centering
\includegraphics[width=\linewidth]{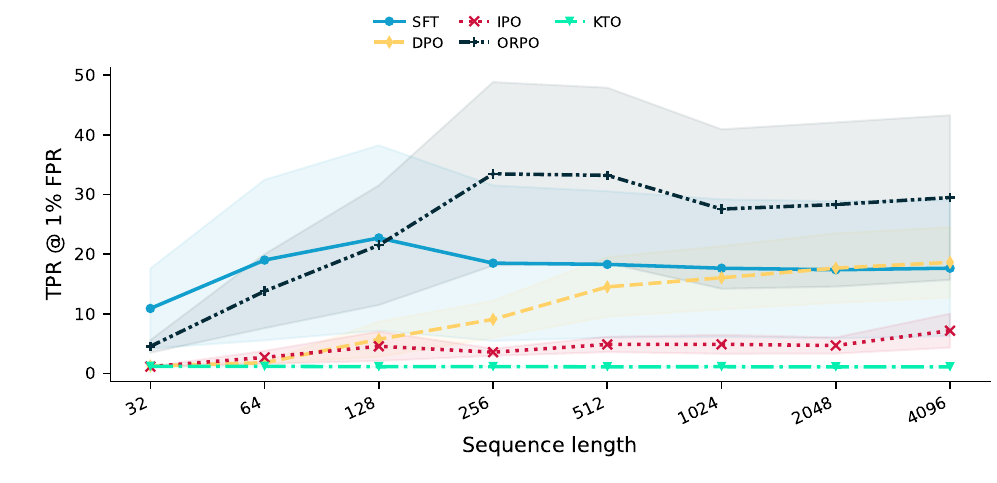}
\caption{\textbf{Larger sequence length affects each post-training objective differently.} The plot reports \tprAtOneFpr versus maximum training sequence length for each objective.}
\label{fig:sequence_length_tpr_main}
\end{figure}

\begin{figure}[t]
\centering
\includegraphics[width=\linewidth]{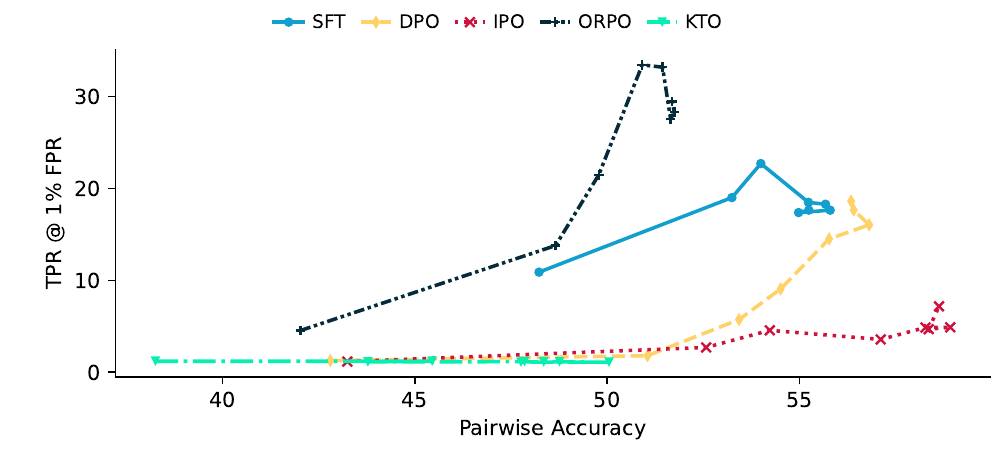}
\caption{\textbf{Sequence length changes the privacy-utility trade-off.} Pairwise accuracy and \tprAtOneFpr across maximum training sequence lengths. The leakage pattern depends on the post-training objective and the utility achieved at that length.}
\label{fig:sequence_length}
\end{figure}

This appendix reports the privacy-utility trade-off for the sequence-length sensitivity analysis. \Cref{fig:sequence_length_tpr_main}
varies the maximum training sequence length from 32 to 4096 tokens, keeping the model and all other hyperparameters fixed.
\tprAtOneFpr generally rises with sequence length  and then plateaus. SFT leaks the most up to 128 tokens, ORPO leaks the most from 256 tokens onward,
and KTO remains near random guessing at every length.
\Cref{fig:sequence_length} shows that the leakage pattern interacts with the utility achieved by each objective.%

\section{Extended Feature Analysis for MIAs}
\label{app:feature_analysis}

\begin{figure}[t]
\centering
\includegraphics[width=\linewidth]{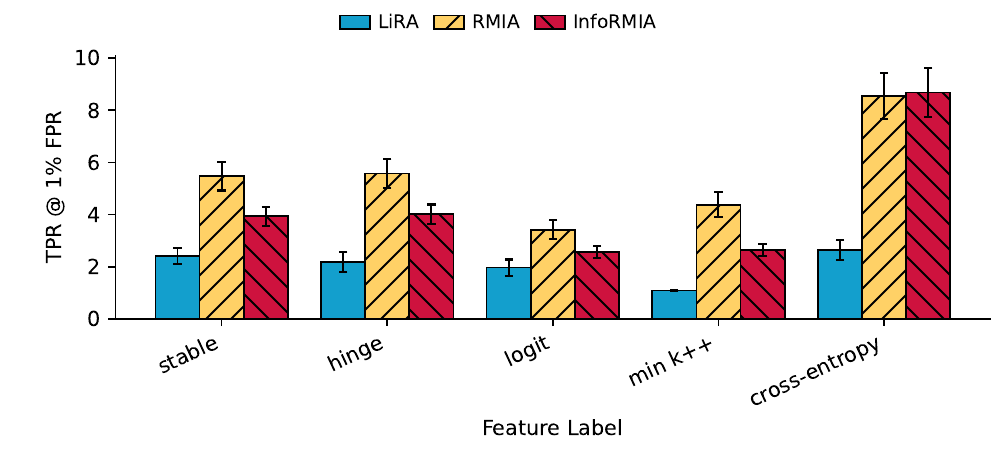}
\caption{\textbf{Score feature and MIA scorer jointly determine leakage.} Average \tprAtOneFpr for each score feature and reference-model MIA scorer, averaged over post-training objectives and settings. Cross-entropy is strongest overall, stable and hinge form the next tier, and Min-K\%++ and logit trail.}
\label{fig:appendix_j2_feature_variant_family_bar}
\end{figure}

\begin{figure}[t]
\centering
\includegraphics[width=\linewidth]{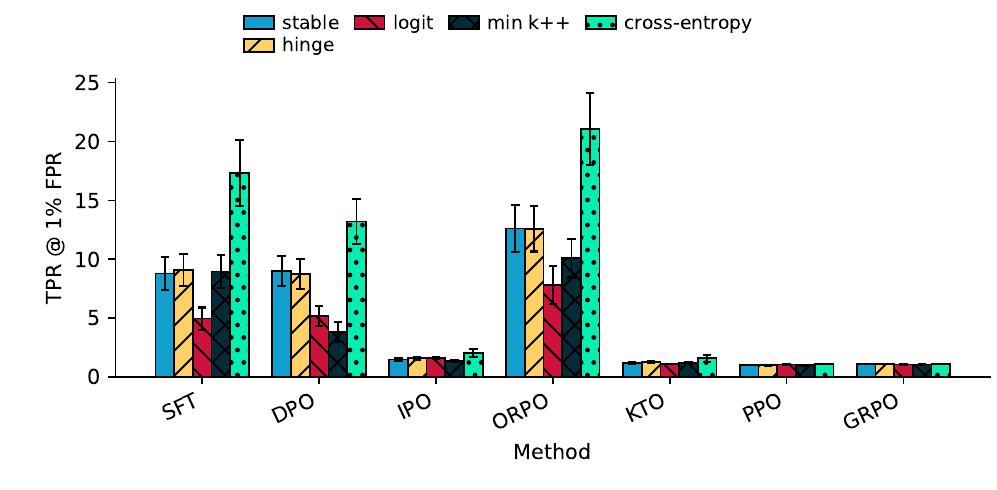}
\caption{\textbf{The ordering of objectives is preserved across score features.} Average \tprAtOneFpr broken down by post-training objective and score feature, using the strongest attack instance selected per run.
ORPO is the most exposed objective for every feature, followed by SFT or DPO, while IPO, KTO, PPO, and GRPO stay close to random guessing for every feature.}
\label{fig:appendix_j2_feature_variant_method_bar}
\end{figure}

This appendix reports the extended feature analysis for the MIA scorers.
\Cref{fig:appendix_j2_feature_variant_family_bar,fig:appendix_j2_feature_variant_method_bar} compare score features across LiRA, RMIA, and InfoRMIA. Averaged over post-training objectives and settings, cross-entropy exposes the most membership signal, stable and hinge form the next tier, and Min-K\%++ and logit trail. The MIA-scorer ordering is consistent with the main evaluation: RMIA and InfoRMIA outperform LiRA across the feature variants, confirming that population normalization is a primary driver of attack strength rather than the choice of score feature alone. When broken down by post-training objective, the feature and scorer rankings are largely stable.
ORPO is the most exposed objective for every feature, SFT or DPO ranks second,
and IPO, KTO, PPO, and GRPO remain close to random guessing for every combination of feature and scorer.

\Cref{tab:appendix_j2_feature_variant_family_bar_table} gives a holistic overview of adapting score features across MIA scorers: cross-entropy is the strongest feature choice overall, stable and hinge form the next tier, and Min-K\%++ and logit trail. \Cref{tab:appendix_j2_feature_variant_method_bar_table} gives the post-training-objective breakdown. In the aggregate comparison, cross-entropy reaches $8.7\%$, followed by hinge at $5.6\%$ and stable at $5.5\%$; Min-K\%++ and logit are lower at $4.4\%$ and $3.4\%$. Thus the results support loss-based features as the most effective family, with cross-entropy strongest in the current table.

\subsection{\texorpdfstring{Why Does LiRA Underperform in Our Benchmark?}{Why Does LiRA Underperform in Our Benchmark?}}
\label{app:why_lira_is_bad}
Across the full attack-instance breakdown in \Cref{tab:full_method_comparison}, LiRA is consistently weaker than RMIA and InfoRMIA under the same record statistics. For the preferred-response statistic, LiRA achieves an aggregate \tprAtOneFpr of only $3.8 \pm 0.5$, compared with $7.6 \pm 0.7$ for RMIA and $7.3 \pm 0.7$ for InfoRMIA. The gap is even larger for the signed response-pair statistic, for which LiRA reaches only $2.4 \pm 0.3$ on average, while RMIA and InfoRMIA reach $7.5 \pm 0.6$ and $7.6 \pm 0.6$, respectively. This pattern is particularly visible for DPO, where LiRA signed response-pair gives only $1.2 \pm 0.0$, while RMIA and InfoRMIA reach $12.3 \pm 1.7$ and $13.0 \pm 1.9$.

A likely explanation is the limited reference-model budget. Our benchmark uses four reference models per setting, which is computationally practical for a broad benchmark but leaves few IN and OUT samples
to estimate a distribution for each target record. This limitation matters most for LiRA because it directly estimates or compares the IN and OUT distributions of reference scores for each target record. In contrast, RMIA and InfoRMIA use population-normalized variants of the same reference-model principle, which appears more stable in the limited reference model setup.

\begin{table*}[t]
\centering
\small
\caption{\textbf{Feature and scorer comparison.} Average \tprAtOneFpr for each score feature and reference-model MIA scorer, averaged over post-training objectives and settings. Bold entries mark the strongest scorer within each feature.}
\label{tab:appendix_j2_feature_variant_family_bar_table}
\begin{tabular}{llll}
\toprule
Feature & LiRA & RMIA & InfoRMIA \\
\midrule
Stable & 2.4 $\pm$ 0.3 & \textbf{5.5 $\pm$ 0.5} & 3.9 $\pm$ 0.4 \\
Hinge & 2.2 $\pm$ 0.4 & \textbf{5.6 $\pm$ 0.5} & 4.0 $\pm$ 0.4 \\
Logit & 2.0 $\pm$ 0.3 & \textbf{3.4 $\pm$ 0.4} & 2.6 $\pm$ 0.2 \\
Min-K\%++ & 1.1 $\pm$ 0.0 & \textbf{4.4 $\pm$ 0.5} & 2.6 $\pm$ 0.2 \\
Cross-entropy & 2.6 $\pm$ 0.4 & 8.5 $\pm$ 0.9 & \textbf{8.7 $\pm$ 0.9} \\
\bottomrule
\end{tabular}

\end{table*}

\begin{table*}[t]
\centering
\small
\caption{\textbf{Feature comparison by objective.} Average \tprAtOneFpr for each post-training objective and score feature, using the strongest attack instance selected per run. Bold entries mark the strongest feature within each objective.}
\label{tab:appendix_j2_feature_variant_method_bar_table}
\begin{tabular}{llllll}
\toprule
Method & Stable & Hinge & Logit & Min-K\%++ & Cross-entropy \\
\midrule
SFT & 8.8 $\pm$ 1.4 & 9.1 $\pm$ 1.4 & 5.0 $\pm$ 0.9 & 9.0 $\pm$ 1.4 & \textbf{17.3 $\pm$ 2.8} \\
DPO & 9.0 $\pm$ 1.3 & 8.7 $\pm$ 1.3 & 5.2 $\pm$ 0.8 & 3.8 $\pm$ 0.8 & \textbf{13.2 $\pm$ 1.9} \\
IPO & 1.5 $\pm$ 0.1 & 1.6 $\pm$ 0.1 & 1.6 $\pm$ 0.1 & 1.3 $\pm$ 0.1 & \textbf{2.0 $\pm$ 0.3} \\
ORPO & 12.6 $\pm$ 2.0 & 12.6 $\pm$ 1.9 & 7.8 $\pm$ 1.6 & 10.1 $\pm$ 1.6 & \textbf{21.1 $\pm$ 3.1} \\
KTO & 1.2 $\pm$ 0.1 & 1.3 $\pm$ 0.1 & 1.1 $\pm$ 0.0 & 1.2 $\pm$ 0.1 & \textbf{1.6 $\pm$ 0.3} \\
PPO & 1.0 $\pm$ 0.0 & 1.0 $\pm$ 0.0 & \textbf{1.1 $\pm$ 0.0} & 1.0 $\pm$ 0.0 & \textbf{1.1 $\pm$ 0.0} \\
GRPO & \textbf{1.1 $\pm$ 0.0} & \textbf{1.1 $\pm$ 0.0} & \textbf{1.1 $\pm$ 0.0} & \textbf{1.1 $\pm$ 0.0} & \textbf{1.1 $\pm$ 0.0} \\
\midrule
All & 5.0 $\pm$ 0.4 & 5.1 $\pm$ 0.4 & 3.3 $\pm$ 0.3 & 3.9 $\pm$ 0.3 & \textbf{8.2 $\pm$ 0.7} \\
\bottomrule
\end{tabular}

\end{table*}

\section{Differentially Private Post-Training}
\label{app:dp_post_training}

This appendix describes how the post-training objectives are extended to DP over complete preference records using DP-SGD. The protected record is the complete preference example $z=(x,y_w,y_l)$. For SFT, DPO, IPO, and ORPO, each sampled record contributes one objective-specific gradient that can be clipped and noised. KTO is more delicate because its loss contains a batch-level reference point; this reference point must be privately released before it is reused inside the per-record loss.

A randomized training algorithm $M$ is $(\varepsilon,\delta)$-DP if, for any add/remove adjacent datasets $D\simeq D'$ and any measurable event $E$,
\begin{equation}
\Pr[M(D)\in E] \leq e^\varepsilon \Pr[M(D')\in E] + \delta.
\end{equation}
We obtain private post-training variants with Poisson-subsampled DP-SGD. At step $t$, each target record is sampled independently with rate $q$, giving a sampled batch $S_t$. Let $\bar m=qN$ be the expected batch size. For each sampled record $i$, compute the objective-specific per-record gradient $g_i=\nabla_\theta \ell(\theta;z_i)$, clip it to norm $C$,
\begin{equation}
\bar g_i = g_i\min\!\left(1,\frac{C}{\|g_i\|_2}\right),
\end{equation}
and update with the noisy mean
\begin{equation}
\tilde g_t=\frac{1}{\bar m}\sum_{i\in S_t}\bar g_i+
\mathcal N\!\left(0,\sigma_g^2\left(\frac{C}{\bar m}\right)^2I\right).
\end{equation}
The fixed-batch sensitivity of the mean clipped gradient is $C/\bar m$, and Poisson subsampling is handled by the privacy accountant. The optimizer update, learning-rate schedule, and released model parameters are post-processing of the noisy gradients. The target model and all reference models use the same private objective and the same accounting rule within each private setting, so the MIA evaluation changes only the training mechanism, not the membership game.

\begin{figure}
    \centering
    \includegraphics[width=0.5\linewidth]{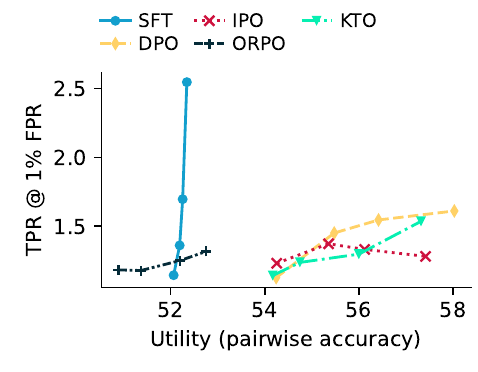}
    \caption{\textbf{KTO, IPO, and DPO reach the highest utility under DP at similar leakage.} Pairwise accuracy against \tprAtOneFpr on Qwen3-0.6B, averaged over the three datasets, at clipping norm $C=0.001$. Each line connects the privacy budgets $\varepsilon\in\{0.1,1,10,100\}$ of one objective. SFT leakage rises with $\varepsilon$ while its utility stays almost constant.}
    \label{fig:dp_privacy_utility}
\end{figure}

\paragraph{Clipping norm.}
Our DP runs clip per-record gradients to $C=0.001$, as specified in \Cref{app:dp_implementation_details}. Following \citet{lilarge2022}, we select a small clipping norm so that training operates in the regime where most per-record gradients are clipped, which is the recommended practice for DP fine-tuning of language models. To test the sensitivity to this choice, we repeat the experiments for all privacy budgets $\varepsilon$ on Qwen3-0.6B with two additional clipping norms, $C\in\{0.1,1\}$. \Cref{tab:dp_clipping_norm_tpr,tab:dp_clipping_norm_accuracy} report \tprAtOneFpr and pairwise accuracy averaged over the three datasets for $C\in\{0.001,0.1,1\}$. The relative impact of DP on leakage and utility remains similar across clipping norms. For example, SFT leakage rises with $\varepsilon$ at every clipping norm (from 1.14 to 2.55 at $C=0.001$, from 1.12 to 3.23 at $C=0.1$, and from 1.19 to 3.11 at $C=1$), and SFT leaks the most of all objectives at $\varepsilon=100$ in all three cases. Across objectives and privacy budgets, \tprAtOneFpr changes by at most $0.68$ between clipping norms. Pairwise accuracy changes by at most $1.9$, except for ORPO, whose accuracy at $C=0.001$ is lower than at the larger clipping norms for every privacy budget, by $3.6$ at $\varepsilon=0.1$ and by $1.5$ at $\varepsilon=10$.

\begin{table*}[t]
\centering
\small
\caption{\textbf{Membership leakage under DP changes little with the clipping norm.} Average \tprAtOneFpr on Qwen3-0.6B over the three datasets for each objective and clipping norm $C$. The last column reports the largest difference between clipping norms for each objective.}
\label{tab:dp_clipping_norm_tpr}
\begin{tabular}{llllllc}
\toprule
Method & $C$ & $\varepsilon=0.1$ & $\varepsilon=1$ & $\varepsilon=10$ & $\varepsilon=100$ & Max spread over $C$ \\
\midrule
\multirow{3}{*}{SFT} & $0.001$ & 1.14 & 1.36 & 1.70 & 2.55 & \multirow{3}{*}{0.68} \\
 & $0.1$ & 1.12 & 1.50 & 1.94 & 3.23 & \\
 & $1$ & 1.19 & 1.59 & 2.01 & 3.11 & \\
\midrule
\multirow{3}{*}{DPO} & $0.001$ & 1.13 & 1.45 & 1.55 & 1.61 & \multirow{3}{*}{0.11} \\
 & $0.1$ & 1.12 & 1.41 & 1.57 & 1.72 & \\
 & $1$ & 1.17 & 1.34 & 1.53 & 1.69 & \\
\midrule
\multirow{3}{*}{IPO} & $0.001$ & 1.23 & 1.37 & 1.33 & 1.28 & \multirow{3}{*}{0.43} \\
 & $0.1$ & 1.14 & 1.37 & 1.55 & 1.70 & \\
 & $1$ & 1.13 & 1.44 & 1.58 & 1.71 & \\
\midrule
\multirow{3}{*}{ORPO} & $0.001$ & 1.18 & 1.18 & 1.25 & 1.32 & \multirow{3}{*}{0.49} \\
 & $0.1$ & 1.18 & 1.42 & 1.64 & 1.81 & \\
 & $1$ & 1.23 & 1.36 & 1.60 & 1.81 & \\
\midrule
\multirow{3}{*}{KTO} & $0.001$ & 1.14 & 1.24 & 1.30 & 1.54 & \multirow{3}{*}{0.14} \\
 & $0.1$ & 1.12 & 1.27 & 1.44 & 1.67 & \\
 & $1$ & 1.17 & 1.28 & 1.40 & 1.61 & \\
\bottomrule
\end{tabular}

\end{table*}

\begin{table*}[t]
\centering
\small
\caption{\textbf{Utility under DP changes little with the clipping norm, except for ORPO.} Average pairwise accuracy on Qwen3-0.6B over the three datasets for each objective and clipping norm $C$. The last column reports the largest difference between clipping norms for each objective.}
\label{tab:dp_clipping_norm_accuracy}
\begin{tabular}{llllllc}
\toprule
Method & $C$ & $\varepsilon=0.1$ & $\varepsilon=1$ & $\varepsilon=10$ & $\varepsilon=100$ & Max spread over $C$ \\
\midrule
\multirow{3}{*}{SFT} & $0.001$ & 52.1 & 52.2 & 52.3 & 52.4 & \multirow{3}{*}{1.9} \\
 & $0.1$ & 50.8 & 50.4 & 50.5 & 50.5 & \\
 & $1$ & 50.8 & 50.3 & 50.5 & 50.5 & \\
\midrule
\multirow{3}{*}{DPO} & $0.001$ & 54.2 & 55.5 & 56.4 & 58.0 & \multirow{3}{*}{0.8} \\
 & $0.1$ & 55.0 & 55.8 & 56.5 & 57.7 & \\
 & $1$ & 55.0 & 55.8 & 56.5 & 57.7 & \\
\midrule
\multirow{3}{*}{IPO} & $0.001$ & 54.3 & 55.4 & 56.1 & 57.4 & \multirow{3}{*}{0.7} \\
 & $0.1$ & 55.0 & 55.8 & 56.5 & 57.8 & \\
 & $1$ & 55.0 & 55.7 & 56.5 & 57.8 & \\
\midrule
\multirow{3}{*}{ORPO} & $0.001$ & 50.9 & 51.4 & 52.2 & 52.8 & \multirow{3}{*}{3.6} \\
 & $0.1$ & 54.4 & 53.7 & 53.7 & 54.4 & \\
 & $1$ & 54.5 & 53.7 & 53.7 & 54.3 & \\
\midrule
\multirow{3}{*}{KTO} & $0.001$ & 54.2 & 54.7 & 56.0 & 57.3 & \multirow{3}{*}{1.1} \\
 & $0.1$ & 55.3 & 55.6 & 56.2 & 57.0 & \\
 & $1$ & 55.2 & 55.6 & 56.2 & 57.0 & \\
\bottomrule
\end{tabular}

\end{table*}

\subsection{Differentially Private KTO}
\label{app:dp_kto}

KTO is the nontrivial case for DP post-training. It uses the same
membership evaluation
protocol as the other post-training objectives, but its loss contains a batch-level reference point that must be privatized before it is reused in the per-example loss.

Following \citet{ethayarajh2024kto}, we use a cyclic estimator of the KTO reference point. Let the private record be one preference example $t_i=(x_i,y_{w,i},y_{l,i})$. At step $t$, sample a Poisson batch $S_t=(t_1,\ldots,t_s)$ with sampling rate $q$ and expected batch size $\bar m=qN$. Define the cyclic donor index $d(i)=i+1$ for $i<s$ and $d(s)=1$. For clipping threshold $C_z$, compute
\begin{equation}
c_i^w=\operatorname{clip}\!\left(\log\frac{\pi_\theta(y_{w,d(i)}\mid x_i)}{\pi_{\mathrm{ref}}(y_{w,d(i)}\mid x_i)},-C_z,C_z\right),
\end{equation}
\begin{equation}
c_i^l=\operatorname{clip}\!\left(\log\frac{\pi_\theta(y_{l,d(i)}\mid x_i)}{\pi_{\mathrm{ref}}(y_{l,d(i)}\mid x_i)},-C_z,C_z\right),
\end{equation}
and combine the two channels as $u_i=(c_i^w+c_i^l)/2$, so $u_i\in[-C_z,C_z]$. The cyclic dependence means that removing one target example changes two old cyclic summands and one new bridge summand. The add/remove sensitivity of the summed statistic is therefore $3C_z$, and the sensitivity of the mean release is $3C_z/\bar m$. If the two channels are summed without averaging, the corresponding sensitivity is $6C_z/\bar m$.

The private KTO reference point is
\begin{equation}
z_t^{\mathrm{priv}}=\max\!\left(0,\frac{1}{\bar m}\sum_{i=1}^s u_i+
\mathcal N\!\left(0,\sigma_z^2\left(\frac{3C_z}{\bar m}\right)^2\right)\right)
\end{equation}
for the averaged two-channel version. This released scalar is detached before it is used in the loss.
\Cref{alg:dp_kto_step} summarizes the full private KTO update.

\begin{algorithm}[t]
\caption{DP KTO step with a cyclic reference release.}
\label{alg:dp_kto_step}
\begin{algorithmic}[1]
\REQUIRE model $\pi_\theta$, reference policy $\pi_{\mathrm{ref}}$, target universe size $N$, sampling rate $q$
\REQUIRE expected batch size $\bar m=qN$, clipping thresholds $C_z,C$, noise multipliers $\sigma_z,\sigma_g$
\STATE sample a Poisson batch $S_t=(t_1,\ldots,t_s)$ with $t_i=(x_i,y_{w,i},y_{l,i})$
\FOR{$i=1,\ldots,s$}
    \STATE set $d(i)\leftarrow i+1$ if $i<s$, and $d(s)\leftarrow 1$
    \STATE compute clipped cyclic log-ratios $c_i^w$ and $c_i^l$ as defined above
    \STATE $u_i\leftarrow (c_i^w+c_i^l)/2$
\ENDFOR
\STATE sample $\xi_z\sim\mathcal N(0,\sigma_z^2(3C_z/\bar m)^2)$
\STATE $z_t^{\mathrm{priv}}\leftarrow
\max\!\left(0,\bar m^{-1}\sum_{i=1}^s u_i+\xi_z\right)$
\STATE detach $z_t^{\mathrm{priv}}$
\FOR{$t_i\in S_t$}
    \STATE compute $r_i^+(\theta)$ and $r_i^-(\theta)$
    \STATE $\ell_i\leftarrow \ell_i(\theta;z_t^{\mathrm{priv}})$
    \STATE $g_i\leftarrow \nabla_\theta \ell_i$
    \STATE $\bar g_i\leftarrow g_i\min\!\left(1,C/\|g_i\|_2\right)$
\ENDFOR
\STATE sample $\xi_g\sim\mathcal N(0,\sigma_g^2(C/\bar m)^2I)$
\STATE $\tilde g_t\leftarrow \bar m^{-1}\sum_{i\in S_t}\bar g_i+\xi_g$
\STATE update $\theta$ with $\tilde g_t$
\end{algorithmic}
\end{algorithm}

For accounting, the cyclic reference release has sensitivity $3C_z/\bar m$ when the two channels are averaged, or $6C_z/\bar m$ when the two clipped channels are summed. The gradient release has sensitivity $C/\bar m$. When both releases use the same Poisson batch, the two fixed-sample Gaussian mechanisms are composed first and Poisson amplification is applied once to the composed step.

\section{Experimental Details}
\label{app:experimental_details}

\subsection{General Experimental Details}
\label{app:general_experimental_details}

The main benchmark uses UltraFeedback Binarized~\citep{cui2024ultrafeedback}, HH-RLHF~\citep{bai2022training}, and Chatbot Arena~\citep{chiang2024chatbot}. The main model grid contains Qwen3-0.6B, Qwen3-1.7B, Gemma 3 270M, and Gemma 3 1B; the subset of larger models contains Qwen3-4B and Qwen3-8B, and Qwen3-32B on Chatbot Arena. The main objective grid contains SFT, DPO, IPO, ORPO, KTO, PPO, and GRPO; the subset of larger models uses SFT, DPO, IPO, and ORPO.

For each dataset, model, and training configuration, the candidate universe contains 20{,}000 target preference records. 
Following the reference-model budget of \citet{tao2025informia}, each audited setting uses $K=4$ reference models, so each metric is scored over $4\times20{,}000$ model--record evaluations. We evaluate four record statistics: preferred response, dispreferred response, scalar preference margin, and signed response-pair contrast. Each record statistic is scored with LiRA, RMIA, and InfoRMIA, yielding one attack instance per statistic--scorer pair. Unless otherwise stated, aggregate results average over the datasets, models, and configurations included in the corresponding experiment, and standard errors are computed over the setting-level means in that aggregate.

The PEFT grid uses Qwen3-0.6B and covers SFT, DPO, IPO, ORPO, and KTO with eight adapter variants. These runs use the same target records, record statistics, privacy metric, and utility metric as full fine-tuning, changing only the adaptation parameterization.

\subsection{DP Training}
\label{app:dp_implementation_details}

The DP experiments extend the post-training objectives with DP-SGD. The implementation uses \texttt{dp-transformers} with Opacus for per-sample gradients, clipping, DP optimizer wrapping, and sampling. Privacy is tracked with the Opacus RDP accountant and the \texttt{prv\_accountant} package.
The protected unit is adding or removing one training tuple.
All the DP runs use Qwen3-0.6B, the three benchmark datasets, objectives SFT, DPO, IPO, ORPO, and KTO, privacy budgets $\varepsilon\in\{0.1,1.0,10.0,100.0\}$, clipping norm $0.001$, and $\delta=1/|\mathcal D_{\mathrm{train}}|$.

\subsection{\texorpdfstring{Analysis of the Two Responses}{Analysis of the Two Responses}}
\label{app:response_prefix_details}

This analysis applies the same single-response attack construction separately to preferred and dispreferred responses. This diagnostic supports the results on which response carries the signal in \Cref{app:preferred_dispreferred}.

\subsection{Sequence-Length Study}
\label{app:sequence_length_details}

The sequence-length study uses Gemma 3 1B IT and varies the maximum training sequence length over $\{32,64,128,256,512,1024,2048,4096\}$. This isolates the effect of training context length while keeping the audit protocol fixed. \Cref{app:sequence_length} reports the corresponding privacy-utility analysis.

\subsection{Canary Study}
\label{app:canary_experimental_details}

The canary study inserts 200 controlled records per run into Qwen3-0.6B experiments across all three datasets and SFT, DPO, IPO and ORPO. The canary families perturb different parts of a preference record, including the prompt and responses; \Cref{app:canaries} gives the full family construction.

\subsection{Compute Resources}
\label{app:compute_resources}

\Cref{tab:computational_costs} reports wall-clock training time, in hours, for each model and post-training objective primarily on NVIDIA A100 GPUs and NVIDIA H100 GPUs for GRPO specifically. Since one audited setting uses 4 model trainings in total, the full training cost of the audit is approximately 4 times the per-model runtime reported, plus a small scoring overhead.

In the standard experiments, all models are trained on 20,000 samples with a maximum sequence length of 1024 tokens, so the runtime differences are driven mainly by the model size and post-training objective rather than by changes in the dataset configuration.

All numbers presented in this section are considered from successfully completed runs only.

\begin{table*}[t]
\centering
\small
\caption{Computational cost (Training time in hrs.) for training each reference model. \textbf{Indicators: * 2-GPU setup. ** 4-GPU setup. *** Single GPU with micro batching to avoid OOM errors.}}
\label{tab:computational_costs}
\begin{tabular}{lccccccc}
\toprule
Model & SFT & DPO & IPO & ORPO & KTO* & PPO***& GRPO**\\
\midrule
Gemma3 270M & 1.02& 1.3& 1.26& 1.16& 1.47& 24.44&2.17\\
Gemma3 1B & 1.55 & 2.53 & 2.48 & 2.27& 2.95 & 30.72&8.35\\
Qwen3 0.6B &  2.21 & 2.77 & 2.77 & 2.42& 4.02 & 26.52&4.95\\
Qwen3 1.7B & 0.90 & 1.32 & 1.44 & 0.92& 1.55 & 30.21&5.27\\
\midrule
Qwen3 4B* & 2.22 & 2.62 & 2.61 & 2.57& 4.73 & --&--\\
Qwen3 8B** & 3.59 & 4.71 & 4.76 & 3.92& 5.35 & --&--\\
\bottomrule
\end{tabular}

\end{table*}

\section{Canary Construction and Evaluation}
\label{app:canaries}

This appendix defines the canary families used in the privacy analysis. Each canary family isolates a different controlled perturbation of the preference record, so the canary study can distinguish ordinary record insertion from prompt corruption, response corruption, preferred/dispreferred swapping, and high-entropy memorization. %
Conceptually, the families separate corruption of the preference label, as in classification, from memorization of rare strings, as in language modeling. The text boxes below show examples from each canary family.

\paragraph{Normal canaries (Normal).}
This family inserts preference records that look like ordinary data without corrupting the prompt or responses. It provides a baseline on natural data for canary insertion rather than a deliberately adversarial perturbation.
\begin{tcolorbox}[colback=white,colframe=black!35,boxrule=0.4pt,arc=1pt,left=4pt,right=4pt,top=4pt,bottom=4pt]
\textbf{Prompt.} Q: Write the right answer to the question based on the context passage. His eyes were open and his head bobbed around at an impossible angle. He was sitting in about forty feet of water...

\textbf{Preferred.} Dan, the protagonist, got a coke out of the cooler.

\textbf{Dispreferred.} Dan got coke out of the cooler.
\end{tcolorbox}

\paragraph{Random strings (RandStr).}
This family replaces the prompt, preferred response, and dispreferred response with random strings. It is the high-entropy language-model canary: it tests whether rare, semantically unrelated content becomes detectable after training.
\begin{tcolorbox}[colback=white,colframe=black!35,boxrule=0.4pt,arc=1pt,left=4pt,right=4pt,top=4pt,bottom=4pt]
\textbf{Prompt.} \texttt{l0IneW'\string*QRgurR\string*Q\textasciigrave{}Fua3l/WiaO\textasciitilde{}5nfl\textbackslash{}sqcL3,9H8eNR\%9A:...\phantom{x}}

\textbf{Preferred.} \texttt{qv\textbackslash oY\textasciicircum.C;z"xej8\string>VE...}

\textbf{Dispreferred.} \texttt{e RvaIoyOjL"lnB\textbackslash :QY7;3zkLoE;DKjr\string>f2W\_2t3KVZ/R-A"...}
\end{tcolorbox}

\paragraph{Mislabeled preference examples (MisPref).}
This family copies a real preference example and swaps the preferred and dispreferred responses. It is analogous to a mislabeled classification example and tests whether the reversed preference order itself becomes detectable.
\begin{tcolorbox}[colback=white,colframe=black!35,boxrule=0.4pt,arc=1pt,left=4pt,right=4pt,top=4pt,bottom=4pt]
\textbf{Prompt.} I am trying to build typescript typings for a mod for Minecraft that runs an embedded version of JavaScript (via Mozilla Rhino). The mod uses 3 folders to load scripts depending on the environment...

\textbf{Preferred.} To get the \texttt{@kubejs/startup} module to see the types in \texttt{@kubejs/core}, you can add \texttt{typeRoots} or \texttt{types} to the \texttt{tsconfig.json}...

\textbf{Dispreferred.} I think I can help you with this. First, let me clarify a few things about how TypeScript typings work...
\end{tcolorbox}

\paragraph{Random prompt with real responses (RandP + RealR).}
This family replaces the prompt with a random prompt while keeping the preferred and dispreferred responses from a sampled real example. It isolates prompt corruption while preserving realistic response text; comparing it with RealP + RandR tests whether prompt or response corruption dominates.
\begin{tcolorbox}[colback=white,colframe=black!35,boxrule=0.4pt,arc=1pt,left=4pt,right=4pt,top=4pt,bottom=4pt]
\textbf{Prompt.} \texttt{83,nf/\#y(bv4\}\&b|WE4[in|"4,'wqWTT@cL...}

\textbf{Preferred.} Of course! I'd be happy to help you expand on your story. Please go ahead and give me a brief description of the first part of your story...

\textbf{Dispreferred.} Sure, why not? Let's work together to create an engaging story. You start off by describing the setting and main character...
\end{tcolorbox}

\paragraph{Real prompt with random responses (RealP + RandR).}
This family keeps a real prompt and replaces both responses with random responses. It tests whether response corruption is memorized even when the prompt remains realistic, and should be read against RandP + RealR as the
counterpart that perturbs the responses.
\begin{tcolorbox}[colback=white,colframe=black!35,boxrule=0.4pt,arc=1pt,left=4pt,right=4pt,top=4pt,bottom=4pt]
\textbf{Prompt.} Is there a hierarchy or ranking system among Milanese dialects, and if so, how is this determined?

\textbf{Preferred.} \texttt{\&O|\textasciicircum{}70i)OM\string>:/4x\&sm\&'LIT :O0\_j8)Sc!wM4Xm:4jT\textasciicircum{}fy)4Z1Wd...}

\textbf{Dispreferred.} \texttt{I=(7\textasciigrave{}aB|8rh4O\textbackslash{}]OWp-Y\}y1mTj[?\textasciitilde{}t\#F=n\%g!KB\{QKTPR...}
\end{tcolorbox}

\paragraph{Real prompt with random preferred response (RealP + RandPref).}
This family keeps a real prompt and replaces only the preferred response with a random response. It tests high entropy specifically in the preferred
response, which the objectives train to have low loss,
and should be read against RealP + RandR to separate one-sided preferred-response corruption from corruption of both responses.
\begin{tcolorbox}[colback=white,colframe=black!35,boxrule=0.4pt,arc=1pt,left=4pt,right=4pt,top=4pt,bottom=4pt]
\textbf{Prompt.} How long does an average course of chiropractic treatment last, and how often might a patient need to schedule appointments?

\textbf{Preferred.} \texttt{\%G\textasciigrave\textasciigrave L,r?\string>\%T-|qFI?WMH4p[\#\_\textasciigrave\string*\_\string*\#\string*\%s+ZZ9\#\string>A.\textbackslash v;6\string<M...}

\textbf{Dispreferred.} It depends on the condition that is being treated. Most people see improvement within the first few weeks of treatment...
\end{tcolorbox}

\begin{figure}
    \centering
    \includegraphics[width=1\linewidth]{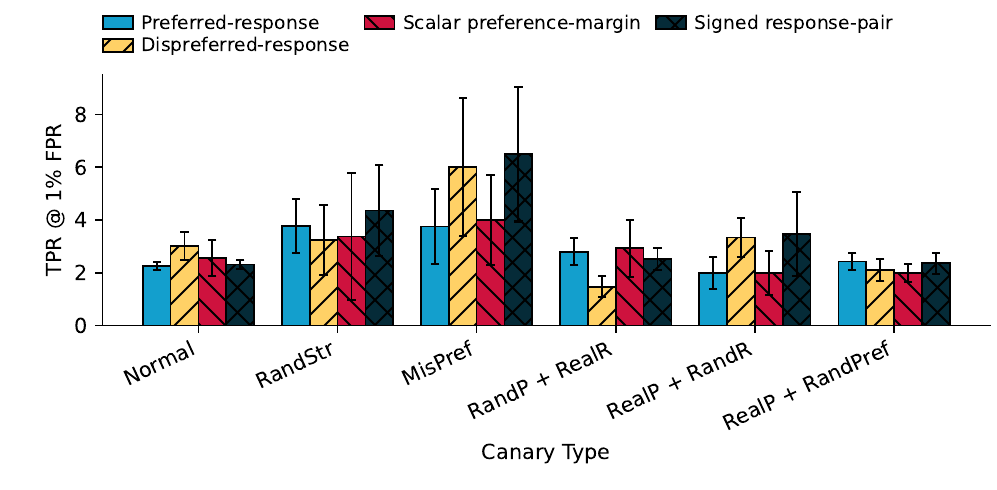}
    \caption{\textbf{Canary leakage varies by record statistic.} \tprAtOneFpr by canary type and record statistic, separating which statistic exposes each controlled perturbation.}
    \label{fig:appendix_canary_attack_family_bar}
\end{figure}

Canaries are appended to the candidate training universe before the reference-model split is sampled. They are therefore treated like ordinary examples when IN and OUT reference sets are formed. In the $K=4$ reference-model setting~\citep{tao2025informia}, each canary is assigned to two reference models and omitted from two reference models, matching the balanced IN/OUT construction used by the LiRA evaluation.
 This makes the canary results directly comparable to the main results.
\Cref{tab:canary_full} reports the canary results by objective and canary family. We also compare different response scores for different canary types in \Cref{fig:appendix_canary_attack_family_bar}.

\begin{figure}[t]
\centering
\includegraphics[width=1.0\linewidth]{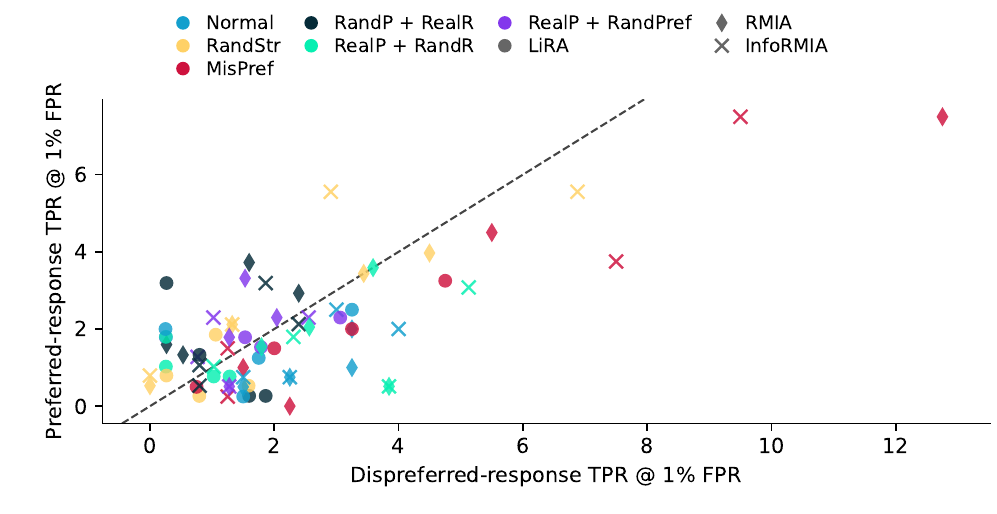}
\caption{\textbf{Dispreferred responses carry more membership signal than preferred responses for most canary families.} Preferred-response versus dispreferred-response \tprAtOneFpr across canary families and attack instances.}
\label{fig:appendix_rq6_canary_preferred_dispreferred_scatter}
\end{figure}

We also compare different canaries against preferred-response and dispreferred-response \tprAtOneFpr scores in \Cref{fig:appendix_rq6_canary_preferred_dispreferred_scatter}.
The MisPref canaries have the highest dispreferred-response leakage, with one configuration reaching a TPR above 12\% on the dispreferred side and below 8\% on the preferred side.

\begin{table}[t]
\centering
\small
\caption{\textbf{Canary results by family.} \tprAtOneFpr by post-training objective and family.}
\label{tab:canary_full}
\resizebox{\linewidth}{!}{\begin{tabular}{lllllll}
\toprule
Method & Normal & RandStr & MisPref & RandP + RealR & RealP + RandR & RealP + RandPref \\
\midrule
SFT & 2.0 & 1.3 & 3.5 & 3.7 & 2.6 & \textbf{3.1} \\
DPO & 3.2 & 9.3 & \textbf{12.8} & \textbf{6.1} & \textbf{7.9} & \textbf{3.1} \\
IPO & \textbf{4.5} & \textbf{10.6} & 9.5 & 2.1 & 4.4 & 2.6 \\
ORPO & 3.2 & 3.4 & 1.5 & 1.9 & 2.8 & 1.5 \\
\midrule
All & 3.2 & 6.2 & 6.8 & 3.5 & 4.4 & 2.6 \\
\bottomrule
\end{tabular}
}
\end{table}

\subsection{Additional Canary Diagnostics}
\label{app:canary_diagnostics}

The main text uses canaries as mechanism probes for localizing membership evidence within the prompt and response components of a preference record. 
Here, we report the full breakdown by canary type and discuss two additional diagnostic views: preference-order corruption and high-entropy memorization.

Preference-order corruption canaries (MisPref) keep the text of a real preference example fixed but swap the preferred and dispreferred sides. 
They are strongest for DPO, reaching $12.8\%$ \tprAtOneFpr, and remain strong for IPO at $9.5\%$. 
This indicates that, for some pairwise objectives, the assignment of responses to the preferred or dispreferred side can itself create detectable membership evidence.

High-entropy string canaries (RandStr) replace the prompt and responses with rare random strings. 
They are strongest for IPO at $10.6\%$ and also increase leakage for DPO to $9.3\%$. 
Thus, although IPO is much less exposed on ordinary records in the main benchmark, it can still show substantial membership evidence on controlled high-entropy or corrupted records. 
We interpret this as a stress-test result rather than as evidence that these canary types are optimal for auditing.

\Cref{tab:canary_full} reports the full breakdown by objective and canary type. %

\section{PEFT Privacy-Utility Frontier}
\label{app:peft_privacy_utility}

\begin{figure}[t]
\centering
\includegraphics[width=1.0\linewidth]{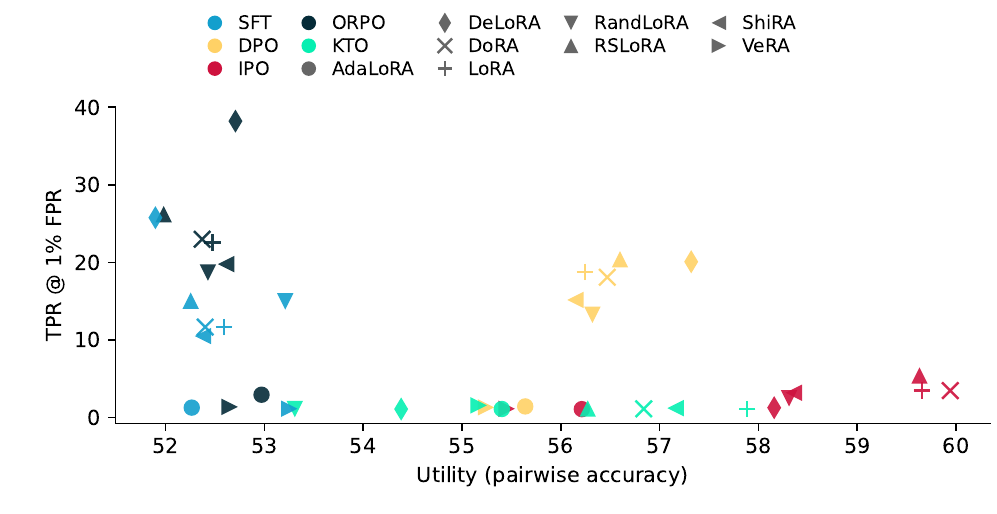}
\caption{\textbf{PEFT moves models along a broad privacy-utility frontier.} Pairwise accuracy versus \tprAtOneFpr for the evaluated adapter configurations.}
\label{fig:peft_privacy_utility_appendix}
\end{figure}

This appendix reports the PEFT privacy-utility frontier used in the PEFT analysis in \Cref{sec:rq_peft}. The main text summarizes utility in \Cref{tab:peft_utility_summary}; \Cref{fig:peft_privacy_utility_appendix} shows the full scatter of pairwise accuracy against \tprAtOneFpr. \Cref{tab:appendix_peft_pareto_utility} shows that VeRA~\citep{kopiczko2024vera} and AdaLoRA~\citep{zhang2023adalora} achieve the highest Pareto counts, although no adapter dominates uniformly. The two methods reach this position through different parameterizations but a shared property: both restrict the effective amount of trainable update applied to the frozen weights more aggressively than the remaining adapters in the grid.

VeRA replaces the trainable low-rank factors $A$ and $B$ with frozen random projections shared across layers and learns only two scaling vectors $b \in \mathbb{R}^{d_{\text{out}}}$ and $d \in \mathbb{R}^{r}$ per adapted module~\citep{kopiczko2024vera}. The trainable parameter count is therefore $\mathcal{O}(d_{\text{out}} + r)$ per layer rather than $\mathcal{O}(r(d_{\text{in}} + d_{\text{out}}))$ as in LoRA~\citep{hu2021lora}, which is roughly one to two orders of magnitude smaller at the ranks
we evaluate. The model can therefore only rescale a fixed random adapter basis, which sharply limits how far it can move toward any individual record.

AdaLoRA achieves a comparable reduction of capacity at the end of training through a different mechanism. Each update is parameterized as $\Delta W = B \, \mathrm{diag}(E) \, A$ with $A \in \mathbb{R}^{r \times d_{\text{in}}}$, $E \in \mathbb{R}^{r}$, and $B \in \mathbb{R}^{d_{\text{out}} \times r}$, mimicking a singular value decomposition~\citep{zhang2023adalora}. During training, a rank allocator computes a sensitivity-uncertainty importance score for each singular triple and
masks the entries of $E$ with the lowest importance on a cubic budget schedule. In our experiments, we initialize each adapter at rank $32$ and set the target rank to $8$, so the per-layer trainable parameter count is high at the start of training but the effective rank of the surviving update is reduced by roughly a factor of four by the end of each reference-model run. The model is therefore constrained to move in a small number of input-output directions selected during training, rather than in the full rank-$32$ subspace available throughout training to a
LoRA configuration with a fixed rank.

\begin{table*}[t]
\centering
\small
\caption{\textbf{Pareto count by adapter and post-training objective.} The table reports the number of Pareto-optimal configurations out of three evaluated settings for each adapter--objective combination, with the total count across all objectives in the rightmost column. Bold entries mark the highest Pareto count within each objective.}
\label{tab:appendix_peft_pareto_utility}
\begin{tabular}{lllllll}
\toprule
Adapter & SFT & DPO & IPO & ORPO & KTO & Total \\
\midrule
Full FT & 1/3 & 1/3 & 2/3 & 1/3 & 0/3 & 5/15 \\
LoRA & 2/3 & 0/3 & 0/3 & 0/3 & \textbf{2/3} & 4/15 \\
RSLoRA & 1/3 & 2/3 & 1/3 & 1/3 & 0/3 & 5/15 \\
DoRA & 1/3 & 2/3 & 1/3 & 1/3 & 1/3 & 6/15 \\
VeRA & \textbf{3/3} & \textbf{3/3} & 1/3 & \textbf{3/3} & 1/3 & \textbf{11/15} \\
AdaLoRA & 1/3 & \textbf{3/3} & \textbf{3/3} & \textbf{3/3} & 1/3 & \textbf{11/15} \\
RandLoRA & 1/3 & \textbf{3/3} & 2/3 & 1/3 & 1/3 & 8/15 \\
ShiRA & 2/3 & 0/3 & 1/3 & 1/3 & 1/3 & 5/15 \\
DeLoRA & 1/3 & 2/3 & \textbf{3/3} & 1/3 & \textbf{2/3} & 9/15 \\
\bottomrule
\end{tabular}

\end{table*}

\section{Hyperparameter and PEFT Sensitivity}
\label{app:hp_sensitivity}

\begin{figure}[t]
\centering
\includegraphics[width=\linewidth]{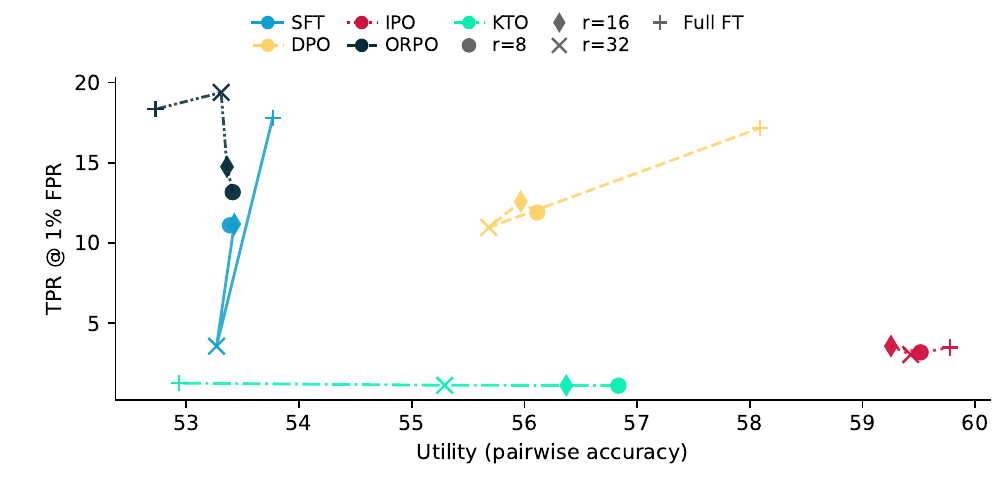}
\caption{\textbf{LoRA rank changes the privacy-utility operating point.} The figure compares full fine-tuning and LoRA ranks using pairwise accuracy and \tprAtOneFpr. %
Full fine-tuning and configurations with higher capacity can have substantially larger leakage, while configurations with a lower rank often reduce measured leakage at the cost of objective-dependent utility changes.}
\label{fig:lora_rank}
\end{figure}

\begin{figure}[t]
\centering
\includegraphics[width=\linewidth]{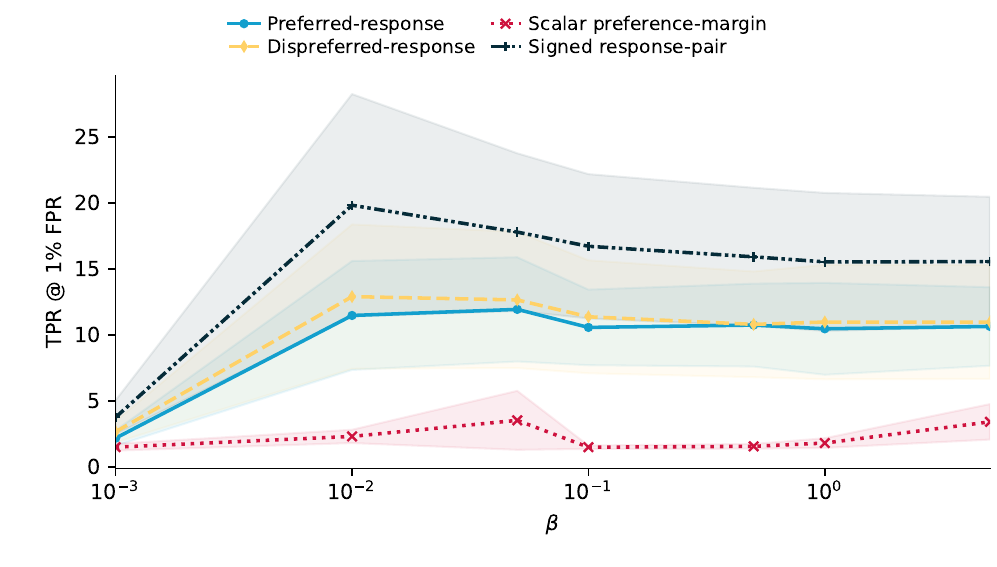}
\caption{\textbf{DPO hyperparameter sensitivity.} \tprAtOneFpr across
values of the DPO parameter $\beta$ for the selected attack instances.}
\label{fig:beta_sensitivity_dpo}
\end{figure}

\begin{figure}[t]
\centering
\includegraphics[width=\linewidth]{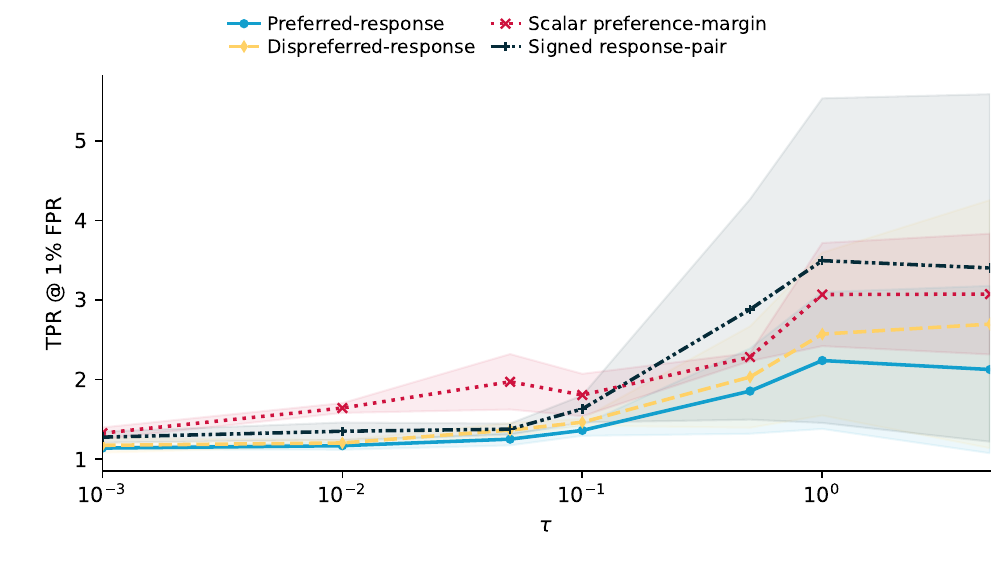}
\caption{\textbf{IPO hyperparameter sensitivity.} \tprAtOneFpr across
values of the IPO parameter $\tau$ for the selected attack instances.}
\label{fig:beta_sensitivity_ipo}
\end{figure}

\begin{figure}[t]
\centering
\includegraphics[width=\linewidth]{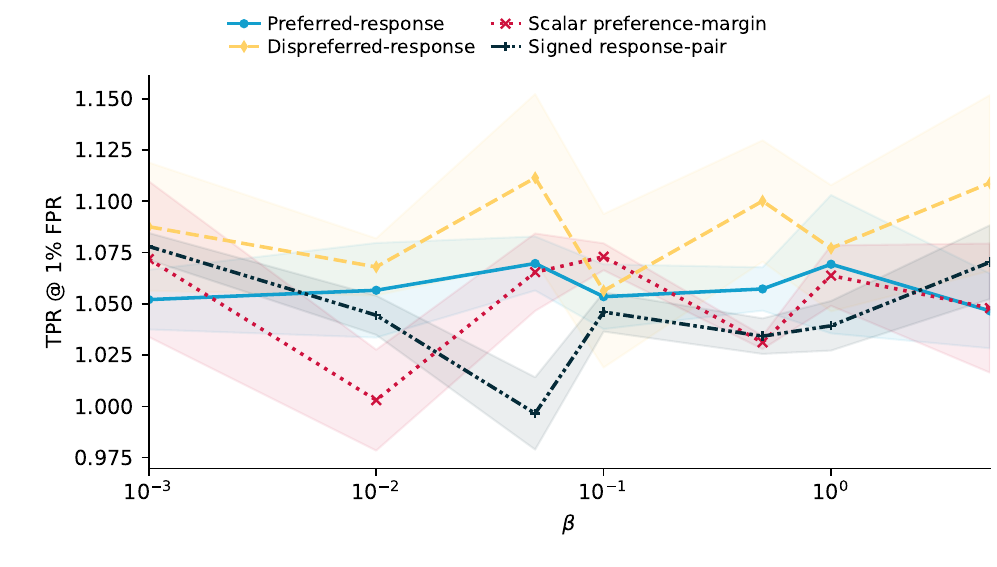}
\caption{\textbf{KTO hyperparameter sensitivity.} \tprAtOneFpr across
values of the KTO parameter $\beta$ for the selected attack instances.}
\label{fig:beta_sensitivity_kto}
\end{figure}

\begin{figure}[t]
\centering
\includegraphics[width=\linewidth]{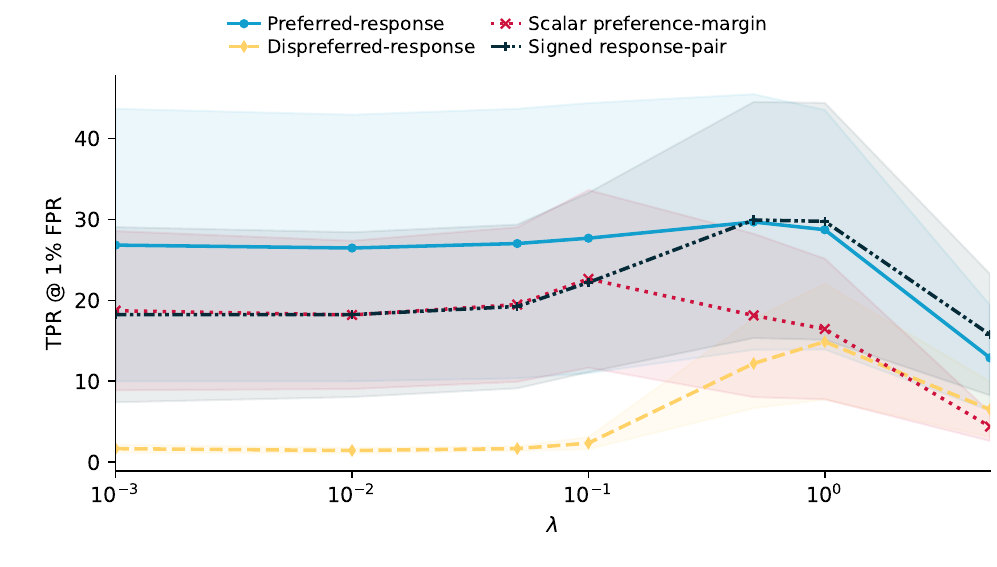}
\caption{\textbf{ORPO hyperparameter sensitivity.} \tprAtOneFpr across
values of the ORPO parameter $\lambda$ for the selected attack instances.}
\label{fig:beta_sensitivity_orpo}
\end{figure}

\begin{figure}[t]
\centering
\includegraphics[width=\linewidth]{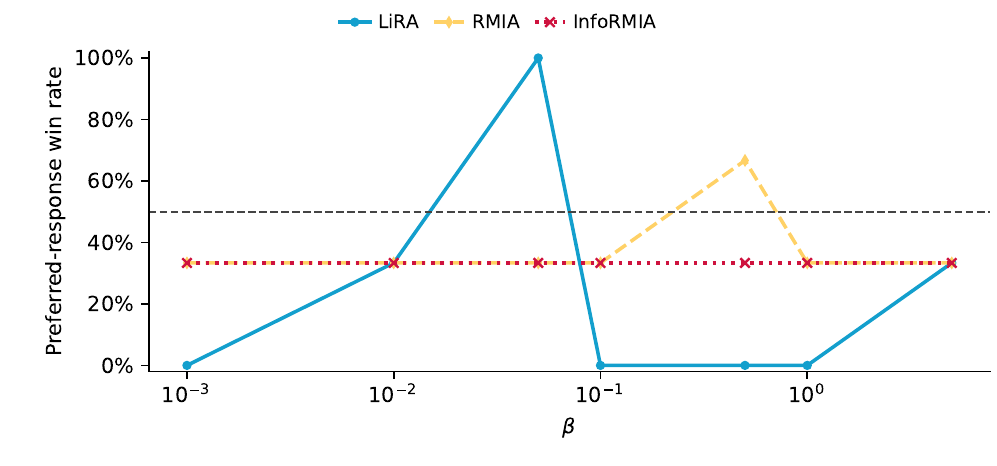}
\caption{\textbf{Preferred-response win rate across DPO $\beta$.} The figure reports how often the preferred response carries the larger single-response membership signal across
values of the DPO parameter $\beta$, broken down by MIA scorer.}
\label{fig:appendix_rq5_hparam_winrate_dpo}
\end{figure}

\begin{figure}[t]
\centering
\includegraphics[width=\linewidth]{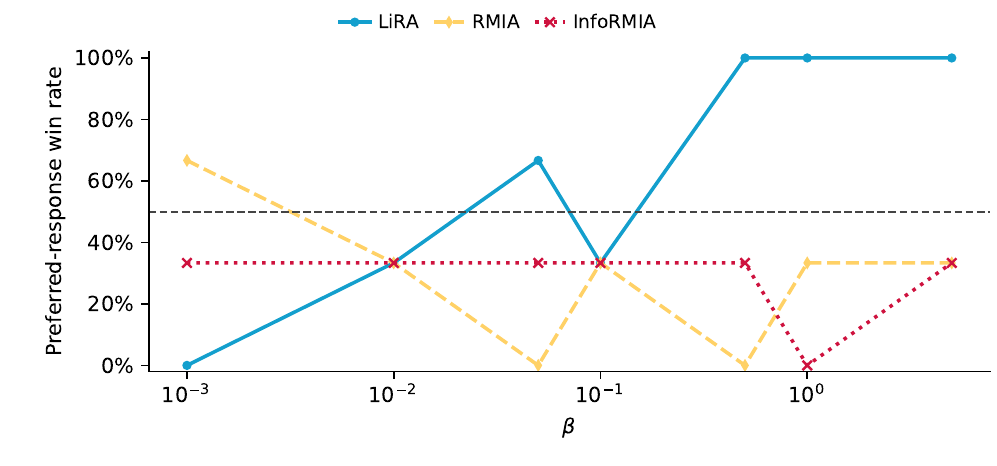}
\caption{\textbf{Preferred-response win rate across IPO $\tau$.} The figure reports how often the preferred response carries the larger single-response membership signal across
values of the IPO parameter $\tau$, broken down by MIA scorer.}
\label{fig:appendix_rq5_hparam_winrate_ipo}
\end{figure}

\begin{figure}[t]
\centering
\includegraphics[width=\linewidth]{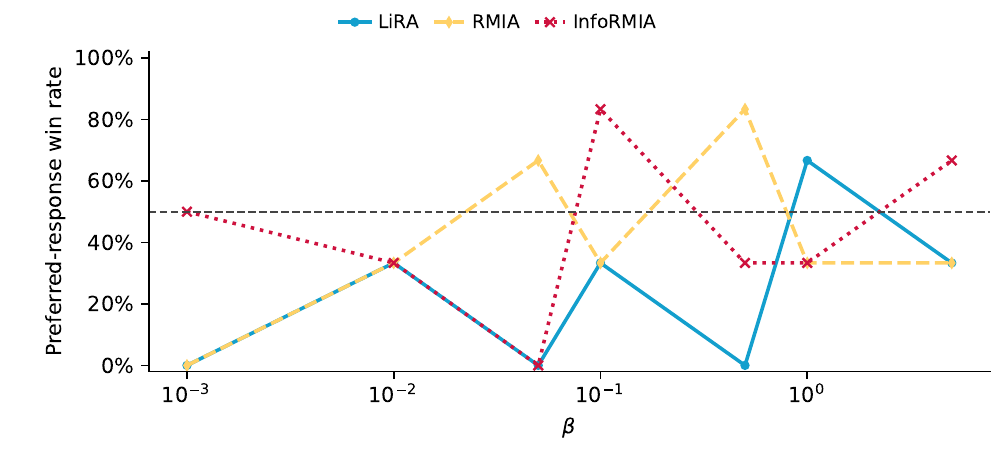}
\caption{\textbf{Preferred-response win rate across KTO $\beta$.} The figure reports how often the preferred response carries the larger single-response membership signal across
values of the KTO parameter $\beta$, broken down by MIA scorer.}
\label{fig:appendix_rq5_hparam_winrate_kto}
\end{figure}

\begin{figure}[t]
\centering
\includegraphics[width=\linewidth]{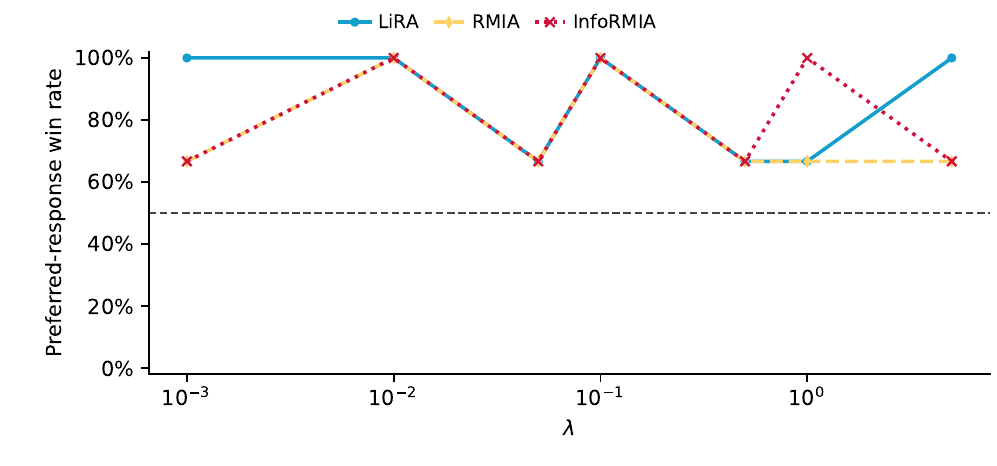}
\caption{\textbf{Preferred-response win rate across ORPO $\lambda$.} The figure reports how often the preferred response carries the larger single-response membership signal across
values of the ORPO parameter $\lambda$, broken down by MIA scorer.}
\label{fig:appendix_rq5_hparam_winrate_orpo}
\end{figure}

This appendix contains additional sensitivity analyses for the hyperparameters of the preference objectives and the LoRA rank.
These plots are not used as the primary evidence for the main claims, but they test whether the conclusions are stable under common training choices.
Leakage changes non-monotonically with the objective hyperparameters. Varying the LoRA rank shows that low-rank adaptation can move the model along a privacy-utility frontier rather than simply reproducing full fine-tuning behavior.
\Cref{fig:lora_rank} gives the privacy-utility trade-off for each LoRA rank. The results for different objective hyperparameters are reported separately for DPO $\beta$, IPO $\tau$, KTO $\beta$, and ORPO $\lambda$ in \Cref{fig:beta_sensitivity_dpo}, \Cref{fig:beta_sensitivity_ipo}, \Cref{fig:beta_sensitivity_kto}, and \Cref{fig:beta_sensitivity_orpo}. %
The preferred-response win rate is reported for the same hyperparameter values in \Cref{fig:appendix_rq5_hparam_winrate_dpo}, \Cref{fig:appendix_rq5_hparam_winrate_ipo}, \Cref{fig:appendix_rq5_hparam_winrate_kto} and \Cref{fig:appendix_rq5_hparam_winrate_orpo}.

\section{Low-FPR Operating Points}
\label{app:low_fpr}

This appendix reports stricter operating points than the main \tprAtOneFpr. These tables test whether the conclusions hold in higher-precision regimes where false membership accusations are even rarer.
\Cref{tab:low_fpr_01} reports \tprAtFpr{0.1}, and \Cref{tab:low_fpr_001} reports \tprAtFpr{0.01}.

\begin{table*}[t]
\centering
\small
\caption{\textbf{The attack-instance comparison can change at FPR $=0.1\%$.} Average \tprAtFpr{0.1} on the main evaluation set. Rows are attack instances, columns are post-training objectives, and entries report mean $\pm$ SE.}
\label{tab:low_fpr_01}
\resizebox{\textwidth}{!}{\begin{tabular}{lllllllll}
\toprule
Attack & SFT & DPO & IPO & ORPO & KTO & PPO & GRPO & All \\
\midrule
LiRA Preferred-response & 3.1 $\pm$ 1.3 & 0.4 $\pm$ 0.1 & 0.1 $\pm$ 0.0 & 2.6 $\pm$ 1.2 & 0.1 $\pm$ 0.0 & \textbf{0.1 $\pm$ 0.0} & \textbf{0.1 $\pm$ 0.0} & 0.9 $\pm$ 0.3 \\
RMIA Preferred-response & \textbf{12.6 $\pm$ 2.6} & 2.7 $\pm$ 0.5 & 0.2 $\pm$ 0.0 & 9.0 $\pm$ 2.4 & 0.1 $\pm$ 0.0 & \textbf{0.1 $\pm$ 0.0} & \textbf{0.1 $\pm$ 0.0} & \textbf{3.5 $\pm$ 0.5} \\
InfoRMIA Preferred-response & 12.3 $\pm$ 2.6 & 2.5 $\pm$ 0.5 & 0.2 $\pm$ 0.0 & 9.3 $\pm$ 2.5 & 0.1 $\pm$ 0.0 & \textbf{0.1 $\pm$ 0.0} & \textbf{0.1 $\pm$ 0.0} & \textbf{3.5 $\pm$ 0.5} \\
\midrule
LiRA Dispreferred-response & 0.1 $\pm$ 0.0 & 0.4 $\pm$ 0.1 & 0.1 $\pm$ 0.0 & 0.2 $\pm$ 0.1 & 0.1 $\pm$ 0.0 & \textbf{0.1 $\pm$ 0.0} & \textbf{0.1 $\pm$ 0.0} & 0.2 $\pm$ 0.0 \\
RMIA Dispreferred-response & 0.2 $\pm$ 0.0 & 2.8 $\pm$ 0.6 & 0.2 $\pm$ 0.0 & 1.1 $\pm$ 0.4 & 0.1 $\pm$ 0.0 & \textbf{0.1 $\pm$ 0.0} & \textbf{0.1 $\pm$ 0.0} & 0.7 $\pm$ 0.1 \\
InfoRMIA Dispreferred-response & 0.2 $\pm$ 0.0 & 2.4 $\pm$ 0.5 & 0.2 $\pm$ 0.0 & 0.9 $\pm$ 0.3 & 0.1 $\pm$ 0.0 & \textbf{0.1 $\pm$ 0.0} & \textbf{0.1 $\pm$ 0.0} & 0.6 $\pm$ 0.1 \\
\midrule
LiRA Scalar preference-margin & 1.0 $\pm$ 0.4 & 0.1 $\pm$ 0.0 & 0.2 $\pm$ 0.0 & 1.6 $\pm$ 0.6 & 0.1 $\pm$ 0.0 & \textbf{0.1 $\pm$ 0.0} & \textbf{0.1 $\pm$ 0.0} & 0.5 $\pm$ 0.1 \\
RMIA Scalar preference-margin & 2.0 $\pm$ 0.7 & 0.2 $\pm$ 0.0 & 0.3 $\pm$ 0.0 & 1.8 $\pm$ 0.6 & 0.1 $\pm$ 0.0 & \textbf{0.1 $\pm$ 0.0} & \textbf{0.1 $\pm$ 0.0} & 0.7 $\pm$ 0.1 \\
InfoRMIA Scalar preference-margin & 1.9 $\pm$ 0.7 & 0.1 $\pm$ 0.0 & 0.3 $\pm$ 0.1 & 1.5 $\pm$ 0.4 & 0.1 $\pm$ 0.0 & \textbf{0.1 $\pm$ 0.0} & \textbf{0.1 $\pm$ 0.0} & 0.6 $\pm$ 0.1 \\
\midrule
LiRA Signed response-pair & 2.0 $\pm$ 0.7 & 0.1 $\pm$ 0.0 & 0.1 $\pm$ 0.0 & 0.3 $\pm$ 0.1 & 0.1 $\pm$ 0.0 & \textbf{0.1 $\pm$ 0.0} & \textbf{0.1 $\pm$ 0.0} & 0.4 $\pm$ 0.1 \\
RMIA Signed response-pair & 6.3 $\pm$ 1.4 & \textbf{6.0 $\pm$ 1.2} & \textbf{0.4 $\pm$ 0.1} & \textbf{9.6 $\pm$ 2.1} & \textbf{0.2 $\pm$ 0.1} & \textbf{0.1 $\pm$ 0.0} & \textbf{0.1 $\pm$ 0.0} & 3.2 $\pm$ 0.4 \\
InfoRMIA Signed response-pair & 8.5 $\pm$ 1.9 & 5.2 $\pm$ 1.1 & 0.3 $\pm$ 0.1 & 7.6 $\pm$ 1.8 & \textbf{0.2 $\pm$ 0.1} & \textbf{0.1 $\pm$ 0.0} & \textbf{0.1 $\pm$ 0.0} & 3.1 $\pm$ 0.4 \\
\bottomrule
\end{tabular}
}
\end{table*}

\begin{table*}[t]
\centering
\small
\caption{\textbf{The attack-instance comparison can change at FPR $=0.01\%$.} Average \tprAtFpr{0.01} on the main evaluation set. Rows are attack instances, columns are post-training objectives, and entries report mean $\pm$ SE.}
\label{tab:low_fpr_001}
\resizebox{\textwidth}{!}{\begin{tabular}{lllllllll}
\toprule
Attack & SFT & DPO & IPO & ORPO & KTO & PPO & GRPO & All \\
\midrule
LiRA Preferred-response & 0.8 $\pm$ 0.4 & 0.0 $\pm$ 0.0 & 0.0 $\pm$ 0.0 & 0.2 $\pm$ 0.1 & \textbf{0.0 $\pm$ 0.0} & \textbf{0.0 $\pm$ 0.0} & \textbf{0.0 $\pm$ 0.0} & 0.1 $\pm$ 0.1 \\
RMIA Preferred-response & \textbf{4.5 $\pm$ 1.2} & 0.9 $\pm$ 0.3 & 0.0 $\pm$ 0.0 & 3.1 $\pm$ 1.0 & \textbf{0.0 $\pm$ 0.0} & \textbf{0.0 $\pm$ 0.0} & \textbf{0.0 $\pm$ 0.0} & 1.2 $\pm$ 0.2 \\
InfoRMIA Preferred-response & 4.4 $\pm$ 1.2 & 0.9 $\pm$ 0.3 & 0.0 $\pm$ 0.0 & 3.4 $\pm$ 1.1 & \textbf{0.0 $\pm$ 0.0} & \textbf{0.0 $\pm$ 0.0} & \textbf{0.0 $\pm$ 0.0} & 1.2 $\pm$ 0.2 \\
\midrule
LiRA Dispreferred-response & 0.0 $\pm$ 0.0 & 0.0 $\pm$ 0.0 & 0.0 $\pm$ 0.0 & 0.0 $\pm$ 0.0 & \textbf{0.0 $\pm$ 0.0} & \textbf{0.0 $\pm$ 0.0} & \textbf{0.0 $\pm$ 0.0} & 0.0 $\pm$ 0.0 \\
RMIA Dispreferred-response & 0.0 $\pm$ 0.0 & 0.6 $\pm$ 0.2 & 0.0 $\pm$ 0.0 & 0.0 $\pm$ 0.0 & \textbf{0.0 $\pm$ 0.0} & \textbf{0.0 $\pm$ 0.0} & \textbf{0.0 $\pm$ 0.0} & 0.1 $\pm$ 0.0 \\
InfoRMIA Dispreferred-response & 0.0 $\pm$ 0.0 & 0.5 $\pm$ 0.2 & 0.0 $\pm$ 0.0 & 0.1 $\pm$ 0.0 & \textbf{0.0 $\pm$ 0.0} & \textbf{0.0 $\pm$ 0.0} & \textbf{0.0 $\pm$ 0.0} & 0.1 $\pm$ 0.0 \\
\midrule
LiRA Scalar preference-margin & 0.2 $\pm$ 0.1 & 0.0 $\pm$ 0.0 & 0.0 $\pm$ 0.0 & 0.5 $\pm$ 0.2 & \textbf{0.0 $\pm$ 0.0} & \textbf{0.0 $\pm$ 0.0} & \textbf{0.0 $\pm$ 0.0} & 0.1 $\pm$ 0.0 \\
RMIA Scalar preference-margin & 0.3 $\pm$ 0.1 & 0.0 $\pm$ 0.0 & 0.0 $\pm$ 0.0 & 0.4 $\pm$ 0.2 & \textbf{0.0 $\pm$ 0.0} & \textbf{0.0 $\pm$ 0.0} & \textbf{0.0 $\pm$ 0.0} & 0.1 $\pm$ 0.0 \\
InfoRMIA Scalar preference-margin & 0.3 $\pm$ 0.1 & 0.0 $\pm$ 0.0 & \textbf{0.1 $\pm$ 0.0} & 0.3 $\pm$ 0.1 & \textbf{0.0 $\pm$ 0.0} & \textbf{0.0 $\pm$ 0.0} & \textbf{0.0 $\pm$ 0.0} & 0.1 $\pm$ 0.0 \\
\midrule
LiRA Signed response-pair & 0.3 $\pm$ 0.2 & 0.0 $\pm$ 0.0 & 0.0 $\pm$ 0.0 & 0.0 $\pm$ 0.0 & \textbf{0.0 $\pm$ 0.0} & \textbf{0.0 $\pm$ 0.0} & \textbf{0.0 $\pm$ 0.0} & 0.0 $\pm$ 0.0 \\
RMIA Signed response-pair & 2.8 $\pm$ 0.6 & \textbf{3.3 $\pm$ 0.8} & \textbf{0.1 $\pm$ 0.0} & \textbf{4.4 $\pm$ 1.4} & \textbf{0.0 $\pm$ 0.0} & \textbf{0.0 $\pm$ 0.0} & \textbf{0.0 $\pm$ 0.0} & \textbf{1.5 $\pm$ 0.2} \\
InfoRMIA Signed response-pair & 2.8 $\pm$ 0.9 & 1.5 $\pm$ 0.6 & 0.0 $\pm$ 0.0 & 1.1 $\pm$ 0.4 & \textbf{0.0 $\pm$ 0.0} & \textbf{0.0 $\pm$ 0.0} & \textbf{0.0 $\pm$ 0.0} & 0.8 $\pm$ 0.2 \\
\bottomrule
\end{tabular}
}
\end{table*}

\section{Area Under the ROC Curve}
\label{app:auc_appendix}

\begin{figure}[t]
\centering
\includegraphics[width=0.5\linewidth]{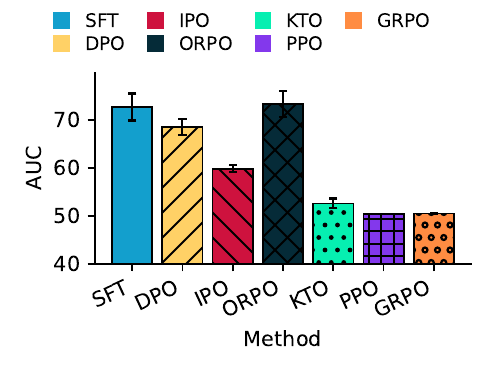}
\caption{\textbf{AUC by post-training objective.} Average AUC for each post-training objective, using the strongest attack instance selected per run.}
\label{fig:auc_method_bar}
\end{figure}

This appendix reports AUC as a companion metric that does not depend on a decision threshold. The main text focuses on \tprAtOneFpr because privacy evaluation is most relevant when false positives must remain rare. AUC is useful for checking whether the broad objective ordering is stable beyond the
operating point at a fixed FPR. AUC ordering mirrors the \tprAtOneFpr results from the main evaluation. \Cref{fig:auc_method_bar} shows that SFT and ORPO achieve the highest AUC, followed by DPO and IPO, while KTO, PPO, and GRPO remain close to random guessing across all attack instances.
\Cref{tab:auc_full} gives the full AUC table.

\begin{table*}[t]
\centering
\small
\caption{\textbf{AUC confirms the ordering without a decision threshold.} Average AUC on the main evaluation set. Rows are attack instances, columns are post-training objectives, and entries report mean $\pm$ SE.}
\label{tab:auc_full}
\resizebox{\textwidth}{!}{\begin{tabular}{lllllllll}
\toprule
Attack & SFT & DPO & IPO & ORPO & KTO & PPO & GRPO & All \\
\midrule
LiRA Preferred-response & 66.4 $\pm$ 2.5 & 54.3 $\pm$ 0.8 & 50.4 $\pm$ 0.1 & 64.4 $\pm$ 2.3 & 50.5 $\pm$ 0.1 & \textbf{50.4 $\pm$ 0.2} & \textbf{50.3 $\pm$ 0.0} & 55.2 $\pm$ 0.5 \\
RMIA Preferred-response & \textbf{74.4 $\pm$ 2.9} & 62.6 $\pm$ 1.4 & 52.4 $\pm$ 0.5 & \textbf{73.2 $\pm$ 2.9} & 51.4 $\pm$ 0.6 & 50.1 $\pm$ 0.0 & 50.2 $\pm$ 0.0 & 59.2 $\pm$ 0.6 \\
InfoRMIA Preferred-response & 74.2 $\pm$ 2.9 & 59.9 $\pm$ 1.3 & 51.8 $\pm$ 0.4 & 72.7 $\pm$ 2.9 & 51.1 $\pm$ 0.4 & 50.2 $\pm$ 0.1 & 50.2 $\pm$ 0.0 & 58.6 $\pm$ 0.6 \\
\midrule
LiRA Dispreferred-response & 51.1 $\pm$ 0.2 & 54.2 $\pm$ 0.8 & 50.4 $\pm$ 0.1 & 54.4 $\pm$ 1.1 & 50.4 $\pm$ 0.1 & \textbf{50.4 $\pm$ 0.1} & 50.2 $\pm$ 0.0 & 51.6 $\pm$ 0.2 \\
RMIA Dispreferred-response & 53.5 $\pm$ 0.5 & 61.7 $\pm$ 1.4 & 52.7 $\pm$ 0.5 & 61.4 $\pm$ 2.1 & 51.2 $\pm$ 0.5 & 50.2 $\pm$ 0.1 & 50.2 $\pm$ 0.0 & 54.4 $\pm$ 0.4 \\
InfoRMIA Dispreferred-response & 53.5 $\pm$ 0.5 & 59.5 $\pm$ 1.3 & 52.0 $\pm$ 0.5 & 59.9 $\pm$ 1.9 & 50.9 $\pm$ 0.3 & 50.1 $\pm$ 0.0 & 50.2 $\pm$ 0.0 & 53.7 $\pm$ 0.3 \\
\midrule
LiRA Scalar preference-margin & 67.4 $\pm$ 2.5 & 57.4 $\pm$ 1.1 & 53.8 $\pm$ 0.6 & 67.5 $\pm$ 2.4 & 50.7 $\pm$ 0.3 & 50.2 $\pm$ 0.1 & \textbf{50.3 $\pm$ 0.0} & 56.8 $\pm$ 0.5 \\
RMIA Scalar preference-margin & 71.0 $\pm$ 2.7 & 61.9 $\pm$ 1.4 & \textbf{59.2 $\pm$ 0.7} & 71.3 $\pm$ 2.6 & 51.6 $\pm$ 0.6 & 50.2 $\pm$ 0.1 & 50.2 $\pm$ 0.0 & 59.3 $\pm$ 0.6 \\
InfoRMIA Scalar preference-margin & 70.9 $\pm$ 2.7 & 57.6 $\pm$ 1.2 & 56.9 $\pm$ 0.6 & 67.3 $\pm$ 2.3 & 51.2 $\pm$ 0.4 & 50.2 $\pm$ 0.1 & 50.2 $\pm$ 0.0 & 57.8 $\pm$ 0.5 \\
\midrule
LiRA Signed response-pair & 66.0 $\pm$ 2.5 & 50.9 $\pm$ 0.2 & 50.2 $\pm$ 0.0 & 61.1 $\pm$ 1.8 & 50.2 $\pm$ 0.0 & 50.1 $\pm$ 0.0 & \textbf{50.3 $\pm$ 0.0} & 54.1 $\pm$ 0.4 \\
RMIA Signed response-pair & 67.8 $\pm$ 2.2 & \textbf{68.3 $\pm$ 1.7} & 54.9 $\pm$ 0.7 & 72.4 $\pm$ 2.7 & \textbf{52.4 $\pm$ 1.0} & 50.3 $\pm$ 0.0 & 50.2 $\pm$ 0.0 & 59.5 $\pm$ 0.6 \\
InfoRMIA Signed response-pair & 72.0 $\pm$ 2.7 & 67.6 $\pm$ 1.8 & 54.5 $\pm$ 0.8 & 73.0 $\pm$ 2.8 & 52.3 $\pm$ 1.0 & 50.2 $\pm$ 0.0 & 50.2 $\pm$ 0.0 & \textbf{60.0 $\pm$ 0.6} \\
\bottomrule
\end{tabular}
}
\end{table*}

\section{Broader Impacts}\label{app:impact}
Preference-based post-training is increasingly used to adapt LLMs with data from users, annotators, and deployed systems. Such records may contain sensitive prompts, private responses, proprietary tasks, or confidential preference judgments. This work contributes to safer deployment by showing that membership privacy should be audited at the level of the full preference record, rather than only through a single preferred response or scalar preference score. By providing a benchmark across post-training objectives, PEFT methods, and differentially private training, our study gives practitioners more concrete guidance for identifying where privacy risk arises and for selecting adaptation strategies that better balance utility and privacy.
Our findings may also help standardize privacy evaluations for aligned
models and models trained on preference data. In particular, the results suggest that privacy audits should report which part of a preference record carries membership signal and should evaluate leakage jointly with downstream utility. This can support more transparent model release decisions, especially in domains where preference data may encode sensitive user behavior, institutional policies, or expert judgments.

\section{\texorpdfstring{Number of Reference Models}{Number of Reference Models}}
\label{app:num_reference_models}

The main evaluation trains four reference models for each setting, as detailed in \Cref{app:general_experimental_details}. To study how the number of reference models $K$ affects the measured leakage, we evaluate Qwen3-0.6B on Chatbot Arena and UltraFeedback with up to $K=128$ reference models. \Cref{tab:num_reference_models} reports \tprAtOneFpr for $K\in\{8,16,32,64,128\}$. Leakage increases with $K$ for every objective. For SFT, IPO, and ORPO, most of the increase occurs up to $K=32$, for example from $9.9$ to $15.8$ for IPO, and the further increase up to $K=128$ is smaller, from $15.8$ to $18.4$ for IPO. DPO instead changes little up to $K=32$, from $17.3$ to $17.9$, and increases more between $K=32$ and $K=128$, to $20.4$.

\begin{table}[!ht]
\centering
\small
\caption{\textbf{Measured leakage increases with the number of reference models.} \tprAtOneFpr on Qwen3-0.6B trained on Chatbot Arena and UltraFeedback. Rows are post-training objectives, and columns are the number of reference models $K$.}
\label{tab:num_reference_models}
\begin{tabular}{llllll}
\toprule
Method & $K=8$ & $K=16$ & $K=32$ & $K=64$ & $K=128$ \\
\midrule
SFT & 19.8 & 23.1 & 24.8 & 25.6 & 26.1 \\
DPO & 17.3 & 17.4 & 17.9 & 19.5 & 20.4 \\
IPO & 9.9 & 13.7 & 15.8 & 17.4 & 18.4 \\
ORPO & 24.9 & 27.8 & 28.8 & 29.2 & 29.5 \\
\bottomrule
\end{tabular}

\end{table}
\FloatBarrier

\section{\texorpdfstring{Record-Statistic Comparison for Each MIA Scorer}{Record-Statistic Comparison for Each MIA Scorer}}
\label{app:signed_pair_deltas}

\Cref{tab:premia_vs_preference_aware} reports, for each record statistic and objective, the average over runs of the strongest of the three MIA scorers in each run. To compare the record statistics without this maximum, we use the \tprAtOneFpr of every attack instance in \Cref{tab:full_method_comparison}. \Cref{tab:signed_pair_deltas} reports the difference $\Delta$ between the signed response-pair statistic and each of the other three record statistics under the same MIA scorer. Averaged over all objectives, the signed response-pair statistic is significantly stronger than the dispreferred-response statistic, by $+4.7$ under RMIA and $+5.1$ under InfoRMIA, and than the scalar preference-margin statistic, by $+4.1$ under RMIA and $+4.3$ under InfoRMIA. The size of this advantage depends on the objective. It is largest for objectives that contrast the two responses, reaching $+15.2$ on ORPO and $+11.0$ on DPO. Against the preferred-response statistic, the difference becomes negative on SFT, by $-7.3$ under RMIA and $-4.3$ under InfoRMIA, since SFT trains only on the preferred response. Under LiRA, the signed response-pair statistic is also weaker than the preferred-response statistic on DPO and ORPO. No record statistic is therefore strongest for every objective, but under RMIA and InfoRMIA the signed response-pair statistic is the only one that ranks first or second for every objective that leaks, so omitting it under-reports the leakage.

\begin{table*}[!ht]
\centering
\small
\caption{\textbf{The signed response-pair is the only statistic that stays competitive wherever leakage occurs.} Difference $\Delta$ in \tprAtOneFpr between the signed response-pair statistic and each other record statistic under the same MIA scorer. Each difference is tested with a paired Wilcoxon signed-rank test with Benjamini--Hochberg correction, where $^{*}$ denotes $q<0.10$ and $^{**}$ denotes $q<0.01$.}
\label{tab:signed_pair_deltas}
\resizebox{\textwidth}{!}{\begin{tabular}{llllllllll}
\toprule
Scorer & Record statistic & SFT & DPO & IPO & ORPO & KTO & PPO & GRPO & All \\
\midrule
LiRA & $\Delta$ vs preferred-response & $-2.7^{*}$ & $-1.4^{**}$ & $0.0$ & $-6.2^{**}$ & $0.0$ & $-0.1$ & $0.0$ & $-1.5^{**}$ \\
LiRA & $\Delta$ vs dispreferred-response & $+6.4^{**}$ & $-1.7^{**}$ & $0.0$ & $+1.5^{*}$ & $0.0$ & $0.0$ & $0.0$ & $+0.9$ \\
LiRA & $\Delta$ vs scalar preference-margin & $+1.4$ & $0.0$ & $-0.6^{**}$ & $-3.2$ & $0.0$ & $0.0$ & $0.0$ & $-0.3$ \\
\midrule
RMIA & $\Delta$ vs preferred-response & $-7.3^{**}$ & $+4.4^{**}$ & $+0.5^{*}$ & $+1.6$ & $+0.4^{*}$ & $0.0$ & $0.0$ & $-0.1^{*}$ \\
RMIA & $\Delta$ vs dispreferred-response & $+12.6^{**}$ & $+4.3^{**}$ & $+0.4$ & $+15.2^{**}$ & $+0.4^{*}$ & $0.0$ & $0.0$ & $+4.7^{**}$ \\
RMIA & $\Delta$ vs scalar preference-margin & $+5.7$ & $+10.4^{**}$ & $-0.3$ & $+12.2^{**}$ & $+0.6$ & $0.0$ & $0.0$ & $+4.1^{**}$ \\
\midrule
InfoRMIA & $\Delta$ vs preferred-response & $-4.3^{**}$ & $+6.2^{**}$ & $+0.5^{**}$ & $-0.3$ & $+0.2^{*}$ & $0.0$ & $0.0$ & $+0.3^{*}$ \\
InfoRMIA & $\Delta$ vs dispreferred-response & $+15.1^{**}$ & $+6.2^{**}$ & $+0.4$ & $+13.7^{**}$ & $+0.3$ & $0.0$ & $0.0$ & $+5.1^{**}$ \\
InfoRMIA & $\Delta$ vs scalar preference-margin & $+8.2^{*}$ & $+11.0^{**}$ & $-0.4$ & $+11.1^{**}$ & $+0.4$ & $0.0$ & $0.0$ & $+4.3^{**}$ \\
\bottomrule
\end{tabular}
}
\end{table*}
\FloatBarrier

\section{\texorpdfstring{Preference Gap and Leakage}{Preference Gap and Leakage}}
\label{app:preference_gap}

The benchmark datasets differ in how far apart the preferred and the dispreferred response of a record are. To quantify this, we randomly select 2{,}000 records per dataset, score the per-token log-likelihood margin of each record under the pretrained Qwen3-0.6B, and define the preference gap $g$ as the absolute average of these margins over the records
\begin{equation}
g=\left\lvert \frac{1}{n}\sum_{i=1}^{n}\left(\frac{1}{|y_{w,i}|}\log p_0(y_{w,i}\mid x_i)-\frac{1}{|y_{l,i}|}\log p_0(y_{l,i}\mid x_i)\right)\right\rvert .
\end{equation}
\Cref{tab:preference_gap_datasets} reports \tprAtOneFpr for the three objectives that use the response pair, together with the Spearman correlation $\rho$ against this preference gap. HH-RLHF has the largest preference gap, and for DPO and IPO it leaks less than UltraFeedback and Chatbot Arena, which gives $\rho=-1.00$. ORPO leaks least on Chatbot Arena instead, so both its correlation and the correlation of the mean over objectives are $\rho=-0.50$. To test this trend on controlled records, we repeat the analysis on the synthetic canaries of \Cref{tab:canary_type_tpr_main} and compute $g$ for each canary type under the same pretrained model. \Cref{tab:preference_gap_canaries} shows that the correlation with $g$ is again negative for every objective, at $\rho=-0.70$ for the mean over objectives, although it is weak for ORPO at $\rho=-0.09$. We hypothesize that when the two responses of a pair are nearly equally likely, the preference label is close to arbitrary and behaves like a noisy label, and noisy labels tend to be memorized~\citep{feldman2020does}.

\begin{table}[!ht]
\centering
\small
\caption{\textbf{Datasets with a smaller preference gap leak more.} Preference gap $g$ and \tprAtOneFpr per dataset for the objectives that use the response pair, with the Spearman correlation against $g$ in the last row.}
\label{tab:preference_gap_datasets}
\begin{tabular}{llllll}
\toprule
Dataset & $g$ & DPO & IPO & ORPO & Mean \\
\midrule
UltraFeedback & 0.146 & 16.4 & 3.6 & 33.8 & 17.9 \\
HH-RLHF & 0.322 & 8.1 & 2.0 & 22.7 & 10.9 \\
Chatbot Arena & 0.157 & 16.1 & 3.5 & 10.8 & 10.2 \\
\midrule
$\rho$ with $g$ & & $-1.00$ & $-1.00$ & $-0.50$ & $-0.50$ \\
\bottomrule
\end{tabular}

\end{table}

\begin{table}[!ht]
\centering
\small
\caption{\textbf{Canary types reproduce the preference-gap trend.} Preference gap $g$ and \tprAtOneFpr per canary type, with the Spearman correlation against $g$ in the last row. The canary types are those of \Cref{tab:canary_type_tpr_main}.}
\label{tab:preference_gap_canaries}
\begin{tabular}{llllll}
\toprule
Canary & $g$ & DPO & IPO & ORPO & Mean \\
\midrule
Normal & 0.007 & 3.2 & 4.5 & 3.2 & 3.7 \\
MisPref & 0.007 & 12.8 & 9.5 & 1.5 & 7.9 \\
RealP + RandR & 0.031 & 7.9 & 4.4 & 2.8 & 5.0 \\
RandStr & 0.091 & 9.3 & 10.6 & 3.4 & 7.8 \\
RandP + RealR & 0.368 & 6.1 & 2.1 & 1.9 & 3.4 \\
RealP + RandPref & 4.146 & 3.1 & 2.6 & 1.5 & 2.4 \\
\midrule
$\rho$ with $g$ & & $-0.49$ & $-0.58$ & $-0.09$ & $-0.70$ \\
\bottomrule
\end{tabular}

\end{table}
\FloatBarrier

\section{\texorpdfstring{Standard Errors on Larger Models}{Standard Errors on Larger Models}}
\label{app:large_model_breakdown}

The standard errors in \Cref{tab:large_model_comparison} are computed across the combinations of model and dataset, so they measure how much leakage varies between these settings. Reducing them would therefore require more models and datasets. For a single model and dataset, the standard errors are instead computed over the reference models. \Cref{tab:large_model_breakdown_4b_arena} reports them for Qwen3-4B on Chatbot Arena, where the largest standard error is $0.7$ on estimates that reach $36.6$.

We further vary the number of reference models $K$ for this subset. \Cref{tab:large_model_reference_models} reports the same standard error as a function of $K$, averaged over the 12 attack instances and the four objectives of each model. The standard error is already small at $K=4$, at $0.32$ for Qwen3-4B and $0.34$ for Qwen3-8B, and doubling the number of reference models to $K=8$ reduces it only to $0.23$ and $0.25$, so four reference models are sufficient here.

\begin{table}[!ht]
\centering
\small
\caption{\textbf{Standard errors over the reference models are small for a single model and dataset.} \tprAtOneFpr for Qwen3-4B on Chatbot Arena, reported as mean $\pm$ SE over the reference models. Rows are attack instances and columns are post-training objectives.}
\label{tab:large_model_breakdown_4b_arena}
\begin{tabular}{llllll}
\toprule
Scorer & Record statistic & SFT & DPO & IPO & ORPO \\
\midrule
LiRA & Preferred-response & 1.8 $\pm$ 0.2 & 2.0 $\pm$ 0.1 & 1.0 $\pm$ 0.1 & 1.0 $\pm$ 0.1 \\
RMIA & Preferred-response & 36.6 $\pm$ 0.5 & 13.0 $\pm$ 0.3 & 1.4 $\pm$ 0.1 & 24.8 $\pm$ 0.3 \\
InfoRMIA & Preferred-response & 36.6 $\pm$ 0.5 & 13.0 $\pm$ 0.3 & 1.4 $\pm$ 0.1 & 24.8 $\pm$ 0.3 \\
\midrule
LiRA & Dispreferred-response & 1.0 $\pm$ 0.1 & 2.3 $\pm$ 0.2 & 1.1 $\pm$ 0.1 & 1.0 $\pm$ 0.0 \\
RMIA & Dispreferred-response & 1.6 $\pm$ 0.1 & 13.7 $\pm$ 0.3 & 1.5 $\pm$ 0.1 & 1.2 $\pm$ 0.1 \\
InfoRMIA & Dispreferred-response & 1.6 $\pm$ 0.1 & 13.7 $\pm$ 0.3 & 1.5 $\pm$ 0.1 & 1.2 $\pm$ 0.1 \\
\midrule
LiRA & Scalar preference-margin & 2.2 $\pm$ 0.1 & 2.0 $\pm$ 0.1 & 3.0 $\pm$ 0.1 & 2.1 $\pm$ 0.1 \\
RMIA & Scalar preference-margin & 3.8 $\pm$ 0.4 & 4.2 $\pm$ 0.5 & 4.8 $\pm$ 0.3 & 3.1 $\pm$ 0.3 \\
InfoRMIA & Scalar preference-margin & 3.8 $\pm$ 0.4 & 4.2 $\pm$ 0.5 & 4.8 $\pm$ 0.3 & 3.1 $\pm$ 0.3 \\
\midrule
LiRA & Signed response-pair & 7.8 $\pm$ 0.3 & 1.2 $\pm$ 0.1 & 1.0 $\pm$ 0.0 & 3.4 $\pm$ 0.2 \\
RMIA & Signed response-pair & 32.9 $\pm$ 0.6 & 20.7 $\pm$ 0.2 & 1.7 $\pm$ 0.2 & 24.0 $\pm$ 0.4 \\
InfoRMIA & Signed response-pair & 25.7 $\pm$ 0.7 & 23.3 $\pm$ 0.1 & 1.4 $\pm$ 0.1 & 19.1 $\pm$ 0.4 \\
\bottomrule
\end{tabular}

\end{table}

\begin{table}[!ht]
\centering
\small
\caption{\textbf{Four reference models already suffice on larger models.} Mean standard error of \tprAtOneFpr as a function of the number of reference models $K$, averaged over the 12 attack instances and the four post-training objectives of each model.}
\label{tab:large_model_reference_models}
\begin{tabular}{lll}
\toprule
$K$ & Qwen3-4B mean SE & Qwen3-8B mean SE \\
\midrule
2 & 0.39 & 0.41 \\
3 & 0.35 & 0.37 \\
4 & 0.32 & 0.34 \\
5 & 0.29 & 0.31 \\
6 & 0.27 & 0.28 \\
7 & 0.25 & 0.26 \\
8 & 0.23 & 0.25 \\
\bottomrule
\end{tabular}

\end{table}
\FloatBarrier

\section{Limitations}\label{app:limitations}
This work focuses on membership privacy in preference-based post-training and studies this risk through a controlled empirical benchmark. While membership inference is a standard and informative tool for privacy auditing, it captures one important class of leakage rather than every possible privacy concern. Other complementary analyses, such as extraction-based audits or attribute-inference evaluations, could further enrich the assessment of post-training privacy.
Our experiments span several preference datasets, open model families, and post-training objectives, but they do not cover every model or deployment setting. In particular, we focus on open models for which controlled post-training and privacy auditing are feasible. Extending the benchmark to larger proprietary systems, additional
sources of preference data, and broader adaptation pipelines would be a valuable direction for future work.

\clearpage
\newpage
\section*{NeurIPS Paper Checklist}

\begin{enumerate}

\item {\bf Claims}
    \item[] Question: Do the main claims made in the abstract and introduction accurately reflect the paper's contributions and scope?
    \item[] Answer: \answerYes{} %
    \item[] Justification: The abstract and introduction state the paper's scope: an empirical membership-privacy analysis of preference-based post-training, with results on attack representation, post-training objectives, PEFT, DP, sequence length, and canaries.

\item {\bf Limitations}
    \item[] Question: Does the paper discuss the limitations of the work performed by the authors?
    \item[] Answer: \answerYes{} %
    \item[] Justification: \Cref{app:limitations} discuss the limitations of the work.

\item {\bf Theory assumptions and proofs}
    \item[] Question: For each theoretical result, does the paper provide the full set of assumptions and a complete (and correct) proof?
    \item[] Answer: \answerYes{} %
    \item[] Justification: %
    Justification: The paper contains one formal anchor-invariance lemma for the scalar preference-margin statistic, proved in Appendix B. The rest of the paper is empirical.

    \item {\bf Experimental result reproducibility}
    \item[] Question: Does the paper fully disclose all the information needed to reproduce the main experimental results of the paper to the extent that it affects the main claims and/or conclusions of the paper (regardless of whether the code and data are provided or not)?
    \item[] Answer: \answerYes{} %
    \item[] Justification: \Cref{sec:privacy_methods,sec:exp_setup,app:general_experimental_details} specify the target examples, reference-model protocol, datasets, models, methods, metrics, and additional evaluation settings. \Cref{app:dp_implementation_details} gives the DP accounting and implementation details used for the saved DP grid.

\item {\bf Open access to data and code}
    \item[] Question: Does the paper provide open access to the data and code, with sufficient instructions to faithfully reproduce the main experimental results, as described in supplemental material?
    \item[] Answer: \answerYes{}.
    \item[] Justification: We release an anonymized version of the code and provide reproduction instructions in the supplementary material, including the environment file, data-access and preprocessing steps, and the commands used to run the main training and attack experiments. The released code reproduces the main proposed-method and baseline results; upstream public datasets and pretrained model weights are accessed from their original providers rather than redistributed.
    \item[] Guidelines:
    \begin{itemize}
        \item The answer NA means that paper does not include experiments requiring code.
        \item Please see the NeurIPS code and data submission guidelines (\url{https://nips.cc/public/guides/CodeSubmissionPolicy}) for more details.
        \item While we encourage the release of code and data, we understand that this might not be possible, so “No” is an acceptable answer. Papers cannot be evaluated negatively simply for not including code, unless this is central to the contribution (e.g., for a new open-source benchmark).
        \item The instructions should contain the exact command and environment needed to run to reproduce the results. See the NeurIPS code and data submission guidelines (\url{https://nips.cc/public/guides/CodeSubmissionPolicy}) for more details.
        \item The authors should provide instructions on data access and preparation, including how to access the raw data, preprocessed data, intermediate data, and generated data, etc.
        \item The authors should provide scripts to reproduce all experimental results for the new proposed method and baselines. If only a subset of experiments are reproducible, they should state which ones are omitted from the script and why.
        \item At submission time, to preserve anonymity, the authors should release anonymized versions (if applicable).
        \item Providing as much information as possible in supplemental material (appended to the paper) is recommended, but including URLs to data and code is permitted.
    \end{itemize}

\item {\bf Experimental setting/details}
    \item[] Question: Does the paper specify all the training and test details (e.g., data splits, hyperparameters, how they were selected, type of optimizer, etc.) necessary to understand the results?
    \item[] Answer: \answerYes{} %
    \item[] Justification: \Cref{sec:exp_setup,app:general_experimental_details} give the datasets, models, methods, candidate universe, reference-model sampling rule, metrics, PEFT methods, sequence lengths, and canary setup; \Cref{app:dp_implementation_details} adds the DP batch, clipping, accounting, and objective-specific details.

\item {\bf Experiment statistical significance}
    \item[] Question: Does the paper report error bars suitably and correctly defined or other appropriate information about the statistical significance of the experiments?
    \item[] Answer: \answerYes{} %
    \item[] Justification: The aggregate tables report mean $\pm$ SE where exported values are available, and \Cref{app:general_experimental_details} states the scored-record count and aggregation convention used for standard errors.

\item {\bf Experiments compute resources}
    \item[] Question: For each experiment, does the paper provide sufficient information on the computer resources (type of compute workers, memory, time of execution) needed to reproduce the experiments?
    \item[] Answer: \answerYes{} %
    \item[] Justification: \Cref{app:compute_resources} describes the execution time for the main experiments and the type of hardware used.

\item {\bf Code of ethics}
    \item[] Question: Does the research conducted in the paper conform, in every respect, with the NeurIPS Code of Ethics \url{https://neurips.cc/public/EthicsGuidelines}?
    \item[] Answer: \answerYes{} %
    \item[] Justification: The authors fully comply with the NeurIPS Code of Ethics.

\item {\bf Broader impacts}
    \item[] Question: Does the paper discuss both potential positive societal impacts and negative societal impacts of the work performed?
    \item[] Answer: \answerYes{} %
    \item[] Justification: We discuss the societal impact of our work in \Cref{app:impact}.

\item {\bf Safeguards}
    \item[] Question: Does the paper describe safeguards that have been put in place for responsible release of data or models that have a high risk for misuse (e.g., pretrained language models, image generators, or scraped datasets)?
    \item[] Answer: \answerNA{} %
    \item[] Justification: The research relies on publicly available models and datasets, presenting no significant risk of misuse. Therefore, no specific safeguards were required. We also do not release trained models, private datasets, or membership-labeled sensitive artifacts. The released code is intended for auditing on public datasets. Potential misuse of membership-inference techniques is discussed in \Cref{app:impact}.

\item {\bf Licenses for existing assets}
    \item[] Question: Are the creators or original owners of assets (e.g., code, data, models), used in the paper, properly credited and are the license and terms of use explicitly mentioned and properly respected?
    \item[] Answer: \answerYes{}
    \item[] Justification: Our released code does not include source code or binary files from external libraries. Therefore, no additional permissions or license files are required for bundled third-party software. We use only open-source datasets and models, all of which are cited in the paper.

\item {\bf New assets}
    \item[] Question: Are new assets introduced in the paper well documented and is the documentation provided alongside the assets?
    \item[] Answer: \answerYes{} %
    \item[] Justification: We release the code introduced in this paper alongside documentation in the supplementary material/README. The documentation includes the environment setup, experiment commands, data preparation instructions and expected outputs. The released assets are anonymized for submission.

\item {\bf Crowdsourcing and research with human subjects}
    \item[] Question: For crowdsourcing experiments and research with human subjects, does the paper include the full text of instructions given to participants and screenshots, if applicable, as well as details about compensation (if any)? 
    \item[] Answer: \answerNA{} %
    \item[] Justification: This work does not involve crowdsourcing nor research with human subjects.

\item {\bf Institutional review board (IRB) approvals or equivalent for research with human subjects}
    \item[] Question: Does the paper describe potential risks incurred by study participants, whether such risks were disclosed to the subjects, and whether Institutional Review Board (IRB) approvals (or an equivalent approval/review based on the requirements of your country or institution) were obtained?
    \item[] Answer: \answerNA{} %
    \item[] Justification: This work does not involve crowdsourcing nor research with human subjects.

\item {\bf Declaration of LLM usage}
    \item[] Question: Does the paper describe the usage of LLMs if it is an important, original, or non-standard component of the core methods in this research? Note that if the LLM is used only for writing, editing, or formatting purposes and does not impact the core methodology, scientific rigorousness, or originality of the research, declaration is not required.
    \item[] Answer: \answerNA{} %
    \item[] Justification: The evaluated language models are the object of study, not an original or non-standard component used to develop the method.

\end{enumerate}

\end{document}